\documentclass[11pt,letterpaper]{article}
\usepackage{graphicx} % Required for inserting images
\usepackage[final]{auxlib} % Omit final to display author comments.
\usepackage{microtype}
\usepackage{booktabs}
\usepackage{array,tabularx}
\usepackage{needspace}
\usepackage{tikz}
\usetikzlibrary{arrows.meta,positioning,shapes.geometric,calc}
\allowdisplaybreaks[1]
\pdfoutput=1

\makeatletter
\renewcommand{\theHALG@line}{\thealgorithm.\arabic{ALG@line}}
\makeatother

\crefname{appendix}{Appendix}{Appendices}
\Crefname{appendix}{Appendix}{Appendices}

\definecolor{slatebg}{HTML}{F5F7FA}
\definecolor{slateborder}{HTML}{4A607A}
\definecolor{accentblue}{HTML}{2B5B84}
\definecolor{accentteal}{HTML}{1F6E6C}
\definecolor{tealbg}{HTML}{EBF5F5}

\newcommand{\Var}{\mathrm{Var}}
\newcommand{\eps}{\varepsilon}
\newcommand{\one}{\mathbf{1}}
\DeclareMathOperator{\MMS}{MMS}
\numberwithin{equation}{section}

\newcommand{\unitcase}{\textnormal{\textsc{unit}}}
\newcommand{\paircase}{\textnormal{\textsc{pair}}}
\crefname{algorithm}{Algorithm}{Algorithms}
\Crefname{algorithm}{Algorithm}{Algorithms}
\crefname{property}{Property}{Properties}
\Crefname{property}{Property}{Properties}
\setlist{itemsep=2.5pt,topsep=4pt,parsep=0pt}
\hypersetup{pdftitle={A $(1-1/e-\varepsilon)$ Approximation for Submodular Maximin Shares in Large Populations},
  pdfauthor={Yixiong Gao, Chenyang Xu, and Ruilong Zhang},bookmarksdepth=2}
\title{A $(1-1/e-\varepsilon)$ Approximation for Submodular Maximin Shares in Large Populations}
\author{%
  Yixiong Gao$^{\dagger}$, Chenyang Xu$^{\ddagger}$, and Ruilong Zhang$^{\S}$\\[.6em]
  \normalsize $^{\dagger}$\,Department of Computer Science, City University of Hong Kong\\
  \normalsize $^{\ddagger}$\,School of Software Engineering, East China Normal University\\
  \normalsize $^{\S}$\,Department of Computer Science, City University of Hong Kong (Dongguan)\\
  \small\href{mailto:yixiong.gao@my.cityu.edu.hk}{\texttt{yixiong.gao@my.cityu.edu.hk}},
  \href{mailto:cyxu@sei.ecnu.edu.cn}{\texttt{cyxu@sei.ecnu.edu.cn}},
  \href{mailto:ruilong.zhang@cityu-dg.edu.cn}{\texttt{ruilong.zhang@cityu-dg.edu.cn}}%
}
\date{}

\begin{document}

\begingroup
\renewcommand{\arraystretch}{1}
\hypersetup{urlcolor=black}
\maketitle
\endgroup

\begin{abstract}
An agent's maximin share (MMS) is the largest value she can guarantee by partitioning the goods into as many bundles as there are agents and receiving the least valuable bundle. We present a randomized algorithm that computes a $(1-1/e-\eps)$-MMS allocation using polynomially many value queries when valuations are nonnegative, monotone, and submodular. Specifically, for every fixed $0<\eps<1-1/e$, there exists a population threshold $n_0(\eps)$, depending only on $\eps$, such that given $n\ge n_0(\eps)$ agents, $m$ indivisible goods, and a failure probability $0<\delta<1$, the algorithm returns pairwise disjoint bundles $X_1,\ldots,X_n$ satisfying $v_i(X_i)\ge (1-1/e-\eps)\mu_i$ for all $i\in[n]$ with probability at least $1-\delta$, where $\mu_i$ denotes agent $i$'s maximin share. Its worst-case running time is polynomial in $n$, $m$, and $1+\log(1/\delta)$. Conversely, for every fixed integer $k\ge2$, we prove that achieving any fixed improvement over $1-(1-1/k)^k$ with success probability at least $2/3$ requires exponentially many value queries in $m$ for infinitely many $m$. This lower bound holds even for $k$ identical agents, for whom an exact MMS allocation always exists. 

The forest rounding technique of Chekuri, Kulkarni, Mehta, and Vondr\'ak~[APPROX'26] already achieves the desired approximation when all goods are small, since each agent loses at most her fractional share of a single good. At a high level, we reduce general instances to this small-goods regime. Our approach first assigns each agent a small integral bundle (her \emph{base}) and then constructs a fractional completion over the remaining goods. To round the completion, we introduce a submodular proxy function that lower-bounds each agent's original valuation while capping every marginal value in the completion to be small, allowing forest rounding to be applied directly. We use hypergraph matching to select disjoint bases across agents; however, the accompanying fractional completions may still overload the supply of individual goods. We resolve these supply violations via configuration LP techniques, combining all of these components to obtain the $(1-1/e-\eps)$-MMS guarantee.
\end{abstract}
\clearpage
\setcounter{tocdepth}{2}
\begingroup
% Keep appendix entries linked to the appendix, including their cross-references.
\let\contentscref\cref
\renewcommand{\cref}[1]{\contentscref*{#1}}
\makeatletter
\patchcmd{\l@section}{1.0em}{.45em}{}{}
\makeatother
\small
\tableofcontents
\endgroup
\setcounter{tocdepth}{3}
\clearpage

\section{Introduction}\label{sec:introduction}

We study the fair division of $m$ indivisible goods among $n$ agents.
A natural fairness benchmark for each agent is her \emph{proportional share},
defined as $1/n$ of her value for the entire set of goods.
When two agents value only the same good, however, one of them must receive
value zero; thus indivisibility rules out even a positive fraction of
proportionality~\cite{bk,bk-full}.

The \emph{maximin share} (MMS), introduced by Budish~\cite[Definition~2]{budish},
adapts this benchmark to indivisible goods.
Suppose an agent partitions the goods into $n$ bundles and is the last to
select a bundle; her MMS is the maximum value she can guarantee herself
regardless of the other agents' choices.
An allocation is \emph{$\alpha$-MMS} if every agent receives a bundle of
value at least $\alpha$ times her MMS.

For \emph{additive} valuations, an agent's MMS is at most her proportional
share, since the least valuable bundle in any partition is worth at most
the average.
Even exact MMS allocations need not exist: Kurokawa, Procaccia, and
Wang~\cite[Theorem~2.1]{kpw} constructed additive instances with no
$1$-MMS allocation for every $n\ge3$.
For general $n$, Huang and Zhou~\cite[Theorem~8.1]{hz-mms} gave a strongly
polynomial-time algorithm computing a $7/9$-MMS allocation.
As the number of agents grows, however, the achievable guarantee approaches
$1$: Feige and Grinberg~\cite[Theorem~1.2]{fg-mms} and, independently,
Lin, Liu, Tao, Wu, and Zhang~\cite[Theorem~3.1]{lin-mms} proved that for
every fixed $0<\eps<1$ and all sufficiently large $n$, a $(1-\eps)$-MMS
allocation exists for any number of goods, with the latter work also
providing a polynomial-time algorithm.

A valuation is \emph{XOS} if it is the pointwise maximum of additive
valuations.
Every XOS valuation is \emph{subadditive}, meaning that the value of the
union of two bundles is at most the sum of their individual
values~\cite[Section~2]{ghs}.
For XOS valuations, Ghodsi, HajiAghayi, M.~Seddighin, S.~Seddighin, and
Yami~\cite[Theorem~3.5]{ghs} established the existence of $1/5$-MMS
allocations, which Li and Sun~\cite[Theorem~1.3]{ls-xos} recently improved
to $5/16$-MMS.

For general subadditive valuations, Feige and
Fine~\cite[Corollary~1.2]{ff-subadditive} proved the existence of
$1/8$-MMS allocations.
Neogi, Pashkovich, and Swamy~\cite[Theorems~1 and~2]{nps-subadditive}
proved a $1/9$-MMS existence guarantee and gave a randomized algorithm
that computes a $1/271$-MMS allocation in expected polynomial time using
demand queries.

For both XOS and subadditive valuations, no factor exceeding $1/2$ can be
guaranteed, even for arbitrarily large $n$.
This barrier is illustrated by a variant of the construction of Ghodsi,
HajiAghayi, M.~Seddighin, S.~Seddighin, and Yami~\cite[Theorem~3.4]{ghs},
using the binary XOS valuations of Barman and
Verma~\cite[Theorem~3.5]{bv-rank}.
Fix $n\ge2$, and consider $2n$ goods.
Each agent partitions the goods into $n$ pairs and values any bundle by
the maximum number of goods it contains from any single pair in her
partition, so her MMS is $2$.
Let the first $n-1$ agents share the same partition and let the last agent
use a partition sharing no pair with it.
To exceed half her MMS, each agent must receive a complete pair from her
own partition; once the first $n-1$ agents receive such pairs, however,
the remaining two goods form a pair worth only $1$ to the last agent.

In this paper, we study \emph{monotone submodular} valuations, which sit
between additive and XOS valuations.
Submodularity rules out the preceding counterexample: given a good from one
pair, adding a good from a second pair yields zero marginal value, whereas
adding that same good when its mate is already present yields marginal
value $1$, violating diminishing returns.
For the special case of matroid-rank valuations, where all marginal values
lie in $\{0,1\}$, Barman and Verma~\cite[Theorem~3.4]{bv-rank} gave a
polynomial-time algorithm for exact MMS allocations using value queries.
For general monotone submodular valuations, Ben Uziahu and
Feige~\cite[Corollary~5]{buf} gave a $10/27$-MMS algorithm for all $n$,
while Christodoulou, Christoforidis, Mastrakoulis, and
Sgouritsa~\cite[Theorem~5]{ccms-full} ruled out any factor above $2/3$
for every $n\ge2$.

A natural target between these bounds is $1-1/e$.
Barman and Krishnamurthy~\cite{bk,bk-full} observed that assigning each
good independently to a uniformly random agent yields at least a
$(1-1/e)$-fraction of each agent's MMS in expectation.
We show that for sufficiently large $n$, nearly this fraction can be
guaranteed to all agents simultaneously.
Moreover, $1-1/e$ is the best limiting factor achievable with polynomially
many value queries.

\subsection{Our results}\label{sub:introduction-results}

Each agent $i\in[n]$ has a nonnegative, monotone, submodular valuation
$v_i$ over a set $M$ of $m$ goods; that is, for all
$A\subseteq B\subseteq M$ and $g\notin B$,
\[
 v_i(A\cup\{g\})-v_i(A)\ \ge\ v_i(B\cup\{g\})-v_i(B)\ \ge\ 0.
\]
A \emph{value query} specifies an agent $i$ and a bundle $S\subseteq M$,
and returns $v_i(S)$.
For pairwise disjoint bundles $X_1,\ldots,X_n$, we compare $v_i(X_i)$
against agent $i$'s maximin share,
\[
 \mu_i=\max_{M=W_1\sqcup\cdots\sqcup W_n}\ \min_{j\in[n]}v_i(W_j),
\]
where empty parts are permitted and $\mu_i$ is defined with respect to the
original $n$ and $M$.
By monotonicity, any unallocated goods may be distributed arbitrarily.
Throughout the proof we normalize valuations so that $v_i(\varnothing)=0$;
subtracting $v_i(\varnothing)$ shifts $\mu_i$ by the same amount, so
restoring it preserves any approximation factor at most $1$.

% \paragraph{A simultaneous guarantee.}
% Even for large $n$, a single good may account for an agent's entire
% share. Our guarantee holds for every $m\ge1$ without any bound on singleton values.

\begin{theorem}\label{thm:main}
For every fixed $0<\varepsilon<1-1/e$, there exist a threshold
$n_0(\varepsilon)$ and a randomized value-oracle algorithm with the
following guarantee.
Given $n\ge n_0(\varepsilon)$ agents with nonnegative, monotone,
submodular valuations over $m\ge1$ goods and a failure probability
$0<\delta<1$, the algorithm returns pairwise disjoint bundles
$X_1,\ldots,X_n$ satisfying
\[
 \Pr\!\left[v_i(X_i)\ge(1-1/e-\varepsilon)\mu_i
                    \text{ for all }i\in[n]\right]\ge1-\delta.
\]
For fixed $\varepsilon$, its worst-case running time is polynomial in
$n$, $m$, and $1+\log(1/\delta)$, and the threshold $n_0(\varepsilon)$ is
independent of $m$, the valuation magnitudes, and $\delta$.
% The algorithm requires neither the shares nor any witnessing partitions.
% Disjointness holds on every outcome, including a timeout.
\end{theorem}

% The cutoff applies to the original population. Assigning valuable
% singletons may leave just two agents. We can then arrange exchanges
% with the agents already served (\cref{lem:donors}). The dependence
% of the cutoff and the polynomial degree on $\eps$ is nonquantitative.
% For rational $\eps$, \cref{prop:uniform} gives a single algorithm
% taking $\eps$ as input.

\paragraph{A matching query lower bound.}
For $k$ agents, independent uniform random assignment gives each agent
expected value at least $\bigl(1-(1-1/k)^k\bigr)$ times her MMS.
Indeed, fix an agent and select each part of her MMS partition
independently with probability $1/k$: with probability $1-(1-1/k)^k$ at
least one part is selected, so the union is worth at least her MMS.
Replacing the single coin for each part with independent coins for its
individual goods can only increase the expected value.
To see why, condition on the goods drawn outside a given part and order
the goods within it: their successive marginal gains sum to the marginal
gain of the entire part, and each good is included with probability $1/k$
with a marginal contribution that, by submodularity, can only increase
when predecessors are omitted.

Even when all agents share the same valuation---so that a single partition
attains every agent's MMS simultaneously---improving upon this factor by
any fixed constant requires exponentially many value queries.

\begin{theorem}\label{thm:query}
For every fixed integer $k\ge2$ and every $0<\eta\le (1-1/k)^k$, any
randomized value-oracle algorithm that guarantees a
$\bigl(1-(1-1/k)^k+\eta\bigr)$-MMS allocation with probability at least
$2/3$ for $k$ identical, normalized, monotone, submodular agents requires
$\exp(\Omega_{k,\eta}(m))$ value queries in the worst case for infinitely
many $m$, even with unlimited computation between queries.
\end{theorem}

Since $1-(1-1/k)^k$ decreases to $1-1/e$ as $k\to\infty$, for any
$\rho\in(1-1/e,1]$ one can fix $k$ above any proposed population
threshold so that $1-(1-1/k)^k<\rho$.
Applying \cref{thm:query} with $\eta=\rho-\bigl(1-(1-1/k)^k\bigr)$ rules
out a $\rho$-MMS guarantee with success probability $2/3$ using
polynomially many value queries.

\subsection{Previous bounds for submodular valuations}\label{sub:introduction-previous}

The first three algorithms in \cref{tab:guarantees} operate directly on
integral bundles.
In the round-robin algorithm of Barman and Krishnamurthy, agents take turns
selecting a good of maximum marginal value.
Ghodsi, HajiAghayi, M.~Seddighin, S.~Seddighin, and Yami reassign
individual goods to increase the sum of agents' capped valuations.
In the bidding game of Ben Uziahu and Feige~\cite[Definition~22]{buf},
each agent stops bidding once she has spent a prescribed fraction of her
budget.

\begin{table}[!htbp]
\centering\small
\renewcommand{\arraystretch}{1.18}
\setlength{\tabcolsep}{4pt}
\begin{tabularx}{\linewidth}{@{}l l >{\raggedright\arraybackslash}X@{}}
\toprule
Source & MMS factor & Method and assumptions\\
\midrule
\cite{bk}~\cite[Theorem~3]{bk-full} & $0.21$ & Marginal round-robin, all $n$\\
\cite[Theorem~3.3]{ghs} & $1/3$ & Local search, all $n$\\
\cite[Corollary~5]{buf} & $10/27$ & Bidding with equal entitlements, all $n$\\
\cite[Theorem~28]{ckmv} & $(1-1/e-o(1))/2$ & Singleton reduction and forest rounding, all $n$\\
\cite[Theorem~26]{ckmv} & $1-1/e-\eps$ & Forest rounding if $v_i(\{g\})\le\eps\mu_i$ for all $i,g$\\
\midrule
\Cref{thm:main} & $1-1/e-\eps$ & Arbitrary singleton values, $n\ge n_0(\eps)$\\
\bottomrule
\end{tabularx}
\caption{Algorithmic guarantees for monotone submodular valuations.
The last two rows attain the same factor under different hypotheses.}
\label{tab:guarantees}
\end{table}

\paragraph{The loss of one good.}
In the uniform fractional allocation, each agent receives a $1/n$ share of
every good, evaluated by her expected value under independent rounding.
Barman and Krishnamurthy~\cite[Lemma~4]{bk-full} derived the $1-1/e$
guarantee by applying Vondr\'ak's welfare
bound~\cite[Section~5, Remark~2]{von08} to $n$ copies of an agent's
valuation.
Rounding each good independently, however, can incur severe loss: with $n$
goods where every nonempty bundle has value $1$, a given agent receives
nothing with probability $(1-1/n)^n$, even though giving one good to each
agent achieves exact MMS.

Chekuri, Kulkarni, Mehta, and Vondr\'ak~\cite[Lemmas~8 and~10]{ckmv}
circumvent this issue by canceling cycles in the fractional allocation and
rounding the resulting forest.
Each agent loses at most the value of her most valuable singleton, up to
sampling error, yielding the penultimate row of \cref{tab:guarantees}.
To handle large goods, their Algorithm~4 repeatedly allocates an agent a
singleton worth at least half her current uniform fractional value.
To see the role of this threshold, replace $1/2$ by $\lambda$: each
departing agent receives at least a $\lambda$ fraction, while forest
rounding preserves at least a $1-\lambda$ fraction for the remaining
agents.
Because removing one good intersects at most one part of every remaining
agent's MMS partition, her uniform fractional value stays at least
$(1-1/e)\mu_i$; balancing $\lambda$ and $1-\lambda$ yields $(1-1/e)/2$
up to sampling error.

Our proof decouples these two roles of the threshold.
A single good can be too valuable to risk losing during rounding yet
insufficient to satisfy an agent on its own.
We therefore allow an agent to retain a small set of such goods integrally
and round only the fractional completion of her bundle, capping marginal
values in the completion so that losing one good is inexpensive.
The central challenge is selecting these integral sets disjointly while
preserving enough residual value for every completion; \Cref{sec:overview}
explains how a large population makes this possible.

\paragraph{An upper bound on existence.}
Ghodsi, HajiAghayi, M.~Seddighin, S.~Seddighin, and
Yami~\cite[Theorem~3.1]{ghs} ruled out factors above $3/4$ for every
$n\ge2$.
Christodoulou, Christoforidis, Mastrakoulis, and
Sgouritsa~\cite[Theorem~5]{ccms} tightened this upper bound to $2/3$ for
three agents and extended the construction to every $n\ge2$ in the revised
full version~\cite[Theorem~5]{ccms-full}, using only two distinct coverage
valuations.

As in the XOS example, only the last agent disagrees with the others on
preferred pairings.
Choose colors $c_1,\ldots,c_n\in\{1,2,3\}$ such that $c_j\ne c_{j+1}$ for
every $j$ (with $c_{n+1}=c_1$).
For each $j\in[n]$, introduce a small good $g_j$ covering color $c_j$ and
a large good $G_j$; for the first $n-1$ agents, $G_j$ covers the two colors
other than $c_j$, whereas for the last agent, $G_j$ covers the two colors
other than $c_{j+1}$.
Each agent values a bundle by the number of distinct colors it covers and
thus has MMS $3$, achieved by pairing $G_j$ with $g_j$ (or with $g_{j+1}$
modulo $n$ for the last agent).

To exceed $2/3$ of her MMS, every agent must cover all three colors, which
requires at least two goods; since there are $2n$ goods in total, each
agent receives exactly two.
Because two small goods cannot cover three colors and only $n$ large goods
exist, each agent must receive one small good and one large good.
Each of the first $n-1$ agents must therefore receive a pair $\{g_i,G_j\}$
with $c_i=c_j$, forcing the multiset of labels $c_i$ on their small goods
to coincide with the multiset of labels $c_j$ on their large goods.
Consequently, the leftover pair $\{g_i,G_j\}$ also satisfies $c_i=c_j$,
leaving color $c_{j+1}$ uncovered for the last agent.

For $n=2$, this bound is tight by Christodoulou and
Christoforidis~\cite[Theorem~2 of the full version]{cc-leveled}.
For large populations, the gap between this upper bound and the limiting
guarantee of \cref{thm:main} is $1/e-1/3<0.035$.
Whether one can surpass $1-1/e$ without a query restriction remains open.

\subsection{Other related work}\label{sub:introduction-related}

\paragraph{Identical valuations.}
When all agents share the same valuation, their common MMS coincides with
the optimum of the max-min allocation problem.
Boehmer~\cite[Theorem~1.1]{boehmer} gave a $2/5$-approximation for any
number of agents with identical monotone submodular valuations: when
$m\ge n$, his algorithm first assigns the $n$ most valuable goods to
distinct agents and then greedily allocates the remaining goods by marginal
value to agents who have not yet met a target.

Even for identical coverage valuations given explicitly, a
$(1-1/e+\eps)$-approximation is NP-hard for every fixed $0<\eps\le1/e$.
Ben Uziahu and Feige~\cite[Appendix~A]{buf} noted this hardness for
approximating the MMS value, and Boehmer~\cite[Corollary~2.1]{boehmer}
established it for max-min allocation; both reductions build on the welfare
construction of Khot, Lipton, Markakis, and Mehta~\cite[Section~4]{klmm},
where a single partition gives \emph{every} agent high value in the
high-welfare case while the average value upper-bounds the minimum in the
low-welfare case.
Our query lower bound instead builds on the hidden-partition framework of
Mirrokni, Schapira, and Vondr\'ak~\cite[Theorem~2.1]{msv} and Vondr\'ak's
symmetry-gap construction~\cite{symgap,symgapfull}.

\paragraph{Restricted submodular valuations.}
Consider goods partitioned into multiple types, where an agent's value is
a sum over types of concave functions of the number of goods of each type
she receives.
Chekuri, P.~Kulkarni, R.~Kulkarni, and Mehta~\cite[Theorem~4.2]{ckkm} gave
a polynomial-time $1/2$-MMS algorithm for these separable piecewise linear
concave valuations.
In another restricted class, every marginal value belongs to $\{1,k\}$ for
a common $k>1$: Lin and Zhou~\cite[Theorems~5.5 and~5.6 of the full
version]{lz-bivalued} compute exact MMS allocations in polynomial time for
integer $k$, and obtain $1/\sqrt{2}$-MMS for real $k>1$ using
$\mathrm{poly}(n,m,\log k)$ value queries and arithmetic operations.

\paragraph{Unequal entitlements.}
The AnyPrice share of Babaioff, Ezra, and Feige~\cite{bef} admits a clean
distributional characterization~\cite[Definition~3.1 and
Proposition~3.2]{bef-full}: an agent with entitlement $b$ can claim the
largest value $z$ for which there exists a distribution over bundles worth
at least $z$ to her that includes each good with probability at most $b$.
For $b=1/n$, sampling a uniformly random part of an agent's MMS partition
shows that her AnyPrice share is at least her MMS.
Ben Uziahu and Feige~\cite[Corollary~5]{buf} gave a $1/3$-approximation to
the AnyPrice share for submodular valuations with arbitrary entitlements.

\paragraph{Envy and maximin shares.}
Feige and Fine~\cite[Proposition~3.5 and Theorem~7.3]{ff-efl} proved that
for submodular valuations there always exists a $0.142$-MMS allocation
that also satisfies EFL, a strengthening of envy-freeness up to one good
requiring that for every pair $i,j$ with $|X_j|\ge2$, there exists a good
$g\in X_j$ such that both $\{g\}$ and $X_j\setminus\{g\}$ have value at
most $v_i(X_i)$ to agent $i$.

\paragraph{Configuration LPs and exchanges.}
Our configuration LP builds on the relaxation of Bansal and
Sviridenko~\cite{bs} for the Santa Claus problem.
For additive MMS, Lin, Liu, Tao, Wu, and
Zhang~\cite[Sections~3.1--3.4]{lin-mms} exploit either slack in the LP or,
when slack is scarce, dual prices supported on prefixes of a common
ordering of the goods.
Under submodular valuations, however, a good's marginal value depends on
the bundle to which it is added.
We therefore bound the aggregate demand on each good separately while also
imposing an individual probability cap, as in the AnyPrice share.
With $N$ agents remaining, we allow each agent to request each good with
probability at most $2/N$, whereas her MMS partition requires only $1/N$;
this individual slack proves decisive even when the aggregate demand has no
slack (\cref{lem:dual-prices}).

Finally, whenever an exchange reallocates a good reserved for another
agent, we account for the cost of compensating its displaced owner, in the
spirit of Feng, Hu, Li, and Zhang~\cite{forest} for Nash social welfare;
in the MMS setting, however, we must explicitly construct a compensating
bundle for that owner within the same allocation.
\section{Technical overview}\label{sec:overview}

\begin{figure}[!htb]
\centering
\begin{tikzpicture}[
    x=1cm,y=1cm,>=Stealth,font=\small,
    panel/.style={draw=slateborder!56,fill=slatebg,rounded corners=3pt,line width=.55pt},
    agent/.style={circle,draw=accentblue,line width=.65pt,fill=accentblue,
       text=white,minimum size=5.8mm,inner sep=0pt},
    good/.style={rectangle,draw=accentteal,line width=.7pt,fill=white,
       text=accentteal!85!black,minimum size=5.6mm,inner sep=0pt},
    offer/.style={draw=accentblue!70,fill=white,rounded corners=2pt,
       minimum height=5.5mm,minimum width=19mm,inner sep=1pt},
    title/.style={font=\small\bfseries,text=accentblue,inner sep=0pt},
    link/.style={->,draw=slateborder,line width=.8pt},
    award/.style={->,draw=accentteal,line width=.85pt},
    words/.style={align=center,inner sep=0pt}]
% Only the parent good can be lost. The base is already assigned.
\path[panel,fill=white] (0,0) rectangle (16.30,-2.36);
\node[agent] (r) at (.68,-1.18) {$r$};
\node[good]  (p) at (2.15,-1.18) {$p$};
\node[agent] (i) at (3.62,-1.18) {$i$};
\node[good]  (u) at (5.30,-.66) {$u$};
\node[good]  (v) at (5.30,-1.70) {$v$};
\draw[award] (p)--(r);
\draw[slateborder,densely dashed,line width=.8pt] (p)--(i);
\draw[award] (u)--(i);
\draw[award] (v)--(i);
\node[title] at (11.00,-.51) {Forest rounding with a fixed base \quad \S\ref{sub:bases-uniform}};
\node[words] at (11.00,-1.45)
  {Pipage rounding leaves a forest. Agent $i$ keeps $B_i$\\
   and receives $u,v$. Losing her share of $p$ reduces\\
   her proxy value by at most $\Delta$.};
\draw[link] (3.90,-2.36)--(3.90,-2.94);
% The two highlighted hard goods come from different witnesses.
\path[panel] (0,-2.94) rectangle (7.80,-7.10);
\path[panel] (8.50,-2.94) rectangle (16.30,-7.10);
\node[title] at (3.90,-3.40) {Recombine witnesses \quad \S\ref{sub:bases-recombination}};
\node[title] at (12.40,-3.40) {Match the bases \quad \S\ref{sec:matching}};
\draw[link] (7.80,-5.01) -- (8.50,-5.01);
\node[good,fill=accentteal,text=white] at (1.13,-4.28) {$a$};
\node[good] at (2.06,-4.28) {$b$};
\node[good] at (1.13,-5.12) {$c$};
\node[good,fill=accentteal,text=white] at (2.06,-5.12) {$d$};
\node at (3.11,-4.28) {$S_1$};
\node at (3.11,-5.12) {$S_2$};
\draw[link] (3.76,-4.70)--(4.44,-4.70);
\node[offer,minimum width=22mm] at (5.95,-4.70) {$(\{a,d\},\by_i)$};
\node[words] at (3.90,-6.27)
  {Pick one hard good per column.\\
   Sample the pooled soft goods $S_1\cup S_2$.};
\node[offer] (e1) at (10.37,-4.11) {$\{1\}\cup B_1$};
\node at (10.37,-4.68) {$\vdots$};
\node[offer] (en) at (10.37,-5.39) {$\{N\}\cup B_N$};
\node[good] (g) at (14.71,-4.75) {$g$};
\draw[link] (e1.east) -- node[above,sloped,inner sep=2pt] {$2/N$} (g);
\draw[link] (en.east) -- node[below,sloped,inner sep=2pt] {$2/N$} (g);
\node[words] at (12.40,-6.27)
  {Each completion requests $2/N$ of $g$.\\
   Total demand is $2$, but supply is $1$.};
\draw[link] (12.4,-7.10) -- (12.4,-7.68);
\path[panel,fill=white] (0,-7.68) rectangle (16.30,-9.24);
\node[title] at (8.15,-8.13)
  {Configuration LP on whole bundles \quad \eqref{eq:configuration-1}};
\node[words] at (8.15,-8.78)
  {Minimize peak demand subject to each agent requesting each good with probability at most $2/N$.};
\draw[link] (3.90,-9.24) -- (3.90,-9.82);
\draw[link] (12.40,-9.24) -- (12.40,-9.82);
\path[panel,draw=accentteal!60,fill=tealbg] (0,-9.82) rectangle (7.80,-12.31);
\path[panel,draw=accentblue!60,fill=accentblue!5] (8.50,-9.82) rectangle (16.30,-12.31);
\node[title,text=accentteal] at (3.90,-10.27)
  {Spare capacity \quad \S\ref{sec:configuration}};
\node[title] at (12.40,-10.27)
  {Near capacity \quad \S\S\ref{sec:scarcity}--\ref{sec:two-stocks}};
\node[words] at (3.90,-11.39)
  {Serve a small group first. Match bases\\
   and round completions. Use the reserve\\
   for agents who still need bundles.};
\node[words] at (12.40,-11.39)
  {Use prices to identify scarce goods.\\
   Cover the shortage by exchanges that\\
   compensate the displaced agents.};
\draw[slateborder,line width=.8pt] (3.9,-12.31) -- (3.9,-12.74) -- (12.4,-12.74) -- (12.4,-12.31);
\draw[link] (8.15,-12.74) -- (8.15,-13.20);
\node[words] at (8.15,-13.58)
  {\textbf{One allocation for all agents}\qquad $v_i(X_i)\ge(1-1/e-\eps)\mu_i\quad(i\in[n])$\qquad \S\ref{sec:algorithm}};
\end{tikzpicture}
\caption{Overview of the argument for large $N$. Even when the bases are disjoint, their fractional completions can jointly demand more than one unit of a good $g$. In the value-oracle model, we use continuous greedy
(\cref{sec:completion}) and replace the configuration LP with price tests
(\cref{sub:prices-prices}).}
\label{fig:route}
\end{figure}
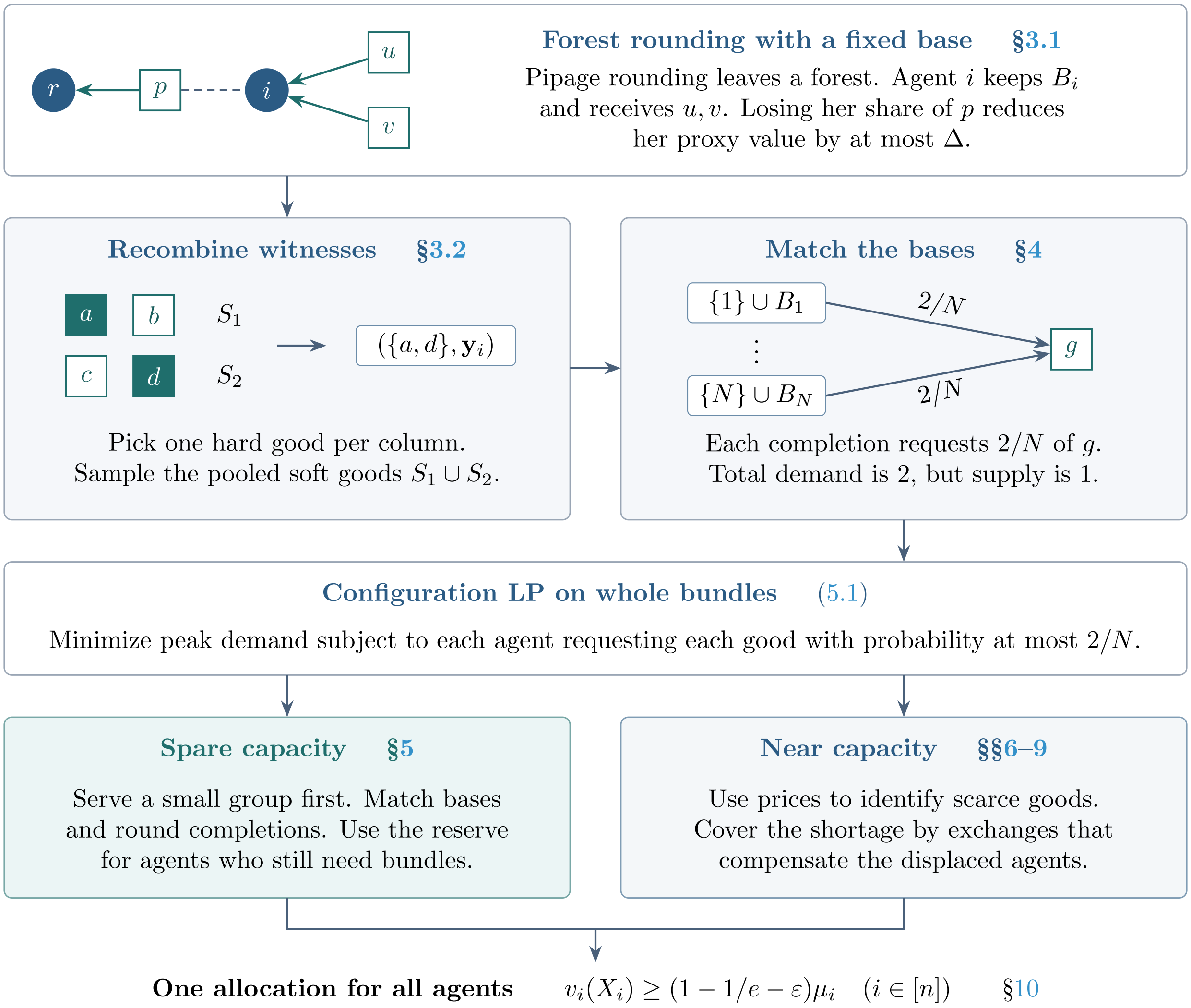

We build on the forest rounding algorithm of Chekuri, Kulkarni, Mehta, and
Vondr\'ak~\cite[Theorem~26]{ckmv}, which already computes a
$(1-1/e-\eps)$-MMS allocation whenever every good is small, meaning
$v_i(\{g\})\le\eps\mu_i$ for all $i$ and $g$.
Our goal is to reduce general instances to a regime in which only small
marginal values are exposed to rounding loss (\cref{fig:route}).
For clarity, we first assume that the positive shares $\mu_i$ and the
partitions attaining them are known, and that multilinear extensions can
be evaluated exactly.

To see why small goods suffice, consider the uniform fractional allocation
giving each agent a $1/n$ share of every good.
Independent sampling at these rates yields expected value at least
$(1-1/e)\mu_i$ for every agent $i$~\cite[Lemma~4]{bk-full}
(\cref{sub:bases-uniform}).
The first step toward a simultaneous guarantee is nonuniform pipage
rounding~\cite[Theorem~4, Algorithm~1, and Lemma~8]{ckmv}.
Along any cycle in the bipartite graph of positive shares, each agent
trades a fraction of one incident good for a fraction of the next, with
trade ratios chosen per good so that no agent incurs a first-order loss.
By submodularity, each agent's expected value is convex along this trade,
allowing us to move to an endpoint where an edge disappears; repeating
this step leaves a forest.
Rooting each tree at an agent and assigning every good to its parent
ensures that each agent receives all of her child goods and loses at most
her share of her single parent good---a loss of at most $\eps\mu_i$ when
all goods are small.

For arbitrary goods, losing even a single good can be prohibitively costly.
The algorithm of~\cite{ckmv} therefore repeatedly assigns an agent any
singleton worth at least half her current uniform fractional value.
Because each removal disrupts at most one part of every other agent's MMS
partition, each remaining agent retains uniform fractional value at least
$(1-1/e)\mu_i$.
Once no such singleton remains, forest rounding incurs a loss of at most
half this value; balancing the two terms yields $\tfrac12(1-1/e-o(1))$
after accounting for sampling~\cite[Algorithm~4 and Theorem~28]{ckmv}.

Simply raising the singleton threshold leaves more high-value goods
vulnerable to rounding.
For example, a good worth $\mu_i/2$ is too valuable to risk losing in
rounding, yet too small to satisfy agent $i$ on its own.
Our key idea is to assign her such goods integrally while still allowing
her to participate in the fractional allocation.
More generally, we assign each agent $i$ a bounded integral set $B_i$ of
goods---her \emph{base}---and apply rounding only to a fractional
\emph{completion} $\by_i$.

\smallskip\noindent\textbf{Capping the rounding loss.}\quad
Fixing the base protects its value, yet large goods may still remain
outside it.
To make forest rounding safe, we normalize
$f_i(S)=\min\{1,v_i(S)/\mu_i\}$ and cap every marginal value in the
completion at $\Delta\ll\eps$.
Specifically, the modular convolution~\cite[Proposition~B.4]{bach} defines
the submodular proxy
\begin{equation}\label{eq:overview-proxy}
 \phi_i(B,S)=\min_{D\subseteq S}
       \bigl\{f_i(B\cup D)+\Delta|S\setminus D|\bigr\},
 \qquad G_i(B,\by)=\E\phi_i(B,R_{\by}),
\end{equation}
where $R_{\by}$ includes each good $g$ independently with probability
$y_g$.
Setting $D=S$ gives $\phi_i(B,S)\le f_i(B\cup S)$, while retaining the
same minimizer upon adding a good caps its marginal contribution at
$\Delta$.
Consequently, forest rounding loses at most $\Delta$ in proxy value,
regardless of how large individual singletons may be
(\cref{lem:capped-rounding}).

Although the cap controls the rounding loss, it can itself destroy value:
a good worth $\mu_i/2$ contributes only $\Delta$ on its own in the
completion, compared to $1/2$ in the base.
To see how a bounded base prevents any loss on a part of agent $i$'s MMS
partition, order the goods in that part arbitrarily and place into the base
every good whose marginal contribution in this order exceeds $\Delta$.
Fewer than $1/\Delta$ such \emph{hard} goods exist.
By diminishing returns, deleting any subset of the remaining \emph{soft}
goods reduces value by at most the sum of their original marginals, which
is covered by the penalty of $\Delta$ per deleted good in
\eqref{eq:overview-proxy}.

Each agent can thus preserve the full value of any single part of her
partition; the challenge is that a good placed in one agent's base may be
needed in another agent's base or completion.
Allowing $\Delta\mu_i$ for estimation error, our objective is to find
pairwise disjoint bases and fractional completions over the remaining goods
satisfying
\begin{equation}\label{eq:overview-goal}
  \sum_i y_{ig}\le 1\quad\text{for every good }g,
  \qquad
  G_i(B_i,\by_i)\ge1-1/e-\eps+2\Delta\quad\text{for every agent }i.
\end{equation}

While the rounding guarantee holds for every $n$, we leverage the large
population to find compatible choices.
We first compute a maximum matching assigning agents to distinct singletons
worth at least $a_s$ times their MMS, where $a_s$ lies just below $1-1/e$
(\cref{sub:bases-recombination}).
If $N$ agents remain unmatched, each can extend $N$ untouched parts of her
MMS partition to a partition of the remaining goods, since each assigned
singleton intersects at most one part; we refer to these parts as
\emph{witnesses}.
Note that $N$ may be as small as $1$ even when $n$ is large.
For bounded $N>0$, we exploit the abundance of singleton recipients,
providing $N$ of them with acceptable replacement bundles and using their
freed singletons to complete the unmatched agents' bundles
(\cref{lem:donors}).

\smallskip\noindent\textbf{Matching the bases.}\quad
When $N$ is large, each agent's witnesses induce a distribution over pairs
$(B_i,\by_i)$ meeting the value requirement in \eqref{eq:overview-goal}.
Viewing each pair as a hyperedge $\{i\}\cup B_i$ carrying completion
$\by_i$ and weighted by its probability, a hypergraph matching selects
pairwise disjoint bases across agents.
Our matching lemma requires that every pair of vertices has small total
weight of incident edges, i.e., small \emph{codegree}.
Sampling a witness uniformly at random fails this requirement, yielding
codegree $1$ if two hard goods co-occur in a witness for every agent.

To break this correlation, we recombine witnesses.
For instance, if each witness contains two hard goods, we place them into
two columns and sample one good independently from each column: every good
retains marginal probability $1/N$, while every pair occurs with
probability at most $1/N^2$.
More generally, we group $q=\Omega(N)$ witnesses having the same number of
hard goods, draw one good uniformly and independently from each hard
column, and include each good in the union of their soft parts
independently at rate $t/q$ for $t<1$ close to $1$.
By the uniform-share bound and rounding each column independently to a
uniform singleton~\cite{bk-full,calinescu}, we obtain
$\E_B G_i(B,\by)\ge 1-(1-t/q)^q\ge 1-e^{-t}$.
Choosing $t$ so that $1-e^{-t}$ exceeds our value threshold by a constant,
and noting that $G_i\le 1$, ensures that a constant fraction of bases pass.
Even after discarding failing bases, every pair of hard goods has
probability $O(1/N^2)$ per agent, giving codegree $O(1/N)$ across all
agents.

Small codegrees enable us to match the bases, yet the accompanying
completions can still demand twice the available supply of a good
(\cref{fig:route}).
Two obstacles arise here.
First, even a rare overload could invalidate every option for a particular
agent, so we require load estimates \emph{conditional} on selecting her
edge.
Whereas Ehard, Glock, and Joos~\cite[Theorems~1.2 and~1.3]{egj} control
aggregate matching statistics, we establish relative probability estimates
for individual tuples of disjoint edges (\cref{lem:relative-selection}).
Dividing the two- and three-edge estimates by the selection probability of
a fixed edge bounds the conditional mean and variance of the load from all
other edges, which we use when rounding exchanges in
\cref{lem:ticket-rounding}.

Second, conditioning on passing bases can push the expected load of a good
above $1$ (combining bases and completions).
Grouping witnesses of similar prices prior to recombination bounds the
price of \emph{every} surviving choice.
If a fraction $s_g$ of agents treat good $g$ as soft, varying the prices
and applying a separating hyperplane argument bounds its expected load by
$1+\xi-(1-t)s_g$ for any fixed $\xi>0$ and sufficiently large $N$
(\cref{lem:ordinary-choices}).
Rescaling weights by $1/(1+\xi)$ restores supply feasibility but leaves
each agent with total weight strictly below $1$, and even a vanishing
deficit is fatal: if every agent's base requires one of the same $N-1$
goods, uniform choices incur load $N/(N-1)$, yet every matching leaves an
agent unserved.

To serve every agent, we must look beyond witness recombination.
Returning to whole bundles, we minimize peak load as in the additive
setting~\cite{lin-mms}.
Our configuration LP~\eqref{eq:configuration-1} optimizes over
distributions on bundles of $f_i$-value at least $b_p$ (just below
$1-1/e$), subject to each agent requesting each good with probability at
most $2/N$.
Uniform witnesses achieve load $1$ while using only half of this individual
allowance.

\smallskip\noindent\textbf{Spare capacity or common prices.}\quad
If the configuration LP saves a constant fraction of capacity on every
good, we first serve a small random subset of agents.
This step reduces both remaining demand and remaining supply, with a key
asymmetry: demand drops only when an agent is actually served, whereas even
a failed request blocks goods.
On goods that are hard for most agents, we use the LP distributions to keep
the blocking probability strictly below the fraction of agents served
(\cref{lem:load-with-slack}).
On all other goods, the soft-good saving $(1-t)s_g$ allows us to replace
early requests with independent samples at rate $C/N$ for a large constant
$C$.
We can therefore afford to set aside a reserve of goods in advance; since
the set of agents needing the reserve is revealed only after matching and
rounding, we partition the reserve into disjoint packets capable of
serving \emph{any} sufficiently small fraction of agents
(\cref{lem:disjoint-packets,prop:spare-capacity}).

When the LP has insufficient slack, its dual reveals which goods are
scarce, producing common prices together with a small individual price
correction for all but a small fraction of agents (\cref{lem:dual-prices}).
Indeed, each unit of correction costs $2/N$ in the dual objective yet
contributes only $1/N$ on average over an agent's witnessing partition.
Under these corrected prices, every bundle of value at least $b_p$ costs at
least $1$, while an agent's $N$ witnesses have total cost at most
$(1+\alpha)N$ for arbitrarily small $\alpha$.

Consequently, almost every witness has price close to $1$.
In a witness of price $1+x$, removing any good priced above $x$ lowers the
bundle's value below $b_p$, incurring a loss strictly greater than $1/3$.
Since disjoint deletion losses sum to at most $1$, at most two goods in
such a witness can be so costly.
Combined with submodularity and the initial singleton matching, this forces
a rigid global structure: the common prices pinpoint a set of scarce goods
and a single integer $j\in\{1,2\}$ such that almost every witness of almost
every agent contains exactly $j$ scarce goods (\cref{prop:common-stock}).

Consider again a shortage of a single good, with $j=1$ and $N-1$ scarce
goods.
Alice might avoid using a scarce good by taking a good earmarked for Bob's
completion, but if Bob must then claim a second scarce good, no net
shortage has been resolved.
Following Feng, Hu, Li, and Zhang~\cite{forest}, we price the cost of
displacing Bob directly into the selection of Alice's bundle, while also
finding Bob a valid replacement under his own valuation.
When many alternatives exist, \cref{sec:one-head} routes replacements via a
flow for bounded shortages and applies the conditional matching bounds of
\cref{lem:ticket-rounding} for growing shortages.

For $j=2$, we must additionally track which pairs of scarce goods are
compatible.
We extract nearly $N$ disjoint \emph{designated pairs} for almost every
agent.
After setting aside a small set of exceptional agents, a structural
dichotomy emerges: either missing pairs incident to a designated endpoint
can be repaired via endpoint exchanges, or almost all agents can utilize
nearly all pairs crossing a common cut, possibly augmented with extra goods
(\cref{prop:pair-graphs}).
In the cut case, eliminating the aggregate shortage can still leave one
side in deficit, so we account separately for net savings on each side and
for transfers across the cut (\cref{lem:signed-balance}).
Treating agents as colors, we complete the allocation via a rainbow
matching~\cite{cps} that leaves sufficiently few pairs to repair from the
reserve (\cref{sec:rainbow}).

\smallskip\noindent\textbf{Using only value queries.}\quad
The argument above refers to the agents' MMS partitions, which a value
oracle does not reveal.
Instead, we use these hidden partitions solely to certify that a search
over a much smaller family must succeed.
For instance, we guess the number and price bounds of the hard positions in
a large collection of witnesses; their average incidence vector provides a
feasible target direction for a variant of continuous
greedy~\cite{calinescu}.
This yields, in polynomial time, a list of interchangeable goods for each
position such that every choice of one good per list works with the same
fractional completion (\cref{lem:lists,lem:local-search}), allowing us to
defer the assignment of individual goods to a bipartite matching.

Even with these local choices, solving an LP over exponentially many
bundles remains infeasible; we replace it with price tests.
Given a price vector, we split each witness into its expensive goods and a
tail of cheap goods, and replace each unknown tail by a random sample drawn
from \emph{all} cheap goods.
For any $0<a<1-1/e$, the sampling rates needed to achieve expected value at
least $a$ across the witnesses sum to at most $-\log(1-a)<1$
(\cref{lem:heterogeneous-completion}), saving a constant fraction of the
total price of the cheap goods.
When cheap goods carry only a small share of the total price, we can afford
higher sampling rates and search directly for low-cost bundles.
If few agents pass this test, its failure bounds the fractional packing of
cheap bundles for each remaining agent, and LP duality yields the
individual price corrections required by \cref{prop:price-completion};
otherwise, multiplicative price updates~\cite{ahk} generate sufficient
average slack for early service (\cref{prop:common-price}).

Finally, we replace the unknown shares $\mu_i$ with positive targets $t_i$.
A failed search alone does not certify that $t_i>\mu_i$; for example, the
search for low-cost bundles can fail even at an agent's true MMS.
Following Barman and Krishnamurthy~\cite{bk,bk-full}, we lower $t_i$ only
when agent $i$ fails a test that is \emph{necessary} for her: given
accurate estimates, her own MMS partition guarantees success whenever
$t_i\le\mu_i$, regardless of all other agents' targets.
Because each trial recomputes the singleton matching, the residual market
size $N$ may vary; we therefore fix the cutoff $N_*(\eps)$ for large
residual markets first, and then choose $n_0(\eps)$ large enough that
\cref{lem:donors} applies for every $N<N_*$.
Consequently, each trial may abstain yet makes progress with constant
probability at every target vector (\cref{lem:trial}).
Starting from valid upper bounds on the shares and decreasing only
certified overestimates by a fixed multiplicative factor,
\cref{alg:target-descent} terminates with a valid allocation after
$O_\eps(n\log(m+2))$ successful steps.
\section{Capped forest rounding and recombination of witnesses}\label{sec:bases}

\subsection{Uniform shares and capped forest rounding}\label{sub:bases-uniform}

For positive targets $\bt=(t_i)_{i\in[n]}$ set
$f_i(S)=\min\{1,v_i(S)/t_i\}$ and use this $f_i$ in \eqref{eq:overview-proxy}.
A target is \emph{valid} for $i$ if $t_i\le\mu_i$, equivalently if
she has $n$ disjoint sets of $f_i$-value one, called \emph{unit witnesses}.
By monotonicity we can extend them to a partition. For existence
take $t_i=\mu_i$, replacing zero-share agents by copies of a
positive-share agent. If all shares vanish we are done.
Capping preserves diminishing returns by limiting marginals to the remaining room.

We identify a good with its singleton and use juxtaposition for union.
Write $R_q(L)$ for the subset of $L$ including each good independently
with probability $q$. Logarithms are natural unless indicated.

For monotone submodular $f$ write $f(A\mid C)=f(C\cup A)-f(C)$.
Call successive marginals $d_g$ in $W$ above $C$ its
\emph{chain weights}~\cite[Proposition~3.2]{bach}. Omitting predecessors gives
$\sum_{g\in A}d_g\le f(A\mid C)\le\sum_{g\in A}f(g\mid C)$ for $A\subseteq W$.
Equality on the left for $W$ bounds deletions by deleted weight.
At equal rates the all-or-none draw minimizes expected gain.
At $1/|W|$ a uniform singleton maximizes it~\cite[Lemma~3.7]{calinescu}.

Extend the uniform-share comparison~\cite{bk} (\cite[Lemma~4]{bk-full})
by sampling $q$ disjoint unit witnesses independently at rate $p$,
giving mean $1-(1-p)^q$. Splitting each coin into independent item
coins can only help given the others~\cite[Section~5, Remark~2]{von08}.

For a product sample $P$ of rates $p_g$ and sets $A_j$ with weights
$w_j\ge0$, suppose $(1-p_g)\sum_{j:g\in A_j}w_j\le Lp_g$ for each $g$,
$L\ge0$. Then $\sum_jw_j\E f(A_j\mid C\cup P)\le L\E f(P\mid C)$.
Multiply each condition by $f(g\mid C\cup(P\setminus\{g\}))$ and average
to compare insertions with deletion losses, then sum by the chain bounds.
Probability weights allow arbitrary draws independent of $P$.

\begin{lemma}\label{lem:capped-function}\label{lem:capped-rounding}
The convolution~\cite[Proposition~B.4]{bach} $\phi_i$ in \eqref{eq:overview-proxy}
at $\Delta>0$ is normalized, monotone and jointly submodular on
separate copies. Disjoint bases with shares on unused goods satisfying
$\sum_i y_{ig}\le1$ extend disjointly to values at least $G_i(B_i,\by_i)-\Delta$.
If all means exceed a given $s\ge0$ by at least $2\Delta$,
randomized polynomial-time rounding attains $s$ with high probability.
\end{lemma}
\begin{proof}
A second copy adds zero, preserving diminishing returns in $f_i(B\cup D)$.
Since $\Delta(|S|-|D|)$ is modular, apply submodularity to minimizing
triples, whose union and intersection remain feasible.
Restricting a minimizer gives monotonicity, retaining it caps completion
gains at $\Delta$, and $D=S$ gives $\phi_i(B,S)\le f_i(B\cup S)$.
Only normalization needs $f_i(\varnothing)=0$.

Apply forest rounding~\cite[Theorem~4, Algorithm~1 and Lemma~8]{ckmv}
to $\phi_i(B_i,\cdot)-f_i(B_i)$, assigning excess supply to a zero-valued
agent. Cycle cancellation weakly increases each mean. Assigning goods
to parents in the agent-rooted forest costs at most one singleton per agent.
Submodular minimization~\cite{iff,schrijver} gives exact queries
(\cref{sub:sampling-scores}). With high probability the algorithm~\cite[Theorem~7
and Lemma~10]{ckmv} additionally loses at most an inverse-polynomial
fraction of each agent's largest residual singleton.
Pad with zero-valued agents and goods if needed for success probability
$1/2$. For risk $\rho\in(0,1)$ verify disjointness and values at $s$
in up to $\lceil\log_2(1/\rho)\rceil$ independent attempts,
reporting failure on exhaustion.
\end{proof}

If singletons are worth at most $\Delta=\eps$, the cap changes
nothing. Empty bases and uniform shares give
$1-(1-1/n)^n-\eps\ge1-1/e-\eps$~\cite[Claim~25 and Theorem~26]{ckmv}.

\subsection{Recombining private witnesses}\label{sub:bases-recombination}\label{sub:bases-loads}

We use different thresholds for the singleton matching, the tests
on fractional bundles and the final allocation. We may decrease
$\eps$ to a rational. Set $\ell=\min\{10^{-6},\eps/100\}$ and choose
rational scores in the order
\begin{equation}\label{eq:preliminaries-1}
 \tfrac12<1-1/e-20\ell\le a_0<a_{\mathrm P}<a_s<T<T'<A<b_p
     <a_1<b<a_{\mathrm U}<1-1/e<t_g=\tfrac{13}{20}.
\end{equation}
For $a_0$ through $a_{\mathrm U}$ approximate $1-1/e-j\ell$ within
$\ell/100$ for $j=20,19,18,17,16,15,13,11,9,5$, respectively, rounding
$a_0$ up. The alternating series for $e^{-1}$ suffices. The gaps
pay for estimation, deletion and rounding. For example, an offer
compared at $T'$ is tested at $T$, and payments at $a_{\mathrm P}$
leave room for final verification at $a_0$. The singleton cutoff
satisfies $a_s<2(1-b_p)$. We can test a pair above $1-1/e$ since
we use only passing pairs, with
$t_g<\min\{2/3,1-b_p/2,2(1-b_p)\}$.

Match as many agents as possible to distinct singletons of $f_i$-value
at least $a_s$, adapting the singleton reduction~\cite[Claim~27 and Algorithm~4]{ckmv}.
Suppose $N>0$ agents remain with goods $M$. By maximality all
remaining singletons have value below $a_s$ for these agents.
The $n-N$ assigned goods meet at most $n-N$ parts of any valid
agent's partition. Extend $N$ untouched parts to a partition of $M$,
even if all other targets are too high. We call this residual market
$([N],M)$ \emph{clean}.

Set $u=(b_p-a_{\mathrm P})/8$, $a=a_{\mathrm P}+6u$, $0<\Delta<u$.
Order each witness arbitrarily to define its chain weights.
Write $H_i,\mathcal F_i$ for hard ($d_g>\Delta$) and soft goods.
Each witness retains unit value under $\phi_i$ by the deletion bound, with at most
$K_0=\lceil1/\Delta\rceil$ hard goods.

A \emph{menu} $e$ offers disjoint $w$-element lists and a common
completion $\by_e$ outside them. A transversal takes one good per
list. Write $\ell_{eg}=1/w$ on listed goods, $y_{eg}$ elsewhere.

\begin{lemma}\label{lem:lists}
If $k$ independent positions with atoms at most $D/N$ pass a test
with probability at least $p>0$, then $w$ independent draws per position
give distinct goods and all transversals passing with probability at least
$p^{w^k}-\binom{kw}2D/N$. Zeroing listed goods in a product
completion of rates at most $D/N$ costs each transversal at most $kwD/N$
in mean for scores in $[0,1]$.
\end{lemma}
\begin{proof}
Duplicate one position at a time. Given the others the probability
of all transversals passing becomes its $w$th power. Apply Jensen
successively and union bounds for collisions and completion hits.
\end{proof}

\begin{lemma}\label{lem:ordinary-choices}
Fix $\xi>0$, integer $w\ge1$ and $0<t<1$ with $1-e^{-t}>a$.
For large $N$ each agent with $N$ unit parts admits a law $P_i$ on
menus with at most $K_0$ hard lists and soft rates $\le D/N$, for a
constant $D$ independent of $N,|M|$. Every transversal $B$ has
$G_i(B,\by_e)\ge a$, and the expected loads satisfy
\begin{equation}\label{eq:bases-5}
 N\E_{P_i}\ell_{eg}\le1+\xi-(1-t)\one_{\{g\in\mathcal F_i\}} .
\end{equation}
\end{lemma}
\begin{proof}
Fix nonnegative prices $\bp$ with $p(S)=\sum_{g\in S}p_g$ and $p(M)=N$.
Discount soft prices by $t$. The mean witness price is
$\bar c=(p(H_i)+tp(\mathcal F_i))/N\le1$.
By Markov at least $\xi/(2+\xi)$ of the witnesses cost at most
$\bar c+\xi/2$. Group them by the number of hard goods, their prices
in order and the discounted total price of their soft goods, rounding
each price up to a multiple of $\xi/(2(K_0+1))$.
Of the $P=O_{\Delta,\xi}(1)$ possible profiles, one covers
$q\ge\beta N$ witnesses, $\beta=\xi/((2+\xi)P)$.

Draw a uniform good independently from each hard column and sample
the union of the soft goods at rate $t/q$. Every resulting base plus
the expected completion costs at most the sum of the rounded prices,
hence at most $\bar c+\xi$. This price argument also holds for $t=1$.
On $\phi_i$, sampling all goods of these witnesses at rate $t/q$
gives mean at least $1-(1-t/q)^q$ by \cref{sub:bases-uniform}.
Raising hard rates to $1/q$ and rounding each column to a uniform
singleton~\cite[Lemma~3.7]{calinescu} can only increase the mean,
so $\E_B G_i(B,\by)\ge1-e^{-t}$.
Thus $G_i\ge a$ with probability at least $\lambda=(1-e^{-t}-a)/(1-a)$.
Condition $w$ draws per column on the event in \cref{lem:lists},
of probability at least $\lambda^{w^{K_0}}/2$.
Pair probabilities in a uniform transversal are at most $1/q^2$ before
conditioning by independence, hence at most $D/N^2$ afterwards with
$D=\max\{t/\beta,2/(\lambda^{w^{K_0}}\beta^2)\}$.

If no mixture satisfies \eqref{eq:bases-5}, separate the convex
hull of these finitely many mean loads from the lower orthant.
Scaling the nonnegative separating prices to total $N$ contradicts
the budget $\bar c+\xi$.
\end{proof}

\section{Hypergraph matching and rounding}\label{sec:matching}

A \emph{ticket} is a hyperedge $e=\{i\}\cup B_e$ specifying an owner
$i$ and a base $B_e$. We allow parallel copies. The weighted codegree
of two distinct vertices is the sum of the weights of tickets containing
both. To control loads conditional on selecting one ticket, we need
relative estimates for individual tuples beyond the aggregate
statistics of Ehard, Glock and Joos~\cite{egj}.

\begin{lemma}\label{lem:relative-selection}
Fix integers $r,d\ge1$, $0<\eta<1$ and sufficiently small $\delta_*>0$.
For explicit tickets of size at most $r$ with nonnegative weights
$x_e$, weighted degrees at most one, weights and weighted codegrees
at most $\delta_*$, \cref{alg:relative-selection} gives a matching $\cM$
with common $1-\eta<c<1$ using polynomially many independent biased
coins, or polynomial time with fair bits for rational inputs.
\begin{enumerate}[leftmargin=*,label=(\ref{lem:relative-selection}\ablue{\alph*}),ref=\thelemma\alph*]
\item\label[property]{prop:relative-joint}
For $j\le d$ disjoint positive-weight tickets,
\begin{equation}\label{eq:matching-1}
 \Pr[e_1,\ldots,e_j\in\cM]=c^j(1+O_{r,d,\eta}(\delta_*))\prod_a x_{e_a}.
\end{equation}
\item\label[property]{lem:conditional-load}
For $d\ge3$, $z_e\ge0$, $Z=\sum_{e\in\cM}z_e$, $B=\sum_e x_ez_e$,
$\E Z=cB(1+O(\delta_*))$ and $\Var Z=O(\delta_*B^2+B\max_e z_e)$,
also given selection of one positive-weight ticket when both sums omit tickets meeting it.
\end{enumerate}
\end{lemma}

\begin{algorithm}[!htbp]
\caption{Relative selection of bounded-rank tickets}\label{alg:relative-selection}
\begin{algorithmic}[1]
\Require Tickets as in \cref{lem:relative-selection}. Fix rational $0<\tau\le\eta/(4r)$,
$p_s=e^{-s\tau}$ and integer $L$ with $p_L\le\eta/4$, depending only on $r,\eta$.
\Ensure A matching $\cM$.
\State Pad tickets privately to size $r$. Raise degrees to one by dummy singletons. Activate all vertices.
\For{$s=0,\ldots,L-1$}
  \State Independently on each fully active $e$ including dummies draw
  $\mathrm{Poisson}(\tau x_e p_s^{1-|e|})$ proposals capped at two.
  \State Keep isolated real proposals. Retire all proposal endpoints.
\EndFor
\State \Return all kept tickets without padding.
\end{algorithmic}
\end{algorithm}

\begin{proof}
The probability that a bounded positive-weight matching $D$ is
selected at prescribed rounds $t_e<s$ and a bounded disjoint set $B$
survives $s$ rounds is
$(1+O(\delta_*))p_s^{|B|}\prod_{e\in D}\tau x_ep_{t_e}e^{-r\tau}$.
Induct from $s=0$. Given this event any bounded $A$ outside $B\cup V(D)$
survives with probability $p_s^{|A|}(1+O(\delta_*))$, by enlarging $B$
and dividing.

Thus the active Poisson rate $Y$ touching $B$ has mean
$\tau|B|+O(\delta_*)$ and variance $O(\delta_*)$. Indeed survival
cancels $p_s^{1-|e|}$ also in pairs disjoint outside $B$.
By unit degrees and codegrees, tickets meeting $B\cup V(D)$ at least twice
have total weight $O(\delta_*)$, as do pairs touching $B$ and
overlapping outside it in product weight.

Selecting prescribed disjoint tickets with padded vertices in $B$ and preserving its other
vertices requires one proposal each and no others touching $B$,
with probability $\E e^{-Y}$ times the product of their rates. Taylor gives $\E e^{-Y}=e^{-\tau|B|}(1+O(\delta_*))$, proving
the induction since each new ticket replaces $p_{s+1}^r$ by
$\tau x_ep_s e^{-r\tau}$. Summing over times gives \eqref{eq:matching-1}
with $c=\sum_{s<L}\tau p_s e^{-r\tau}\in[(1-\eta/4)^2,\tau/(e^\tau-1)]$.
Conditioning cancels the fixed weight. Singles give the mean,
disjoint pairs contribute $O(\delta_*B^2)$ to variance, intersecting
pairs nonpositive covariance and diagonals at most $(\max z_e)\E Z$.

For at most $m_0$ draws use relative precision $\delta_*/m_0$
per capped probability, preserving every path within $1+O(\delta_*)$.
Taylor and dyadic rounding suffice since bounded means $a>0$ give
probabilities $\Omega(a^2)$. Keep zeros exact.
\end{proof}

\subsection{Rounding several classes of tickets}\label{sub:matching-rounding}\label{sub:matching-conditioning}

\begin{lemma}\label{lem:ticket-rounding}
Fix finitely many classes, hard rank at most \(r\) including the owner and
at most \(b\) monotone submodular tests into \([0,1]\) per payment.
Require mandatory goods and fixed slack below one in combined
preliminary, hard and soft load per good. Fix zero--one purchase
charges per \emph{stock} of goods given owner, mode, indexed program and hard tuple.

Ordinary tickets \(e\) have weights \(x_e\) totaling at most one
per owner per mode and product completions \(\by_e\) off hard
sets \(H_e\) containing all mandatory goods. Require fixed mean
buffer \(s>0\), soft gains at most \(\Delta\), and weights, codegrees
and soft rates \(o(1)\). In the ordinary case each owner has a single mode.
In the protected variant below there are no preliminary offers,
and each owner independently realizes exactly one mode
(possibly inactive). For a ticket \(e\) of owner \(i\) indexed
by mode \(m\), use the conditional weight \(x_{e\mid m}\)
in that mode and the nominal weight
\(x_e=\Pr[M_i=m]x_{e\mid m}\) for all nominal loads and counts,
where \(M_i\) denotes the realized mode.

Otherwise owners independently make at most one preliminary request
each, including themselves. Per vertex require incidence at most
\(e_0\) overall and \(o(1)\) per owner. Given the indexed hard choice
allow product rates \(o(1)\), possibly conditioned on increasing
success of probability at least fixed \(p_0>0\). Count offers passing
by fixed \(a>0\) with all their at most \(r_0\) mandatory goods before conflicts.

Per class let \(P\) sum counted probabilities and \(B=P+\sum_e x_e\).
For fixed \(\lambda,\zeta>0\), small enough \(\Delta,e_0\) and large
scales, \cref{alg:ticket-rounding} gives disjoint verified payments.
\begin{enumerate}[leftmargin=*,itemsep=2pt,
 label=(\ref{lem:ticket-rounding}\ablue{\alph*}),ref=\thelemma\alph*]
\item\label[property]{prop:ticket-counts}
With probability at least \(1-\zeta\) each growing class
(\(B\to\infty\)) gets \(X\ge(1-\lambda)B\) payments.
\item\label[property]{prop:ticket-charges}
In one exact run any nonnegative additive purchase charge has expectation
at most \(1+o(1)\) times nominal cost under the joint laws before deletions.
\item\label[property]{prop:ticket-stocks}
For finitely many stocks of nominal cost \(O(V)\) at respective scales
\(L=V+W\to\infty\), \(V,W\ge0\), discard \(O(J)\) nominal mass
for large fixed \(J\). Then \cref{prop:ticket-counts} and all costs
at most nominal plus \(\lambda L\) hold jointly with probability at least \(1-\zeta\).
\end{enumerate}
At fixed \(e_0<s/8\) stock bounds retain this confidence and growing
classes satisfy \(\E(B-X)_+\le\lambda B+P e_0(r_0+b/a)\).
\end{lemma}

\begin{algorithm}[!htbp]
\caption{Rounding tickets with fractional completions}\label{alg:ticket-rounding}
\begin{algorithmic}[1]
\Require Data of \cref{lem:ticket-rounding}, targets, slack \(c_0\), thinning \(\vartheta\), cutoff \(J\).
\Ensure Disjoint verified payments, expenses and unpaid agents.
\State Discard choices of conditional expected stock cost above \(L/J\) before soft draws.
Scale menus above \(1-\vartheta\) by \(1-\vartheta\) per mode. Compute survival and color probabilities.
\State Draw requests and test on uncontested goods. Block requests and requesters even on failure.
\State Draw site blocks. Correct menus by \eqref{eq:matching-7}. Abort on excess nominations.
\State Drop tickets touching hard loads above one. Zero soft columns above \(1-c_0/2\).
Drop tickets with mean buffer below \(s/2\).
\State Match by \cref{alg:relative-selection} with \(d=3\). Independently per soft good assign to at most one winner at retained rates, leaving that good unused if their sum exceeds one.
\State Verify and return successes, expenses and unpaid agents.
\end{algorithmic}
\end{algorithm}

\begin{proof}
Cutoffs replace \(O(JV/L)=O(J)\) mass by null outcomes. Use retained
loads. For bounded \(A\), let \(D(A)\) indicate avoidance by requests.
Then \(s(A)=\E D(A)\ge e^{-2|A|e_0}\) by independent \(o(1)\) hit
probabilities summing to at most \(|A|e_0\). Draw independent site
blocks (color and auxiliary coins) independently of requests.
Require ordinary loads at \(g\) at most \((1-c_0)s(\{g\})\) times
their respective color probabilities \(q_g^H,q_g^S\), bounded below
where used. Dividing by survival and splitting slack equally suffices
by the union bound. Owners are hard and survive with probability
\(1-o(1)\), so take \(0<c_0\le\vartheta/2\) small. Put
\begin{equation}\label{eq:matching-7}
 \widehat x_e=x_e\frac{D(H_e)}{s(H_e)}
       \prod_{h\in H_e}\frac{\one_{\{h\text{ hard}\}}}{q_h^H},
 \qquad
 \widehat y_{eg}=y_{eg}\frac{s(H_e)}{s(H_e\cup\{g\})}
       D(\{g\})\frac{\one_{\{g\text{ soft}\}}}{q_g^S}.
\end{equation}
Omit unused ratios. Joint survival cancels, giving \(\E\widehat x_e=x_e\),
\(\E[\widehat x_e\widehat y_{eg}]=x_e y_{eg}\) with bounded corrections.

In \cref{sec:one-head} each owner's block includes her protected site
if any and decides headed service avoiding protected goods.
Passive helpers risk hard displacement. Independent headless
nominations at rates \(O(k/N)\), \(k\to\infty\), \(k=o(N)\),
override regardless of color, suppressing an expected \(o(1)\) fraction of headed mass.
Index tickets separately by mode. Use their conditional weights
(zero when inactive) in \eqref{eq:matching-7}. Both identities hold
with mode averages since selection is independent of competing colors.

At scales \(m=N\) headed and \(m=k\) headless require within-mode
hard singles and soft entries \(O(1/m)\), hard pairs \(O(1/m^2)\).
Split owner-only tickets into \(\lceil m\rceil\) equal copies. Abort above
twice an order-\(k\) bound on expected nominations. Thus \(O(m)\)
menus give weights and codegrees \(o(1)\). Independence gives abort
probability \(o(1)\) even fixing one nomination. Analyze loads before abort.

\paragraph{Deviations.}
Let \(\chi=o(1)\) bound original soft rates. For vertex weights
\(d_h\ge0\) of sum \(M\), maximum \(D\), write \(T_i\) for their
total in request \(i\). Given index and hard tuple its product mean
is \(\mu\le rD+\chi M\), variance at most \(D\mu\). Conditioning on increasing
success raises the mean and costs at most \(1/p_0\) in second
moment. Thus by bounded incidence on weighted vertices,
\begin{equation}\label{eq:matching-6}
 \sum_i\E T_i^2\le
 \frac{(r+1)D+\chi M}{p_0}\sum_i\E T_i=O((D+\chi M)M).
\end{equation}
Adding \(\sum_h d_h^2\) bounds variance by Efron--Stein~\cite{blm}
for changes at most \(T_i\) on erasing request \(i\) and \(d_h\) on
changing block \(h\). Conditioning on bounded pins surviving costs
\(1+o(1)\) per second moment by separate avoidance, requiring small
individual hit probabilities only there.

For nonnegative combinations \(Z\) of corrected terms
\(\widehat x_e,\widehat x_e\widehat y_{eg}\), fix the tested column's
survival and color (mode at owners), if any. Put \(M=\E Z\) and
bound mean incidence per residual block by \(D\), also bounding
each remaining owner's contribution given any protected mode.
Then \(\Var Z=O(\chi M^2+MD)\).
For fixed menus apply erasure with incident coefficients setting
indicators to one, of sum \(O(M)\) and maximum \(O(D)\) by rank and
probability floors. With modes only overlapping terms contribute.
Expose one term's blocks. Overlapping terms have conditional mean \(O(D)\)
in total since each exposed owner satisfies this separately and
others gain only bounded color factors. Multiply by the term and sum.

\paragraph{Conditional losses.}
Each column has \(M\le1-c_0\), \(D=o(1)\) by hard codegrees,
\(\chi\) times degrees for soft columns and within-mode spread.
For ticket \(e\) mark soft-colored \(h\) independently at rate
\(y_{eh}/q_h^S\). The marks \(S\) have product law \(\by_e\)
even given eligibility \(\widehat x_e>0\), since \(e\)'s hard pins
and, if headed, its deciding site have zero marking rate.

Check \(e\)'s hard columns given eligibility and soft columns
\(g\in S\) given also \(S\). At goods omit the focal row and,
for headed service, direct uses of its deciding site before fixing
a rare mode. The rest is independent of that mode. Omitted means
remain \(o(1)\) by spread, incidence and color floors.
At a marked $g$ fix survival and soft color first, as blocked
columns vanish. Other marks forbid hard use. Set aside headed replacements decided
there, of load
\begin{equation}\label{eq:matching-5}
 A_g=O(|S\cap C|/N),\qquad \E|S\cap C|/N\le\chi
\end{equation}
by spread on protected sites \(C\), \(|C|\le N\), empty elsewhere,
averaging before choosing \(g\).
Fixing \(S\) preserves independent nominations and the block at
\(g\) given soft color. For an unmarked $h$ the likelihood ratio is
$(1-\Pr[h\in S\mid\text{block}])/(1-y_{eh})=1+O(\chi)$.
Apply the variance bound to the same remaining subsum before
conditioning on $S$. Each term in either moment reads $O(r)$ blocks,
so the two bounded moments change by $O(\chi)$.
Additional hard colors and survivals cost bounded factors in the
tail bound. Thus by Chebyshev and Markov hard deletion has probability
\(o(1)\), soft overload given \(S\) probability \(o(1)+O(|S\cap C|/N)\).

Charging overloads to a tight chain above \(H_e\) at \(S\) thus
costs \(o(1)\) in expectation. The mean over marks averages to the
tested mean and is submodular in soft sites by coupling, with gains
and hence variance \(O(\chi)\) by \cref{sub:completion-categorical}.
Given colors the averaged chain totals at most one with maximum
weight \(O(\chi)\). Before hard survival conditioning blocked weight
has mean at most \(e_0\) and variance \(O(\chi)\) by erasure.
The survival floor preserves concentration. Correction only raises
surviving rates, so \(e_0<s/8\) leaves buffer \(5s/8\) except with
probability \(o(1)\).

Given the surviving instance and selection of \(e\), other matched demand per
soft good has mean at most \(1-c_0/2+o(1)\) and variance \(o(1)\)
by \cref{lem:conditional-load} since entries are \(O(\chi)\).
Thus overload has probability \(o(1)\) even including \(e\).
Charging the surviving product's averaged chain leaves buffer \(s/4\) except
with probability \(o(1)\). Independent assignment gives the remaining
product, failing per test with probability at most \(16\Delta/s^2\)
by \cref{sub:completion-categorical}.

\paragraph{Counts and costs.}
Count only verified winners of ordinary tickets and counted offers.
For these counts or stock costs of nominal mass \(M\), take
\(D=1\) or \(1+L/J\), respectively. Expected positive excess over
\(M\) is \(o(1)M+O(\sqrt{MD})\). Indeed deletions only decrease
totals and each stage contributes at most this much mean absolute
deviation by concavity since intermediate expectations are \(O(M)\).
Preliminary variance is \(O(MD)\) by independence and the indexed
argument of \eqref{eq:matching-6} with unit charges and \(\mu\le L/J\)
for stocks. Ordinary corrections have incidence \(O(D)\) by cutoff
times hard degrees, unit conditional menus and direct soft loads.
Matching gives the same deviation bound around \(c\) times surviving
mass by \cref{lem:conditional-load} since corrected charges are \(O(D)\).
Assignment variance is bounded by matched cost by independence across
goods. For stocks divide by \(L\) and use Markov with large fixed \(J\).

For counts add \(B-\E X\) to expected excess to get \(\E(B-X)_+\). Corrected weights
are constant on eligibility, charging losses to nominal mass.
Per counted offer mandatory conflicts cost at most \(r_0e_0\) in
probability and each chain loses at most \(e_0\) in expectation.
Thus Markov and a union bound give the refined shortfall with
\(\lambda=\vartheta+1-c+16b\Delta/s^2+o(1)\).
Take \(\vartheta,1-c,\Delta\) small, then apply Markov for small
\(e_0\). Linearity and \eqref{eq:matching-1}, \eqref{eq:matching-7}
give \cref{prop:ticket-charges}.
\end{proof}

Choose the cap before rank since neither \(e_0<s/8\) nor
\(16b\Delta/s^2\) uses rank, then spread constants and \(J\).
Fixed accuracy including charge factor \(1+\eta\) needs only
small enough spread and large fixed masses and scales by contradiction
along a violating sequence. Transfer by \cref{sec:sampling}.

\subsection{Exceptional agents and disjoint packets}\label{sub:matching-exceptional}\label{sub:matching-release}

Before spending heads (\cref{sec:scarcity}), list disjoint
\emph{cores} per potential exception, allowing one head in \unitcase{},
two in \paircase{}, one per stock if divided.

For a valid agent keep the $a$ legal witnesses. Maximally pair
opposite violations using exactly two heads each, forming $b$ pairs.
Above both exteriors add the better head from each witness in turn,
halving the deficit twice by submodularity to reach $b_0=3/4$.
Then $a+b\ge.1N$. Indeed undivided stocks give $2(N-a)\le1.01N$
or $3(N-a)\le2.02N$. With two stocks of size at most $1.01N$ each,
remaining two-head violations all use one stock, hence number at most
$.505N$. Thus $4b+3(N-a-2b)-.505N\le2.02N$.

Choose $a_0<\theta_R<b_0$ with $1/[T_R(b_0-\theta_R)]<.01$.
At exterior rate $T_R/N$, \eqref{eq:scarcity-2} with cap $b_0$ bounds
total mean deficit by $N/T_R$. Thus $.09N$ disjoint cores pass at
$\theta_R$ with room for sampling errors. Enumerate legal cores, testing slightly above $\theta_R$ for
sampling error. Greedily take disjoint passers, reusing the empty core. Each choice spoils at most two
disjoint options, so failure to find $\lceil.04N\rceil$ rejects only
this agent. Take $\eta<\theta_R-a_0$ below.

\begin{lemma}\label{lem:disjoint-packets}
Fix $k$ disjoint payments passing at most $r$ monotone submodular
tests into $[0,1]$ each by $s>0$. Pin $X\subseteq E$ covering exterior
goods of other payments. Mark $E$ independently at fixed rate
$0<\rho\le s/4$. We can release unpinned marks preserving all tests
on every outcome with at most $3rk/s$ expected reclaims.

Give each of at most $2N$ users at most $t_0$ fixed comparisons
$u_i(S)=\E f_i(S\cup R_i)$ for normalized monotone submodular
$f_i:2^M\to[0,1]$, $R_i\subseteq E$ independent of marks and labels
with marginals $\le T/N$.
For fixed $t_0\ge1,\eta,\zeta,T>0$, sufficiently small fixed $\gamma>0$
and large $N$, put $d=\lfloor\gamma N\rfloor$.
If $|X|\le d/4$, $3rk/s\le\zeta d/8$, with probability at least
$1-\zeta$ any $d$ or fewer users chosen afterwards can receive disjoint released
packets meeting all comparisons,
\begin{equation}\label{eq:matching-8}
 f_i(S\cup P_i)\ge u_i(S)-\eta\qquad\text{for every eventual base }S.
\end{equation}
\end{lemma}
\begin{proof}
Per test reclaim unpinned marks by decreasing chain weight until
remaining releasable weight is at most $s$ (\cref{sub:bases-uniform}).
Reclaiming weight $w$ requires marked weight over $s$ among weights
at most $w$. Its mean and variance are at most $\rho,\rho w$,
so sum Chebyshev's bound $\rho w/(s-\rho)^2\le4w/(9s)$ over weights
totaling at most one per test.

Label marks independently uniformly in $[4d]$. Each initial packet $P$
has product rate $p=\rho/(4d)$. For all $S$,
$u_i(S)-f_i(S\cup P)\le L_i(P):=u_i(P)-f_i(P)$ by diminishing returns.
By \cref{sub:bases-uniform}, $\E L_i(P)\le T/(Np)$, so for each user
the probability of any $L_i(P)>\eta$ is at most
$4\gamma Tt_0/(\rho\eta)<1/128$.
Failures decrease on disjoint blocks of negatively associated
good--label indicators~\citep[BRICS report, Propositions~7 and~11]{dr}.
Thus some user loses $d$ labels with probability at most
$2N\binom{4d}d128^{-d}\le2N(e/32)^d\le\zeta/2$.
Pins and reclaims spoil at most $d/2$ more except with probability
$\zeta/2$ by Markov, leaving $2d$ choices each for greedy assignment.
Certify product comparisons with tighter tolerance by \cref{sec:sampling}.
\end{proof}

Use the larger of two fixed rates, or split marks in fixed proportions
for separate capacities, reclaiming jointly within both budgets.

\section{The configuration LP and common prices}\label{sec:configuration}

We first use the configuration LP to show that we can either serve
all agents or find common prices. The algorithm obtains the same
alternative using value queries, with the additional possibility of
identifying an overestimate (\cref{prop:common-price}). Both arguments
use the same rounding procedure when there is spare capacity.

Following Bansal and Sviridenko~\cite{bs}, use laws $Q_i$ on
configurations $\mathcal A_i=\{S:f_i(S)\ge b_p\}$. We replace the additive prefix loads of Lin, Liu, Tao, Wu and
Zhang~\cite{lin-mms} by loads on goods.
\begin{equation}\label{eq:configuration-1}
 \rho_{b_p}=\min_{(Q_i)}\max_g\sum_i q_{ig},
 \qquad q_{ig}=\Pr_{S\sim Q_i}[g\in S]\le2/N \quad(i,g).
\end{equation}
Each row meets the AnyPrice packing condition of Babaioff, Ezra
and Feige~\cite{bef} at budget $2/N$~\citep[Definition~3.1 and Proposition~3.2]{bef-full}.

\begin{lemma}\label{lem:dual-prices}
Assume partitions into $N$ unit witnesses. For $0<\alpha<1/2$, $0<\theta<1$,
if $\rho_{b_p}>1-\theta\alpha/4$, there exist prices $\bp,\bw_i\ge\0$
such that outside at most $\theta N$ exceptions,
\begin{equation}\label{eq:configuration-2}
 \bp_i=\bp+\bw_i,\quad N\le p(M)\le p_i(M)\le(1+\alpha)N,
 \quad p_i(S)\ge1\quad(S\in\mathcal A_i).
\end{equation}
\end{lemma}
\begin{proof}
For objective $N\rho$ with free load bound $\rho$, optimal dual prices
$\bc,\boldsymbol\beta_i\ge\0$ on loads and caps satisfy $c(M)=N$ and
$\sum_i(\lambda_i-2\beta_i(M)/N)=N\rho_{b_p}$, where
$\lambda_i=\min_{S\in\mathcal A_i}(c(S)+\beta_i(S))$.
Uniform witnesses give $\lambda_i\le1+\beta_i(M)/N$.
Thus deficits $1-\lambda_i+2\beta_i(M)/N\ge\beta_i(M)/N$
sum to less than $\theta N\alpha/4$. Outside $\theta N$ exceptions
each is at most $\alpha/4$. Divide both prices by $1-\alpha/4$.
In particular $w_i(M)=p_i(M)-p(M)\le\alpha N$.
\end{proof}

Where menus have little slack, early service must cover a larger
fraction of agents than the probability of blocking a good.

\begin{lemma}\label{lem:load-with-slack}
Fix $0<\Delta<u<1$, $T>a_{\mathrm P}$, $0<\sigma,\rho<1$ and
constants $K,W,C$. Agent $i$ has intensity $s_i\in[0,W]$ and
a law on offers $S_i$. Each indexed offer consists of a core of at
most $C$ goods and a conditional product at rates $\le C/N$. For some $p\in[\sigma,1]$ assume
\begin{equation}\label{eq:configuration-4}
 \sum_i s_i=N,\qquad
 \sum_i s_i\Pr[f_i(S_i)\ge T]\ge pN,\qquad
 b_g=\sum_i s_i\Pr[g\in S_i]\le W .
\end{equation}
For small fixed $\gamma>0$ put $\xi=\gamma\sigma/100$.
Menu laws $P_i$ use at most $K$ lists of size $w$, rates $y_{eg}\le D/N$
and means $G_i(B,\by_e)\ge a_{\mathrm P}+6u$ on every transversal.
Require $d_{ig}:=\E_{P_i}\ell_{eg}\le(1+2\xi)/N$ for all $i,g$ and
$\sum_i d_{ig}\le1-\rho$ where $b_g>p-\sigma$.
For sufficiently large fixed $w$, then fixed $D$ and large $N$,
\cref{alg:spare-capacity} succeeds with constant probability,
in randomized polynomial time with value queries for explicit rational laws.
\end{lemma}

\begin{algorithm}[!htbp]
\caption{Early service followed by matching}\label{alg:spare-capacity}
\begin{algorithmic}[1]
\Require Offers, intensities, menus and parameters of \cref{lem:load-with-slack}.
\Ensure Verified disjoint bundles at $a_{\mathrm P}$ or failure.
\State Mark goods for reserve packets at rate $r=\gamma\sigma/16$ by \cref{lem:disjoint-packets}.
Independently activate each $i$ at rate $\gamma s_i$ and draw her offer.
Pay at $a_{\mathrm P}$ from uncontested unmarked goods in each request.
Block all requests and marks.
\State Draw independent menus $e_i\sim P_i$ for unpaid agents $i\in I$.
For free $g$ let $h_g,l_g$ be its total list and soft loads, each increased by $\xi/4$.
\State Independently color $g$ hard or soft in proportion to $h_g,l_g$.
Give hard goods weight $1/(wh_g)$ per incident list and soft goods shares
$y'_{ig}=y_{e_i g}/l_g$, zero elsewhere.
\State Discard rows with any list below weight one. Match remaining lists to distinct hard goods.
With matched bases $B_i$ discard rows testing $G_i(B_i,\by'_i)$ below $a_{\mathrm P}+3u$ to error $u/4$.
\State Complete by \cref{lem:capped-rounding}. Greedily serve discarded agents from distinct acceptable packets. Verify and return or fail.
\end{algorithmic}
\end{algorithm}

\begin{proof}
A uniform transversal and product completion under $P_i$ have
marginals $d_{ig}\le2/N$ and mean value at least $a_{\mathrm P}+6u$.
With no payments or pins, \cref{lem:disjoint-packets} at loss $u$
and risk $.01$ thus covers any $\lfloor\delta N\rfloor$ users
for sufficiently small $\delta>0$ fixed before $w$. Test packets at $a_{\mathrm P}$.

Independence gives at least $\gamma(p-\sigma/8)N$ offers reaching $T$
with high probability. Given one's offer each good is lost with
probability at most $r+\gamma W$, so expected total loss is at most
$\gamma N(r+\gamma W)$ by chain weights. For small $\gamma$, Markov
at $T-a_{\mathrm P}$ per lost success thus leaves at least
$\gamma(p-\sigma/4)N$ paid with probability above $.98$.
Then $\mathcal E=\{\sum_{i\in I}d_{ig}\le\pi_g-2\xi\ \forall g\}$
holds for $\pi_g=1-r-\gamma b_g\ge1-u$. Indeed the load is at most
$(1-\gamma(p-\sigma/4))(1+2\xi)$ for $b_g\le p-\sigma$,
and otherwise $\rho$ covers $r+\gamma W+2\xi$.

On either color the column sum is at most one, giving Hall's
condition on surviving lists and feasible shares. Accurate tests
leave the required $2\Delta$ buffer. Coloring divides both nominal
shares in expectation by $h_g+l_g$. Call a good useful if free
with $h_g+l_g\le\pi_g-\xi/2$.

Presample all menus and fix one agent's menu. Put $\mu=\max(1/w,D/N)\le\xi/2$.
For fixed weights $a_g\ge0$ of bounded sum with maximum $O(\mu)$,
free weight has mean at least $\sum_g a_g\pi_g$ and variance $O(\mu)$
by \eqref{eq:matching-6} and independent marks, before conditioning on $I$.
Given early draws satisfying $\mathcal E$, each $h_g+l_g$ has mean
at most $\pi_g-3\xi/2+\mu$ and variance at most $\mu$ by independence.
Thus expected free weight failing the load test is $O(\mu)$.
Chebyshev and Markov leave useful weight at least
$\sum_g a_g\pi_g-\xi/4$ except with probability $O(\mu)$ jointly with $\mathcal E$.

On each list use weights $1/(w(\pi_g-\xi/2))$. Since
$\pi_g/(\pi_g-\xi/2)\ge1+\xi/2$, its expected colored weight
is then at least $1+\xi/4$. For soft goods use
expected chain weights of $\phi_i(\varnothing,\cdot)$ on the
original product, zero on absent goods. They sum to at most one,
have maximum $D/N$ and bound deletion loss above every base.
Thus restriction to useful goods costs at most $u+\xi/4\le2u$
in each mean. Independent colors restore at least these rates in
expectation, hence also the means by multilinearity.

Given menus and early draws, independent colors give list variances $O(1/w)$.
For fixed $B$, intersecting soft colors with an independent product
at rates $y_{e_i g}/l_g$ makes $G_i(B,\by'_i)$ submodular in the color
set with insertions and hence variance $O(D/N)$
(\cref{sub:completion-categorical}). Chebyshev over $K$ lists and
$w^K$ transversals at errors $\xi/4,u/2$ covers the matching's choice.
Thus expected discards on $\mathcal E$ with accurate tests are
$O(N(K+1)\mu+w^KD)$. Choose $w$, then $N$, so Markov bounds
reserve overflow jointly with $\mathcal E$ by $.01$. Allow $.01$
for estimation, sampling and rounding by \cref{sec:sampling,lem:capped-rounding}.
\end{proof}

\begin{proposition}\label{prop:spare-capacity}
Fix the scores in \eqref{eq:preliminaries-1} and $0<\delta_{\mathrm{LP}}<1$.
If each normalized monotone submodular $f_i\le1$ admits $N$ unit parts
and $\rho_{b_p}\le1-\delta_{\mathrm{LP}}$, disjoint bundles at $a_{\mathrm P}$
exist for all large $N$ independently of $|M|$.
\end{proposition}
\begin{proof}
Use $u,\Delta,t$ of \cref{sub:bases-recombination}. Let $U$ be the at most $2K_0N$ goods hard for a majority and $V=M\setminus U$.
If $h=\min(f_i,b)$ and $S$ attains $b$ with marginals at most $z$
on $V$, independent $R=R_x(V)$ at rate $x>0$ gives by \cref{sub:bases-uniform}
\begin{equation}\label{eq:configuration-3}
 \E[b-h((S\cap U)\cup R)]\le\E h(S\cap V\mid R)\le bz/x .
\end{equation}
For $S\sim Q_i$ optimal, $b=b_p$, $z=2/N$ and $x=C/N$ this gives
$2b_p/C$. Offer $(S\cap U)\cup R$ at intensity one, replacing it
by $\varnothing$ if $|S\cap U|>C$. For $T=a_{\mathrm P}+2u$, Markov and the LP loads
bound average failure by $[2K_0+2b_p/(b_p-T)]/C<\sigma=\delta_{\mathrm{LP}}/2$
for large fixed $C$. Thus \eqref{eq:configuration-4} holds with
$p=1-\sigma$, $b_g\le p-\sigma$ on $U$ and $b_g\le C$ on $V$.
Use \cref{lem:load-with-slack} with $\rho=(1-t)/4$ and $\xi\le\rho$.
The menus of \cref{lem:ordinary-choices} have aggregate load at most
$1+\xi-(1-t)/2\le1-\rho$ on $V$ by \eqref{eq:bases-5}.
\end{proof}

\subsection{Finding local choices with value queries}\label{sec:completion}

We price and search for \emph{local choices}, each specifying
a recipient, hard tuple, conditional soft product and debts to displaced owners.

First we show that we can complete different bases from a common
set of goods while keeping the sum of the sampling rates below one.

\begin{lemma}\label{lem:heterogeneous-completion}
For monotone submodular $f:2^M\to[0,1]$ with $f(H_j\cup T_j)=1$
and disjoint tails $T_j\subseteq L$, let $q_j$ be the least rates
giving $B_j(q_j):=\E f(H_j\cup R_{q_j}(L))\ge a$.
For $0\le a<1-1/e$,
$\sum_jq_j\le-\sum_j\log(1-q_j)\le-\log(1-a)<1$.
\end{lemma}

\begin{lemma}\label{lem:diagonal-gradient}
Let $G$ be the multilinear extension of submodular $g$ on $[d]$.
For $\bp\ge\0$ of total $\mu\le1$, $w_i=p_i(1-p_i)$ and $R=R_{\bp}$,
\begin{equation}\label{eq:completion-3}
 \sum_i w_i\partial_iG(p_i\one)\le\sum_i w_i\partial_iG(\bp)
 =\E[(|R|-\mu)g(R)].
\end{equation}
For $0\le g\le1$ this is at most $\mu\Pr[R=\varnothing]$.
\end{lemma}
\begin{proof}
The equality sums coin covariances
and $\E(|R|-\mu)_+=\mu\Pr[R=\varnothing]$.

Assume $0<p_i<1$ by continuity. Along
$x^i_\ell(t)=p_i+(p_\ell-p_i)e^{-w_\ell t}$ the contribution of
$a=p_i\ge b=p_j$ to $\frac d{dt}\sum_iw_i\partial_iG(\bx^i)$
is $(a-b)w_iw_j$ times
$e^{-w_jt}\partial_{ij}G(\bx^i)-e^{-w_it}\partial_{ij}G(\bx^j)$.
Both derivatives average the same nonpositive second difference.
Only absences favor the second law since $\bx^i\ge\bx^j$. For $u=1-p_\ell$, $y=e^{-w_\ell t}$,
\[
 \frac d{dt}\log\frac{1-x^j_\ell}{1-x^i_\ell}
 =\frac{(a-b)uw_\ell y}{(uy+(1-b)(1-y))(uy+(1-a)(1-y))}
 \le(a-b)p_\ell
\]
since $2-a-b\ge u$ bounds the denominator below by $u^2y$.
Thus every log likelihood ratio is at most
$(a-b)t\sum_{\ell\ne i,j}p_\ell\le t(w_i-w_j)$.
Each pair contributes nonpositively. Let $t\to\infty$.
\end{proof}

\begin{proofof}{\cref{lem:heterogeneous-completion}}
For $g(S)=f(\bigcup_{i\in S}T_i)$
and $S=R_{u\one}$, splitting tail coins (\cref{sub:bases-uniform})
gives $B_j(u)\ge\E f(H_j\cup\bigcup_{i\in S}T_i)\ge u$.
Adding $T_j$ attains one and gains at least as much without $H_j$,
so $1-B_j(u)\le\E g(j\mid S)=(1-u)\partial_jG(u\one)$.
Set $\bp=\bq/\max\{1,\sum_j q_j\}$. For $p_j>0$,
$B_j(p_j)\le B_j(q_j)=a$ by continuity. Weighting by $p_j$
and applying \cref{lem:diagonal-gradient} gives
$\mu(1-a)\le\mu\prod_j(1-p_j)$. Thus
$\mu\le-\sum_j\log(1-p_j)\le-\log(1-a)<1$, also at zero,
forcing $\bp=\bq$.
\end{proofof}

For $N$ disjoint witnesses split at $L$ and nonnegative prices $p(M)=N$, the mean cost is at most
\begin{equation}\label{eq:completion-5}
 (p(M\setminus L)+t_*p(L))/N=1-(1-t_*)p(L)/N,\qquad t_*=-\log(1-a).
\end{equation}

\paragraph{Searching by insertion gains.}\label{sub:completion-categorical}

For monotone submodular $f$ in $[0,1]$ use
\begin{equation}\label{eq:completion-7}
 f_\Delta(H,S)=\min_{D\subseteq S}\{f(H\cup D)+\Delta|S\setminus D|\}.
\end{equation}
To preserve witnesses mark compulsory and costly goods and, for
each score, the at most $1/\Delta$ chain increments above $\Delta$,
starting with any base, root or pin (\cref{lem:capped-function,sub:bases-recombination}).
By the same weights, deleting each good with conditional probability
at most $\rho$ costs at most $\rho f(S)$ in expectation given $S$.
Single deletion losses sum to at most $f(S)$.
Hence for product $S$ and gains bounded by $\Delta$,
$\Var f(S)\le\Delta\E f(S)\le\Delta$ by tensorization against absence~\cite{vondrak,blm}.

On a nonempty rational polytope $P\subseteq[0,1]^d$ with polynomial-time linear optimization ($d\ge1$), test every iterate of projected ascent~\cite{zinkevich}.

\begin{algorithm}[htbp]
\caption{Projected ascent for local choices}\label{alg:categorical-greedy}
\begin{algorithmic}[1]
 \Require $P$, estimable $\bp:P\to[-3,3]^d$, accuracy $\eta>0$, risk $\delta\in(0,1)$.
 \Ensure With probability at least $1-\delta$, for each $\bx^*\in P$ some candidate has $\bp(\bx)\cdot(\bx^*-\bx)\le\eta/2$.
 \State Start anywhere in $P$. Set $J=\lceil10d/\eta\rceil$, $\gamma=1/(3J)$.
 \For{$J^2$ steps}
   \State Record $\bx$. Estimate $\bp(\bx)$ within $1/J$ per entry at risk $\delta/J^2$, clipping to $[-3,3]$.
   \State Project $\bx+\gamma\widehat{\bp}$ onto $P$ to feasible Euclidean error $\gamma/J$.
 \EndFor
 \State \Return all records.
\end{algorithmic}
\end{algorithm}

Projection error adds at most $2\sqrt d\,\gamma/J$ to squared distance
from $\bx^*$. Expanding and telescoping bounds average regret by
$d/(2\gamma J^2)+9d\gamma/2+d/J+\sqrt d/J\le\eta/2$.
Thus a failed test can guide the next step whenever it supplies a
reward with a larger gap against the same comparator. Rewards may
be adaptive, chosen before their estimation.
The integral rewards below combine bounded expected marginals with fixed smooth
weights. Coupling inclusion clocks gives $O(d)$-Lipschitz integrands,
so mesh $c/(dJ)$ for small fixed $c$ suffices. For fixed efforts
and arity, sampling and projection take polynomial time in the input,
$1/\eta$ and $1+\log(1/\delta)$ (\cref{sec:sampling,sub:uniformity-surrogates}).

\begin{lemma}\label{lem:categorical-greedy}
Split labels into hard roles of mass at most one in $P$ and soft
coordinates with $tx_g\le1$ at effort $t>0$. Suppose a random set
$W$ of mean incidence $\bx^*\in P$ has mean score at least $D$.
At $\bx$, use $U=\lceil t\rceil$ independent draws per role with
probabilities $tx_g/U$ (residual empty) and independent soft coins
of rates $tx_g$. At $\bx^*$ this costs in expectation at most $t$ times the mean nonnegative price of $W$ and scores at least $(1-e^{-t})D$ in expectation.
Without $W$, some record of \cref{alg:categorical-greedy} gives
mean at least $(1-e^{-t})D-\eta$.
\end{lemma}
\begin{proof}
Write $S_s=R_{\one-e^{-s\bx}}$, $G(s)=\E f(S_s)$,
$\bg_s=(\E f(g\mid S_s))_g$. Then $G'=\bg_s\cdot\bx$ and
$\bg_s\cdot\bx^*\ge\E f(W\mid S_s)\ge D-G$ by independent insertion.
Integrating this continuous greedy comparison~\cite{calinescu} gives
\[
 \left(\int_0^t e^{s-t}\bg_s\,ds\right)\cdot(\bx^*-\bx)
 \ge(1-e^{-t})D-G(t).
\]
Use this integral as reward. Split each hard role into $U$ independent
rounds of rates $1-e^{-tx_g/U}\le tx_g/U$. The categorical draw dominates each round by the conditional upper chain bound. Raising soft rates also preserves the guarantee.

If instead $\E f(W\cup H)\ge D$ for a paired pin set $H$, let $T$
be the mean after adding an independent copy of $H$ to the final
sample. Then $\bg_s\cdot\bx^*\ge D-T$ since $\E f(S_s\cup H)\le T$.
Using uniform weights gives
\begin{equation}\label{eq:pinned-ascent}
 \left(t^{-1}\int_0^t\bg_s\,ds\right)\cdot(\bx^*-\bx)
 \ge D-T-G(t)/t\ge D-(1+1/t)T .
\end{equation}
Thus some candidate gives $T\ge t(D-\eta)/(1+t)$.
\end{proof}

A \emph{profile} specifies $k$ hard roles $(E_r,c_r)$ with price caps $c_r$, soft domain $E_0$ and budget $B$.

\begin{lemma}\label{lem:local-search}
Fix accuracy, positive gaps and bounds on roles and efforts.
The searches in \cref{sub:prices-prices,sec:one-head,sec:two-heads,sec:two-stocks}
run in randomized polynomial time at prescribed confidence. Under
the stated hypotheses they meet score, incidence and resource bounds
within tolerance without witnesses. Outputs pass public tests even
at invalid targets.
\end{lemma}
\begin{proof}
At combined nonnegative prices, among $Q$ disjoint witnesses of mean
cost $P_0$, a fraction $\ge\delta/(1+\delta)$ cost at most
$(1+\delta)P_0$ for fixed $\delta>0$. Group by counts, types, scores
and prices rounded up in steps of $\delta$ times the guessed mean
divided by the number of hard roles plus one. Guess and enforce
the largest occurrence price $p_*$, using free labels at zero.
Otherwise try geometric scales over $p_*/Q\le P_0\le mp_*$, counting
only the boundedly many bins at the correct scale
(\cref{sub:sampling-prices} for additive errors).

Try every feasible profile. Averaging $q'\ge t$ witnesses within one
certifies \cref{lem:categorical-greedy} on
\begin{equation}\label{eq:prices-1}
 P=\bigl\{(\bv,\bw)\ge\0:\ \textstyle\sum_{g\in E_r}v_{rg}=1\ (r\ge1),\
 v_{rg}\le1/q',\ w_g\le1/q',\ \bp\cdot\bw\le B\bigr\}.
\end{equation}
Label by role and price, capping physical goods within roles.
Add further certified constraints. Hard draws have mass $t/U$
and conditional atoms $\le1/q'$. Soft rates are $\le t/q'$.
With conditional laws and soft rates fixed, the price per tuple
including expected completion is at most
\begin{equation}\label{eq:completion-10}
 U\textstyle\sum_r c_r+tB\quad\text{all draws},\qquad
 t(\textstyle\sum_r c_r+B)+\max_r c_r\quad\text{by pipage for }t<1 .
\end{equation}
Fill free roles. For pipage~\cite{calinescu} move fractional
participations along $\be_r/c_r-\be_s/c_s$ to better endpoints.
Nonpositive mixed derivatives give convexity, cost stays fixed until
rounding the last fraction up (empty maximum zero), and at most
$2k$ endpoint estimates share the error budget.

For unit-range scores of mean $b>a+2\xi$, tuple means estimated
within $\xi$ and testing at least $a+\xi$ certify $a$ and retain
mass $\ge u=(b-a-2\xi)/(1-a-2\xi)$. Apply any root mask first
(\cref{lem:rooted-ascent,lem:rooted-margins}).
After retained fractions $\lambda_j$ and $b_0$ further discards require
\begin{equation}\label{eq:prices-2}
 q'=\bigl\lfloor Q\textstyle\prod_j\lambda_j-b_0\bigr\rfloor
 \ge q_{\min}\ge t,\qquad q_{\min}>2\binom L2 C/u .
\end{equation}
Then $L$ independent hard draws $P_j$ of atoms $\le C/q'$ lose
less than $u/2$ to repetitions. Check distinct passing mass
$p\ge u/2$ even at invalid targets. Conditioning gives
$\nu\le p^{-1}\bigotimes_jP_j$, so goods $D$ occur together with
probability at most $p^{-1}\prod_{g\in D}\sum_j P_j(g)$ by summing
over injections, then all maps. Erase hard names from soft draws without
loss, charging original rates. Mix price responses for joint constraints.

Raise $q_{\min}$ for \cref{lem:ticket-rounding} and any required
$C'/q'\le\zeta$. Smaller families need separate justification before
individual rejection (\cref{sub:two-stocks-rejections}). Fixed arity
gives polynomial enumeration and LP sizes. Evaluate caps by submodular
minimization~\cite{iff,schrijver} and control errors by \cref{sec:sampling}.
\end{proof}

When an exchange requires one protected good, we call it the root.
The next bound depends on the expected value of the root under
the distribution we actually choose.

\begin{lemma}\label{lem:rooted-ascent}
For monotone submodular $f:2^M\to[0,1]$, let an explicit polynomial-size
rational polytope of root laws and nonnegative tails contain mean
incidences $\bx^*$ of pairs with joint value one. For $r\in\{2,3\}$
and $\eta>0$, randomized polynomial-time value-oracle optimization
finds at prescribed confidence a feasible $\bx=(\boldsymbol\mu,\by)$
such that for independent root $H\sim\boldsymbol\mu$ of mean value $h$,
\begin{equation}\label{eq:prices-3}
 \E f(H\cup R_{\one-e^{-\by}})\ge A_r(h)-\eta,\qquad
 A_2(h)=(4+h)/7,\quad A_3(h)=(43+2h)/69 .
\end{equation}
The comparator $\bx^*$ satisfies this at $\eta=0$.
\end{lemma}
\begin{proof}
Intersect with the unit cube in dimension $d$, retaining $\bx^*$.
Use separate root labels. For $a$ independent roots and independent
$R_{\one-e^{-t\by}}$ write $g_a(t)$ for mean value, $\bg_a$ for
expected insertion gains. Then $\bg_a\cdot\bx^*\ge1-g_a$ by the
insertion comparison of \cref{lem:categorical-greedy}, and $\bg_a\cdot\bx=g_{a+1}-g_a+g'_a$ since absent
tail goods enter at rates $y_g$.

Take $w_a=[z^a](1-\alpha+\alpha z)e^{tz}$, $0\le a\le r$,
$\alpha=1/3$ for $r=2$ and $1/13$ for $r=3$. Since $w'_a=w_{a-1}$ with
$w_{-1}=0$, the deficit $F(t)=\sum_a w_a(1-g_a)$ satisfies
\[
 F'(t)\le\sum_a w_a(1-g_{a+1}-g'_a)
 \le\textstyle\sum_a w_a\bg_a\cdot(\bx^*-\bx).
\]
The endpoint weights $(2,3,2)/3$ or $(24,26,14,5)/26$ sum to
$B<3$ with mean index one. Thus $F(1)\ge B(1-g_1(1))$ by
diminishing returns in root count, while $F(0)\le1-\alpha h$.
Hence $\bp=\int_0^1\sum_a w_a\bg_a\,dt$ satisfies
$\bp\cdot(\bx^*-\bx)\ge B(A_r(h)-g_1(1))$, including at $\bx=\bx^*$.
Use this reward in \cref{alg:categorical-greedy}, minimizing the
gap estimated to error $\eta/4$. Unit-mass tail roles may be drawn
categorically by the same dominance as in \cref{lem:categorical-greedy}.
\end{proof}

\subsection{The common-price alternative with value queries}\label{sub:prices-prices}

\begin{proposition}\label{prop:common-price}
Fix \eqref{eq:preliminaries-1} and sufficiently small $\alpha,\theta>0$.
For large clean markets with $\bt>\0$, a randomized polynomial-time
value-oracle algorithm returns with constant probability
\begin{enumerate}[label=(\theproposition\alph*),ref=\theproposition\alph*,leftmargin=*]
\item\label[proposition]{prop:capacity-2a}
disjoint bundles $X_i$ with $f_i(X_i)\ge a_{\mathrm P}$ for all active agents, or
\item\label[proposition]{prop:capacity-2b}
a public price $\bp\ge\0$ and at most $\theta N$ exceptions, each
other $i$ admitting a correction $\bw_i\ge\0$ satisfying
\eqref{eq:configuration-2} even at invalid targets, or
\item\label[proposition]{prop:capacity-2c}
an agent $i$ with $t_i>\mu_i$.
\end{enumerate}
It may abstain and need not return corrections. Outputs are correct
outside the prescribed numerical failure event.
\end{proposition}

\begin{algorithm}[H]
\caption{Common prices or a disjoint allocation}\label{alg:prices}
\small
\begin{algorithmic}[1]
\Require Clean market with $N>0$, capped oracles $f_i$, scores in
\eqref{eq:preliminaries-1}, $\alpha,\theta>0$.
\Ensure An outcome of \cref{prop:common-price} or abstention.
\State Abstain if size or accuracy requirements fail. Reject the first $i$ with $f_i(M)<1$, if any.
\State Start with uniform prices $\bp^0$ of total $N$.
\For{the prescribed $O(\log(2m))$ rounds}
 \State Set $L=\{g:p^0_g\le\rho_0\}$ and test all agents.
 If $p^0(L)\ge\beta N$, reject the first nonpasser, if any.
 Otherwise, if fewer than $\theta N$ pass, return $\bp^0/(1-d)$ with passers as exceptions.
 \State Split intensity $N$ equally among passers and update prices on request loads.
\EndFor
\State Mix offers in proportion to each agent's round intensities. Use their averages as $s_i$.
\State Build menus, rejecting the first agent failing exhaustive search at any price challenge.
\State Run \cref{alg:spare-capacity}. Return a verified allocation or abstain on failure.
\end{algorithmic}
\end{algorithm}

\begin{proof}
Use the auxiliary process of \cref{sub:algorithm-parameters,sec:sampling}.
Every valid agent passes the initial test by her $N$ disjoint unit witnesses.

\paragraph{Testing average success.}
Choose $d,\lambda>0$ with $d/(1-d)+2\lambda\le\alpha$, $d<1/2$,
$q=\lceil\lambda N\rceil$, then $V$ large and $\beta>0$ small so
$2A/[V(A-T)],V\beta/\lambda<d/8$.
Fix rational $t_*\in[-\log(1-T'),1)$, $b_*=(1-t_*)\beta$,
$0<\sigma<\min\{b_*,d\}/8$. Use $h=b_*$ if $p^0(L)\ge\beta N$ and $h=d$ otherwise.

Since \eqref{eq:configuration-4} uses average success, test by LP for
a law on the pairs below satisfying
\[
 \Pr[g\in H]\le1/q,\quad \E[p^0(H)+zp^0(L)]\le1-h/2,\quad
 \E\widehat P_i(H,z)\ge1-3h/16 ,
\]
where $\widehat P_i$ estimates $\Pr[f_i(H\cup R_z(L))\ge T]$ within
$h/32$. Mean failure $\le h/8$ suffices for the last test. Passing
certifies success $\ge U=1-h/4$, at least $2\sigma$ above charge on average.

For $p^0(L)\ge\beta N$ try $H\subseteq M$ with $|H|\le K_0+1/\Delta_0$ and rates from
zero through $(S+\zeta_0)/N$ on mesh $\zeta_0/N$,
$\zeta_0=(1-t_*)/4$. Choose $\Delta_0,\rho_0$ successively small
and $K_0,S$ large so $\rho_0/\Delta_0\le h/8$ and
$1/(\rho_0K_0)+t_*/S+\Delta_0/(T'-T)^2\le h/8$.
For a valid agent mark each witness good outside $L$ or of chain
weight above $\Delta_0$. Apply \cref{lem:heterogeneous-completion}
at $T'$ to \eqref{eq:completion-7} on separate copies, with marked
bases and disjoint unmarked tails. Together they retain unit value.
Sample a witness uniformly, requesting nothing if it has over $K_0$
expensive goods or rate above $S/N$, and round remaining rates up.
The three-term sum bounds failure by $|M\setminus L|\le N/\rho_0$,
total rate $\le t_*$ and Chebyshev on capped scores of variance
$\le\Delta_0$ (\cref{sub:completion-categorical}).
Disjointness gives incidence $\le1/N$. Rounding and cheap marks in
\eqref{eq:completion-5} give mean charge
$\le1-(1-t_*-\zeta_0)\beta+\rho_0/\Delta_0\le1-5h/8$.

For $p^0(L)<\beta N$, try $z=V/q$ and $H\subseteq M\setminus L$
priced below $1-d$, so $|H|\le1/\rho_0$ and charge $<1-7d/8$.
Normalize any unit-capacity fractional packing of mass $q$ of sets
worth $\ge A$ priced below $1-d$. Their expensive parts certify
passage since marginals are $\le1/q$ and
\eqref{eq:configuration-3} with cap $A$ bounds mean deficit by
$A/V$, hence failure by $A/[V(A-T)]$.
For every nonpasser, LP duality therefore gives a fractional cover
$\bw_i$ of these sets of mass $\le q$, regardless of validity.
Since $b_p>A$ and $N/(1-d)+q\le(1+\alpha)N$, adding it to
$\bp^0/(1-d)$ gives \eqref{eq:configuration-2}.

\paragraph{Balancing offers and menus.}
Apply multiplicative weights~\cite{ahk} to loads $a_g\in[0,W]$ of
price-weighted mean $\le B$. From uniform prices multiply by
$1+\eta\widehat a_g$ and normalize to total $N$, rounding loads
down on mesh $\chi/4$ with $0<\chi<1\le W$, $\eta=\chi/(4W^2)$.
Since the divisor is $\le1+\eta B$ and prices grow at most $m$-fold,
$\log(1+x)\ge x-x^2$ gives
$\overline a_g\le\overline B+\chi/2+\log m/(\eta R)\le\overline B+\chi$
in $R\ge16W^2\chi^{-2}\log(2m)$ rounds (\cref{sub:uniformity-surrogates}).

For request loads take $B=U-2\sigma$, $\chi=\sigma$ and
$W=1/\lambda+\max\{S+\zeta_0,V/\lambda\}$ by incidence and rate bounds.
Barring early exit, $s_i\le1/\theta$ (zero means inactive) and
\eqref{eq:configuration-4} holds with $p=\overline U$, $b_g\le p-\sigma$.
Use \cref{lem:load-with-slack} with $W=1/\theta$, arbitrary $\rho\in(0,1)$,
$u=(T'-a_{\mathrm P})/16$, $\Delta=u/2$, $K=\lfloor1/\Delta\rfloor$.
Choose $\gamma$, hence $\xi=\gamma\sigma/100$, then $w$ as there.
Per agent apply the same update to $a_g=N\ell_{eg}$ with $W=N$,
$\chi=\xi$, $B=1+\xi/4$. Uniform mixing yields
\begin{equation}\label{eq:prices-5}
 N\E_{P_i}\ell_{eg}\le1+2\xi\qquad(g\in M).
\end{equation}

At each menu challenge use \cref{lem:local-search} with the
grouping of \cref{lem:ordinary-choices} at discount one and tolerance
$\xi/4$. Mark chain weights above $\Delta$. Try $k\le K$ roles,
$E_r=\{g:p_g\le c_r\}$, $E_0=M$. For any valid agent one of the
$P_*$ profiles within budget covers $q'=\lfloor N\xi/((8+\xi)P_*)\rfloor$
witnesses. At effort one \cref{lem:categorical-greedy} on
\eqref{eq:prices-1} gives a candidate of capped mean
$\ge1-1/e-u/4>a_{\mathrm P}+15u$ and atoms and rates $\le1/q'=O(1/N)$.
Hence conditional means reach $a_{\mathrm P}+13u$ on mass $\ge u$.
Applying \cref{lem:lists} before filtering, some disjoint lists retain $a_{\mathrm P}+12u$
on every transversal after erasing listed goods from the soft vector.
Per candidate try all $m^{O(Kw)}$ eligible disjoint systems, testing
these means at $a_{\mathrm P}+11u$ within $u/2$.
Accepted means reach $a_{\mathrm P}+10u$, and averaging transversal
prices respects the budget.
Thus \cref{lem:load-with-slack} gives constant success after any
passing history, even at invalid targets. All searches take polynomial time.
\end{proof}

\section{Identifying scarce goods}\label{sec:scarcity}

Whether we obtain prices by LP duality or by value queries, we
can use the same bounds (\cref{lem:dual-prices,prop:common-price}).
These prices identify a common set of scarce goods and a number
$j\in\{1,2\}$. For each regular agent with a valid target, almost
every witness contains exactly $j$ of these goods.

An \emph{admissible state} retains the whole clean market with $f_i(M)=1$
for each active row, historical supports, ownership and public prices.
Outside at most $\theta N$ listed exceptions, \emph{regular} agents
satisfy \eqref{eq:configuration-2} even at invalid targets, possibly
with unknown corrections.
Use rational $\Delta=\tau=\delta_*\in(0,1/12)$, $0<\alpha\le\delta_*^2/1000$,
$0<\theta\le\delta_*$ and a shared table \eqref{eq:sampling-1} with error
$\delta_u\le\delta_* /(N+1)$ over all supports, bases and integer rates.
Fix a partition into $N$ witnesses per valid agent. A good is
\emph{pivotal} in a unit witness if deleting it leaves value below $b_p$.

\begin{proposition}\label{prop:common-stock}\label{lem:pivots}
For regular $i$ a unit witness $W$ has at most two pivots
and its nonpivots cost at most $5(p_i(W)-1)$. Public prices identify
\emph{heads} $H_0$ and $j=1$ (\unitcase{}) or $2$ (\paircase{}).
For valid regular $i$, $\bigl||H_0|-jN\bigr|,p_i(F)\le3\delta_*N$
on $F=M\setminus H_0$ and all but $3\delta_*N$ witnesses have
exactly $j$ heads, all pivotal.
\end{proposition}
\begin{proof}
By the chain bound in \cref{sub:bases-uniform}, deletion losses of
disjoint subsets of $W$ sum to at most one. Each pivot loses more
than $1-b_p>1/3$, so there are at most two. Start with one group per
nonpivot and merge two groups whenever deleting their union leaves
value at least $b_p$. Pairing six final groups would give three
disjoint sets whose deletion losses each exceed $1/3$. Thus at most
five groups remain. Each costs at most $p_i(W)-1$ since its complement
in $W$ costs at least one by \eqref{eq:configuration-2}.

Discard $W$ with $6(p_i(W)-1)+w_i(W)>h=\Delta/20$.
By summation at most $D=7\alpha N/h\le.14\delta_*N$ are discarded,
costing at most $D+\alpha N$. Elsewhere the nonpivots $T$ satisfy
$p_i(T)+w_i(W)\le h$, leaving public price at least $1-h$ on pivots.

If more than $\tau N$ goods cost at least $1-\Delta$ publicly,
some such $g$ survives in $gR$ since $D+\alpha N<(1-\Delta)\tau N$,
so $p_i(R)\le\Delta+h$. Choose \unitcase{}, $H_0=\{g:p_g\ge1/2\}$.
A survivor without a pivot above $1-2\Delta$ publicly needs two
pivots $x,y$. With $T$ its nonpivots, $xTR,yTR$ each cost at most
$1-\Delta+2h<1$ under $p_i$. By \eqref{eq:configuration-2} and
submodularity, $2b_p>f_i(xTR)+f_i(yTR)\ge1+f_i(R)$ since $xyT$
has value one. Hence $f_i(g)\ge1-f_i(R)>2-2b_p>a_s$, a contradiction.
Thus by cleanliness each survivor has one pivotal head
leaving cost below $2\Delta+h<1/2$. Counting discarded heads at half gives
\begin{equation}\label{eq:prices-6}
 N-D\le |H_0|\le N+2(D+\alpha N),\qquad p_i(F)\le(2\Delta+h)N+D+\alpha N .
\end{equation}

Otherwise choose \paircase{}, $H_0=\{g:p_g\ge\Delta/2\}$. Discard
also witnesses meeting goods priced at least $1-\Delta$, bringing
the bound to $E_0=D+\tau N$.
Survivors have two pivots above $\Delta-h$, precisely their heads.
Nonpivots cost at most $5\alpha N$ altogether and at most $2E_0$
pivots lie in $F$, costing at most $\Delta E_0$ publicly. Hence
\begin{equation}\label{eq:prices-7}
 2(N-E_0)\le |H_0|\le2N+10\alpha N/\Delta,\qquad
 p_i(F)\le6\alpha N+\Delta E_0 .
\end{equation}
\end{proof}

Test \eqref{eq:prices-6} or \eqref{eq:prices-7} with $p(F)$ in place of $p_i(F)$.
Freeze $F$ through demotions. On any reference exterior $F$ set
$u_i^Q(S)=\E f_i(S\cup R_{Q/N}(F))$, $\beta_i(Q)=u_i^Q(\varnothing)$,
$0\le Q\le N$. For regular $i$, $p_i(B)\le1-\zeta<1$ implies
$u_i^Q(B)\le b_p+Qp_i(F)/(N\zeta)$ by Markov since reaching $b_p$
requires sample price at least $\zeta$. Each surviving \paircase{}
pivot $x$ for valid regular $i$ costs below $1-\Delta+h$ under $p_i$, so on the initial exterior
\begin{equation}\label{eq:prices-8}
 u_i^Q(x)\le b_p+Q(6\alpha+\Delta E_0/N)/(\Delta-h)\le b_p+2Q\delta_* .
\end{equation}

\begin{lemma}\label{lem:disjoint-tails}
For normalized monotone submodular $0\le f_i\le1$, tails
$G_j\subseteq F$, $w_j\ge0$ with $\sum_{j:g\in G_j}w_j\le1$ per good,
$d_j\le f_i(B_j\cup G_j)$ and $0<Q\le N$,
\begin{equation}\label{eq:scarcity-2}
 \sum_j w_j(d_j-u_i^Q(B_j))_+
 \le\sum_j w_j(u_i^Q(G_j)-\beta_i(Q))\le N/Q.
\end{equation}
For $0\le t\le Q$ and any $A,B,S$,
\begin{equation}\label{eq:scarcity-3}
 u_i^Q(A\mid B\cup S)\le u_i^t(A\mid S),\qquad
 0\le u_i^Q(S)-u_i^t(S)\le\beta_i(Q)-\beta_i(t).
\end{equation}
\end{lemma}
\begin{proof}
Each deficit is bounded by $u_i^Q(G_j\mid B_j)\le u_i^Q(G_j)-\beta_i(Q)$.
Weighted insertion in \cref{sub:bases-uniform} bounds the sum by
$(N/Q-1)\beta_i(Q)$. Nested samples give \eqref{eq:scarcity-3}
by diminishing returns, also empirically in \eqref{eq:sampling-1}.
\end{proof}

Thus for $\xi>0$ at most $N/(Q\xi)$ witnesses violate
$1-u_i^Q(W\setminus F)\le u_i^Q(W\cap F)-\beta_i(Q)\le\xi$.
Before or after any deletion, transfer from $Q$ to packet rate $t$
costs at most $\widehat\beta_i(Q)-\widehat\beta_i(t)$ empirically.
Realizing the remaining base by \eqref{eq:matching-8} costs at most
table error $\delta_u$ plus packet loss $\eta$ more, even after marking.

The next proposition reduces completion to the cases in
\crefrange{sec:one-head}{sec:two-stocks} and the final matching in
\cref{sec:rainbow}. All limits refer to the sequences under
consideration, with constants allowed to depend on $\eps$. A shortage
$k=o(N)$ may still grow. We allow errors $o(k)$ when $k\to\infty$
and keep bounded shortages exact. The subsequence argument yields a
finite family of procedures for all sufficiently large $N$.

\begin{proposition}\label{prop:price-completion}\label{prop:common-state}
For the scores in \eqref{eq:preliminaries-1}, some $J$ procedures give \emph{correct
progress} (verified disjoint allocation at $a_0$ for all or rejection
of $i$ with $t_i>\mu_i$) with auxiliary probability $\ge c>0$ on all
admissible states with $\delta_*\le\delta_0$, $N\ge N_0$ for fixed
$\delta_0>0,N_0$, uniformly over goods, positive targets and confidence
requests. Time including the table is polynomial for fixed $\delta_*$
and catalogue at inverse-polynomial precision. Implementation loses at
most the numerical budget of \cref{sec:sampling}.
\end{proposition}
\begin{proof}
Unless a finite prefix of the procedures in \cref{sub:algorithm-parameters}
gives uniformly positive maximum success, choose admissible states with $N\ge j$, $\delta_*\le1/j$
and common incoming risks giving each of the first $j$ procedures
success probability below $1/j$.

Preserve vanishing success of every fixed continuation through each
fixed phase. Presample outcomes at all compatible rates. At any designated rate
each continuation's expected conditional success (zero if unavailable,
one after progress) is bounded by success of the fixed combined procedure trying all
rates since phase law, precision and risk are independent of later choices.
Even within any event of probability bounded away from zero, the first $r$
conditional probabilities sum to $o(1)$ in mean for fixed $r$. For each
$r$ take a later index and a history there with sum below $1/r$.

Pass to subsequences throughout. Take $Q\to\infty$ with
$Q(\delta_*+1/N)\to0$ by \cref{lem:rates}, $\xi=1/\lfloor\sqrt Q\rfloor$,
so $\delta_u=o(\xi)$ and $1/(Q\xi)=o(1)$. Require the public and
individual tests in \cref{sub:two-stocks-rejections} at actual rates,
including \eqref{eq:one-head-1} or \eqref{eq:two-heads-1}. Failure of
a full necessary test gives progress. Otherwise use observed guarantees.

In \unitcase{} take limits of $\Lambda/N^2,L_0/N$.
For $\Lambda=o(N^2)$ promote, repeating the rate choice on $F_*$
with primes and $Q'e_F=o(1)$ (\cref{sub:one-head-promotion}).
In \paircase{} fix graph margins by \cref{prop:pair-graphs}.
Before spending prepare exceptional lists (\cref{sub:matching-exceptional})
and use \cref{lem:rates} on the final support. For fixed $t\le Q$ test
$\beta_i(Q)-\beta_i(t)\le\sigma$ (primed after promotion) within
graph and attachment margins and below $s$ of \cref{sub:two-stocks-rejections},
reserving half for errors. Exclude failures from purchases and elective
reservations, few enough to preserve density and fit registration or
raw service (\cref{sub:one-head-reserve,sub:rainbow-release}).

For individual or pooled helpers take the residual shortage $k$
fixed or growing. By the \hyperref[sub:one-head-registration]{registration step} in
\cref{sec:one-head}, either low
expenditure suffices or $L+T_i=\Omega(N)$ for valid candidates,
giving supply in \eqref{eq:scarcity-5} with $E_i\le(1-\lambda)(L+T_i)$.
Compensate displacements by \cref{sec:one-head}.

With absorbers use \cref{sub:two-heads-shortage}. A common cut or
promotion with a positive fraction failing richness supplies crossing
matchings for \cref{sec:two-stocks}. Endpoint tests keep $d_T$ positive
by a fixed margin. Even after $o(N)$ stock changes, the proof of
\eqref{eq:prices-7} or \cref{sub:one-head-promotion} leaves $o(N)$
atypical witnesses per valid buyer, giving $K_*=o(N)$ in
\eqref{eq:two-stocks-2}. Require the full disjunction of local tests. Finitely many patterns leave positive
density sharing levels, bounded data and large classes. Purchases meet
quotas and attachment tests with probability bounded away from zero
using $o(N)$ agents and heads. Finish pair cases with fresh packet
marks by \cref{sub:two-stocks-rejections,sec:rainbow} and verify.

Strict margins admit rational choices. The finitely many phases thus
give qualifying outcomes with probability bounded away from zero,
contradicting vanishing success at completion. Run the prefix afresh
from the same state with equal risk shares, stopping at first progress
by rejection soundness. Couple until first numerical error by
\cref{sec:sampling}.
\end{proof}

\section{One scarce good per witness}\label{sec:one-head}\label{sub:one-head-promotion}

\paragraph{Individual owners or a second stock.}
Following Feng, Hu, Li, and Zhang~\cite{forest}, charge each reservation
together with its owner's correction. Here each needs a disjoint payment.
In \unitcase{} write $u_i,\beta_i$ for $u_i^Q,\beta_i(Q)$.
Call $h$ \emph{legal} if $u_i(h)\ge1-\xi$, $S\subseteq F$ \emph{eligible}
if $u_i(S)\le\beta_i+\xi$. By \eqref{eq:scarcity-3} at zero,
\begin{equation}\label{eq:scarcity-4}
 f_i(h\cup S)\ge f_i(S)+u_i(h)-u_i(S)\ge1-\beta_i+f_i(S)-2\xi.
\end{equation}
List $\widehat u_i(h)\ge1-\xi-\delta_u$ and accept
$\widehat u_i(S)\le\widehat\beta_i+\xi+2\delta_u$ at losses
$2\delta_u,4\delta_u$. An accepted singleton $g$ is \emph{strong}
if $f_i(hg)\ge a_{\mathrm U}$ for every listed $h$, checked directly. In an eligible
tail $f_i(g)>M_i+2\xi+2\delta_u$ suffices, $M_i=a_{\mathrm U}+\beta_i-1$,
since eligibility is hereditary.

Put $F_{\rm old}=M\setminus H_0$, $D=\lceil140\alpha N/\Delta\rceil$,
$e_F=2\Delta+\Delta/20+D/N+\alpha$. Require on regular rows
\begin{equation}\label{eq:one-head-1}
 \beta_i\le b_p+Qe_F,\qquad
 |\{h\in H_0:u_i(h)\ge1-\xi\}|\ge N-D-\lceil N/(Q\xi)\rceil .
\end{equation}
Indeed \eqref{eq:prices-6} gives $p_i(F_{\rm old})\le e_FN$ and
$N-D$ witnesses $h\cup G$ with $p_i(G)<1/2$ on valid rows.
Apply the estimate preceding \eqref{eq:prices-8} and \eqref{eq:scarcity-2}.
With $\delta N=o(N)$ omissions per row, demote the at most
$\delta_H N=\lceil\sqrt\delta N\rceil$ heads missing from over
$\delta_H N$ lists. Trim to $|H|\le N$ and freeze lists.
Take $E=M\setminus H$, $E_0=D+|H_0\setminus H|$. Of $N-E_0$
surviving witnesses at least $N-eN$ have legal head and eligible
tail, $eN=E_0+\lceil N/(Q\xi)\rceil$.

Protect helpers $C_0$ in a maximum matching of regular agents to
strong goods in $F_{\rm old}$. The unmatched set $D_0$ has size
$L_0=N-|C_0|$ including exceptions. Count strong
neighbors $d_i$ in $C_0$, zero for exceptions. Charge individually
if $\Lambda=\sum_i(N-d_i)=\Omega(N^2)$. Otherwise remove exceptions
and rows and columns missing over $\sqrt\Lambda$ strong incidences.
Since $NL_0\le\Lambda$, the resulting \emph{raw rectangle} has
$N-o(N)$ agents and stocks $H,C_1$ of size $N-o(N)$. Each vertex
misses $o(N)$ neighbors and any listed endpoints work together.

On promotion repeat the rate choice and upper baseline test of \cref{prop:common-state}
on $F_*=F_{\rm old}\setminus C_1$, using primes and $Q'e_F=o(1)$.
By the same price estimate each cheap tail satisfies $u'_i(G)\le b_p+2Q'e_F$. For retained
\emph{rich} rows $\widehat\beta'_i\ge1-a_s-\xi'-\delta_u$ require
$N-E_0$ backups $\widehat u'_i(h)\ge2-a_s-b_p-\xi'-2Q'e_F-3\delta_u>a_{\mathrm U}$
since $u'_i(h)\ge1+\beta'_i-u'_i(G)$.

With $e'N=E_0+\lceil N/(Q'\xi')\rceil$, \eqref{eq:scarcity-2}
leaves $N-e'N$ witnesses with eligible $G\setminus C_1$ and
$u'_i(h\cup(G\cap C_1))\ge1-\xi'$. Unless rich,
$u'_i(h)\le a_s+\beta'_i<1-\xi'$ forces a helper, hence exactly
one outside $\ell_0=2e'N$ witnesses since $|C_1|\le N$.
Require $N-\ell_0$ disjoint raw pairs less one per missing endpoint
with $u'_i(hc)\ge1-\xi'$, $u'_i(c)\le b_p+2Q'e_F$, $f_i(h)\le a_s$
by monotonicity and cleanliness. If a positive fraction fail richness,
keep transfer failures below half that fraction and apply
\cref{sub:two-stocks-anchors}. Otherwise pool $C_1$.

\paragraph{Registration and replacement supply.}\label{sub:one-head-registration}

Before purchases test transfer as in the proof of \cref{prop:price-completion} and require $\lceil.04N\rceil$
disjoint padded options by \cref{sub:matching-exceptional}. Individually
test heads on $E$ for everyone and \emph{register} exceptions and
transfer failures on distinct passing heads. In the pool test crossing
pairs on $F'=E\setminus C_1$ outside the rectangle. Only rich rows
passing transfer may purchase there. Others retain raw or exceptional
service.

For $q=N-|H|$ headless payments use scores (primed in the pool)
\begin{equation}\label{eq:one-head-2}
 \widehat v_i(S)=\frac{u_i(S)-\beta_i}{1-\beta_i},\qquad
 s_i=\frac{a_{\mathrm U}-\beta_i}{1-\beta_i}
 \le1-\frac{1-a_{\mathrm U}}{a_s}+o(1)<.419 .
\end{equation}
Indeed richness or a listed head gives
$\beta_i\ge1-a_s-\xi-2\delta_u$, hence $M_i\ge0$ and
$\beta_i<a_{\mathrm U}$ by \eqref{eq:one-head-1}.
Buy distinct $g\in E$ passing $u_i(g)\ge a_{\mathrm U}$ for distinct
available candidates until $q$ purchases or exhaustion. Defer packets.

Individually register displaced owners still needing service immediately.
On departures remove unmatched agents from $D_0$ or release unused
helpers. After $d$ purchases and $r$ registrations, $L=|D_0|$ and
remaining holdings $C$ satisfy $L+|C|=N-r-d$, $|C_0\setminus C|\le r+d$.
In the pool take
$C=C_1$ including spent goods, $D_0=\varnothing$, $L=0$, treating all
candidates as matched. For $K$ helpers spent headlessly (including
purchases and initially surplus winners) we need $q_C+K$ payments using
one head but no $C_1$, $q_C=N-|C_1|$.

\begin{lemma}\label{lem:protected-count}\label{lem:compensation-supply}\label{lem:helper-repair}
Take at least $(1-\gamma)N$ one-head witnesses from a partition and
a union $V_i$ of its headless witnesses. Let $D_i^{\rm free}$ count
those one-head witnesses avoiding $r+d$ reserved goods and meeting $P\subseteq E$
in at most one good, which must belong to $X\subseteq P$.
Then for $E_i=\gamma N+r+d$,
\begin{equation}\label{eq:scarcity-5}
 D_i^{\rm free}\ge N-|P|+|V_i\cap P|-E_i+\tfrac12|X\setminus V_i|.
\end{equation}
\end{lemma}
\begin{proof}
Each reserved good spoils at most one witness. Every further loss
costs at least one, charging half for $X$ and one for $P\setminus X$.
Disjointness leaves $P\cap V_i$ untouched.
\end{proof}

After $d$ purchases at least $k=q-d$ witnesses avoid $H$ and purchases.
Let $V_i$ be the union of any $k$ and put $T_i=|V_i\cap C|$, $D_i=L+T_i$.
For $L_0=o(N)$ first try low expenditure at $B_C=\nu N$
(\cref{sub:one-head-coupling}), automatic for $k=0$. Exhaustion bounds
singleton scores by $.419$, so valid rows with $T_i\le\nu N$ pass.
Below a linear passing cutoff within $\nu N/4$ and registration and
witness-loss margins, register passers or leave them for raw matching.
Releasing at most one helper each leaves $T_i\ge\nu N/2$ on remaining
valid rows.

Linear $L_0$ leaves linear $L$ for small $r$. In both
linear cases fix $\nu'\le\nu/2$ with $L\ge\nu'N$ or failed
low-expenditure tests as above. Try all counts with $D_i\ge\nu'N$ by \cref{lem:local-search}
on unspent goods. Headless programs may use all $E$. Apply
\eqref{eq:scarcity-5} with $X=\varnothing$ for $D_i-E_i$ or more
alternatives using listed heads and eligible helpers in
$F_{\rm old}\setminus P$. Individually $P=C_0$, $E_i=eN+r+d$.
In pooled programs substitute $C_1$ for $C_0$ and $e'N+d$ for
$eN+r+d$ throughout. Avoiding $C_1$ guarantees eligible tails in
$F_*$ and $T_i+q_C-e'N-d$ heads in
$H_i^+=\{h\in H:u'_i(h)\ge1-\xi'\}$.
Test this bound jointly with the count and retest strength on
$F_*$ against the outward list.

In the pool leave bounded-$k$ interval exclusions for raw matching.
Retain $M'=|I|\ge.98N$
pooled candidates, requiring $M'>(1-\gamma/8)N$ for growing $k$
with $\gamma$ in \eqref{eq:one-head-10} fixed before $t,\nu$.
For $k=0$ with linear $L$ take $T_i=0$ and passive matched owners.
Native helper loads are at most $.90011$ up to errors for
$\lambda>.9001/.90011$ by \eqref{eq:bounds-2}.

\subsection{A bounded shortage and the helper flow}\label{sub:one-head-flow}

One direction describes both headless purchases and remaining strong
helpers. Thus a cut short of helpers identifies candidates who spend little there.

For bounded $k>0$ use the \hyperref[sub:one-head-registration]{registration step} including pooled
substitutions. Fix $\sigma=.955$ and $\lambda\in(.9999,1)$ close to
one with $E_i\le(1-\lambda)\nu'N$. At true counts on valid rows
\eqref{eq:scarcity-5} gives $s$ strong and $u$ weak alternatives,
$s+u\ge\lambda D_i$. Unmatched owners have $s=0$ by maximality and
need a \emph{native} head and helper. For matched owners try both
\emph{strong-only} flow ($s\ge\sigma\lambda D_i$) and
\emph{inexpensive} service at prescribed foreign heads
(otherwise $u\ge(1-\sigma)\lambda D_i$).

\paragraph{Headed fees.}
Use \cref{sub:bounds-fees}, absorbing errors within strict margins.
Write $C_*=1-a_{\mathrm U}$, $\tau=C_*-M_i$,
$w=M_i/C_*\in(0,.718283]$ by \eqref{eq:one-head-1} and richness
or listing. For listed $h$ put $x=a_{\mathrm U}-f_i(h)$ and similarly
$x_j$ for weak $h_j\cup G_j$. Cleanliness and \eqref{eq:scarcity-4}
give, up to bin errors and $O(\xi+\delta_u)$, $a_{\mathrm U}-a_s<x\le M_i$ and
$f_i(G_j\mid h)\ge\tau+x+x_j\ge\tau+bx\ge(1/w+b-1)x$
since $f_i(G_j)\ge1-f_i(h_j)$. Use $b=1$ for foreign heads and $b=2$ natively
by binning heads by price and height. Weakness bounds each tail
singleton by $M_i+2\xi+2\delta_u$ since eligibility is inherited.

Apply \cref{lem:local-search} at head price plus $\gamma^N$ times
tail price natively and $\gamma^F$ times tail price alone otherwise.
Mark large chain increments even if free, natively at both heads
($\le2/\Delta$) for \eqref{eq:completion-7}. Keep $q'$ linear after
restrictions by \eqref{eq:prices-2}. For height $D$ and effort
$t$, \cref{lem:categorical-greedy} buys mean $(1-e^{-t})D$ or better
before filtering, on unscaled gains. With one role pinned, apply
\eqref{eq:pinned-ascent} on residual \eqref{eq:prices-1}, adding a
uniform pin among the $q'$ eligible pins of highest estimated final means. Their average
dominates the genuine pins' up to errors, giving $tD/(1+t)$.

For the first three native rows take $q=4,3,2$ respectively and
for foreign heads $q=q_F$. For $q>0$, \cref{sub:bounds-fees} gives
\begin{equation}\label{eq:one-head-4}
 1+bw>qw\left(1+\frac{1}{1-1/e}\right)
 \quad\Longrightarrow\quad \tau+bx>\frac{qx}{1-1/e}+(q-1)M_i
\end{equation}
by linearity on $[0,M_i]$. Collect chain increments to $x/(1-1/e)+\zeta$
for small fixed $\zeta>0$. Overshoot at most $M_i$ up to errors gives
$q$ groups. Use each comparison's cheapest at effort one, paying
at most $1/q$ of tail price. For $q_F=0$ use two efforts since
$(1-e^{-2})/w>1$. Free native tails suffice at effort one.

Normalize positive tail ceilings to sum to one. If deleting the
largest hard role loses at most $c$, price $.90$ buys
$\min\{2(1-1/e)D/3,3(D-c)/4\}$. Indeed group hard ceilings and
eleven equal soft shares. Given three disjoint groups costing
at least $.10$ each, omit one at effort one. Label sampled soft
goods independently by uniform shares, so omission thins rates
proportionally. Losses sum to at most the intact score by submodularity.
Otherwise one or two hard roles cost at least $.10$ with remainder
below $.30$ or $.10$ respectively, since smaller entries collected
to $.10$ cost below $.20$. Delete the largest and take three residual
efforts, pinning any second such role, at cost below $3(.30)$ or
$1/2+3(.10)$.

For remaining native rows let $p_1$ be that largest ceiling (zero
if absent). If $p_1>P_{\rm pin}$, delete the role. Through width
$.5$ effort one suffices since $\tau+2x-M_i\ge2x$. Otherwise pin
the original head at its ceiling and use full scores. Height
$1-M_i-2\xi-2\delta_u$ suffices by $U(1-w)>1.7191>a_{\mathrm U}/C_*$
at tail cost $U(1-p_1)<P_{\rm pin}$.

For $p_1\le P_{\rm pin}$ use a uniform passing singleton of this
role at $h$ if there are at least half as many as comparisons.
Otherwise retain the half losing at most $x$ on deletion, leaving
at least $x/w$ (also for an absent role). Through width $.62$
the remainder suffices at effort one since $1-1/e>w$, or keep
everything at $t=2\gamma^N-1-.0001>\log(1+w)$, paying
$\min(1-p_1,t+p_1)<\gamma^N$ by \eqref{eq:completion-10}.
Above $.62$ use $.90$ since $\min\{2(1-1/e)(1+1/w)/3,3/(4w)\}>1$.
Try the joint pinned program or choose uniformly among linearly many
passing heads with conditional programs, since absent joint success
every retained native head passes.

For inexpensive service minimize over foreign responses and available
strong singletons. At cost $p$, disjoint alternatives cost at least
$(s+u/\gamma^F)p$ up to errors, with $\lambda D_i/(s+u/\gamma^F)\le G_i$
since $s/(s+u)\le\sigma$. Multiplicative weights~\cite[Theorem~3.5]{ahk}
of width $O(N)$ gives incidence bounds scaled by $\lambda D_i$ of
$G_i$ separately per prescribed head and $(1,\gamma^N)$ on native
heads and helpers up to arbitrary fixed error. Keep conditional completions.
Profiles give single and distinct hard pair probabilities $O(1/N),O(1/N^2)$
including random heads. Strong singleton responses meet the single
bound after mixing and use no second helper.

\paragraph{Headless programs.}
On unspent $E$ use one fixed direction for all positions $l$ in the
measured update of Feldman, Naor and Schwartz~\cite{fns}, rounding down from
\begin{equation}\label{eq:one-head-3}
 \0\le\bz_i\le\one,\qquad \bz_i(C)=T_i,\qquad
 x_{lg}\le1-e^{-t_l z_{ig}}\le\min\{t_l z_{ig},1-e^{-t_l}\}.
\end{equation}
Set $p_{ig}=1-z_{ig}$ on available strong helpers in $F_{\rm old}\setminus C_0$,
zero elsewhere. Require $\bp_i(E)\ge\sigma\lambda D_i$ for strong-only
owners since $\bz^*=\one_{V_i}$ leaves all $s$ representatives.

Try more than $k/(\xi_b\eta_b)$ disjoint intervals $(\Delta,b']$
with $\Delta\ll b'$. Tight chains on $k$ disjoint unit witnesses of
$\widehat v_i$ have total weight $k$. Thus outside a fraction $\eta_b$,
dropping this interval and enumerating the $\le k/b'$ heavier goods
by position preserves $1-\xi_b$ per witness in
$f=(\widehat v_i)_\Delta$ of \eqref{eq:completion-7}.

In fee cell $j$ choose $s_i\le s_j<u<1-e^{-r_j}$ by
\eqref{eq:one-head-2} and \cref{sub:bounds-fees}, allowing adjacent
cells within strict buffers. Only the $d$ low hard heights $h_l<u$
need effort. For $d=0$ take zero efforts. Otherwise write $h$ for their binned mean. Their disjoint tails
alone average at least $D=1-h-\xi_b$ by subadditivity, up to bin errors.
At any base of height $y=h_l$ or $0$ (anchored or bare), the mean
$G(v)$ and insertion gains $\bg_v$ at effort $v$ satisfy
$\bg_v\cdot\bz^*\ge d(D-G(v))$ by summing tail gains. Hence as in
\cref{lem:categorical-greedy},
\[
 (\bz^*-\bz_i)\cdot\int_0^t e^{d(v-t)}\bg_v\,dv
 \ge ye^{-dt}+D(1-e^{-dt})-G(t).
\]
In \cref{alg:categorical-greedy} use the integral of any role
failing this target by more than tolerance. With search and estimation
errors smaller still, one iterate passes all roles.
Targeting $u$ before errors takes $t=\alpha(y)=d^{-1}\log[(1-h-y)/(1-h-u)]$.
By concavity and $u<1/2$,
\begin{equation}\label{eq:one-head-5}
 \sum_l\alpha(h_l)\le A(h,u)=\log\frac{1-2h}{1-h-u}<r_i=r_j,
 \qquad d\alpha(0)=U(h,u)=\log\frac{1-h}{1-h-u}.
\end{equation}
Indeed $A$ decreases in $h$. The $m'$ highest low roles cost at most
$m'A/d$. Round efforts down and fit bin, search and rounding errors,
$\xi_b$ and hard erasures $k^2\Delta/b'$ within $u-s_j$ with room for tests.

Exhaust guesses per row before requiring success on a $1-\eta_b$
fraction of intervals. Fix one excluding at most $\eta_bN$ rows by
averaging, keeping their headed programs from passing intervals or raw
service in the pool. Group admitted rows by binned data including cell,
keeping one program with both bases. Uniform coloring by position
respects all hard goods of a row with probability at least $k^{-k/b'}$,
so some coloring respects that fraction of any cohort.

\paragraph{Paying for a cut.}
Send $g\in C$ by $\bw_g$ to its holder or uniformly to pool $I$
of size $M'\ge.98N$. Set $Q_i(J)=\sum_{g\in C}z_{ig}\bw_g(J)$.
For nominees $i_l$, demand $P_j=\sum_l t_lQ_{i_l}(\{j\})$
covers soft displacement by \eqref{eq:one-head-3}. In the pool
$P_j=K_0/M'$ where $K_0=\sum_l t_lT_{i_l}\ge\sum_l\bx_l(C)$.

\begin{algorithm}[tbp]
\caption{Choosing headless recipients for a bounded shortage}\label{alg:headless}
\begin{algorithmic}[1]
\Require $k$ positions, helper assignments, listed heads and tested programs.
\Ensure $k$ nominees and a fractional plan with margins, or abstention.
\For{each ordered choice of distinct nominees and tested roles}
 \State Reserve disjoint hard sets, erase their soft entries, retest scores and defer displaced holders.
 \State Test $P_j\le1$ and $\sum_l x_{lg}\le.9999$ on $C_0$.
 Form head laws before erasures. In the pool require $K_0/M'\le.953$ and head loads $\le.933$ before surplus.
 \State Deduct headless, native and inexpensive loads (at $P_j$) and slack from free ordinary capacities.
 \State Route strong-only $P_j$ on nonnegative remainders with the edge caps below.
 If saturated and all head, helper and reserve tests pass, \Return the plan.
\EndFor
\State \Return abstention.
\end{algorithmic}
\end{algorithm}

Order by increasing $m_i$ defined with \cref{sub:bounds-fees} by
\begin{equation}\label{eq:one-head-7}
 T_i/m_i=K_i(L/m_i),\qquad
 K_i(\ell)=\max\{a_*+c_*\ell,G_i/B,\gamma_i^N/b(\ell)\}-\ell.
\end{equation}
Indeed $mK_i(L/m)+L$ increases from $c_*L<D_i$ to infinity
(differentiate $m^2/(.4245m-L/4)$ below $\ell=.16$).
For $K_i\ge0$, $r_iK_i+\beta\ell\le1-r_i$ by $r_i\le R$ for the
first entry and $\max(r_i,\beta)(K_i+\ell)\le1-r_i$ for maximizing
fees by \eqref{eq:bounds-2}. Hence $m_i\ge(r_iT_i+\beta L)/(1-r_i)=\Omega(N)$.

Take a constant prefix ending at $m$ large enough for $k$ correctly
colored nominees in one cohort A. At $\ell=L/m$ these have
$T_i/m\le K=K_i(\ell)$, $r=r_i$. Outside, $D_i/m\ge K_i(\ell)+\ell$,
so scaling loads by $\lambda$ bounds inexpensive cost per activation
by $B/m$ per good and total native helper load by
$\theta=\min(.90011,b(\ell)\ell)$ since $D_i\ge L$. Allow $S=.9999-\theta$
for remaining charges.

Cap strong-only edges $jg$ at $4P_jp_{jg}/(\eta\bp_j(E))$, $\eta=.0001$.
Route exceptional rows (prefix and interval exclusions) proportionally
on remaining incidences at cost $O(1/N)+O(\eta_b/\nu')$ per good for
$P_j\le1$ as verified below. For each ordinary set $D$ let
$J=J(D)$ consist of nonexceptional strong-only owners with
$\bp_j(E\setminus D)\le\eta\bp_j(E)/2$, including later nominees and deferrals. Others have escaping
capacity at least $(2-o(1))P_j$ after bounded erasures, so max-flow
min-cut needs room only for $J$ in $D$. Cuts sharing such an owner
overlap in at least $\lambda md$ goods, $d=s(a_*+c_*\ell)$,
$s=\sigma(1-\eta)$, by the common surviving mass.

Set $p=\lambda m/|D|\le1/d$ for nonempty $J$ and $p=0$,
$J=\varnothing$ for individual goods. Write $n_i(J)=Q_i(J)/m$,
$Z_i$ the same on nonexceptional inexpensive owners and
$x_i(D)=\bp_i(D)/(\lambda m)$. Then $Z_i+n_i(J)\le T_i/m$ and
$n_i(J)\le|J|/(.98m)$ by distinct holdings or $T_i\le N$.
Per effort the scaled charge per good is bounded by
\begin{equation}\label{eq:one-head-8}
 \lambda(1-px_i(D))+BZ_i+pn_i(J)
 \le1+BZ_i+p(n_i(J)-x_i(D))
\end{equation}
by \eqref{eq:one-head-3} since direct purchases cost at most
$|D|-\bp_i(D)$ before scaling and $px_i(D)\le1$.
Fit the effort-weighted sum in $S$. At $p=0$ this bounds total effort
by $.9999$, covering individual demands and protected loads.

\paragraph{A failed cut supplies the second cohort.}
Any cohort without low roles suffices. For one low role in A use
the exponential bound of \eqref{eq:one-head-3} on direct purchases.
By \eqref{eq:bounds-3},
$\theta+1-e^{-r}+rK\max(B,1/d)<.996/(1-\eta)<.9999$.
Otherwise $d_A\ge2$ and
$S-r-.995rK\ge .005(1-r-\beta\ell)+.0005\ell-.0001
-\ell(.16-\ell)_+/4>.0002$.
For $\ell\le.16$ use $1-r-\beta\ell\ge.397$ and penalty at most
$.0016$. Otherwise the first two terms sum to at least $.0005(1-R)/\beta$.

Test A's anchored efforts of sum $W\le A$, using $A,A_0$ from
\eqref{eq:one-head-5}. Ignore $x_i$ in \eqref{eq:one-head-8}.
Since $W(1+BK)<S-.0002$, failure requires a cut $D_*,J_0$ with
$|J_0|=\Omega(N)$ by the bound on $n_i(J_0)$. Take a correctly colored cohort B there.
For $z=|D_*|/(\lambda m)$, $t=z/s$, $c_i=n_i(J_0)+BzZ_i$, failure
gives $WK>0$ and, averaging by effort,
\[
 K\max(1,Bz)\ge\overline c>z(S/W-1)\ge Kze_0,\qquad
 e_0=(S-A)/(KA)\ge.995>B .
\]
Thus $d\le z<1/e_0$, $W>S/(1+K/d)$ and $\ell<.72$ by
$s(a_*+.72c_*)>1/.995$. In particular $\theta=b(\ell)\ell$.

Apply \cref{prop:two-cohorts} if $d_B\ge1$. Keep all high and the
largest low heights from one cohort, filling vacancies with bare
roles from the other. Only one coloring matters. For the $m_A$ low
roles from A keep the largest $c_i$, assigning efforts in decreasing
order. Their weighted mean still exceeds $Kze_0$ by rearrangement
since old weights are at most $A_0/(d_AW)<1/m_A$.

In B, $z\ge x_i(D_*)\ge sD_i/m$, so $T_i/m\le t-\ell$.
Check the affine bound \eqref{eq:one-head-8} at $p=1/d,0$ against
\eqref{eq:bounds-4}. At $1/d>B$ each charge is at most
$1+(T_i/m-x_i(D))/d$. If $J$ meets $J_0$, overlap gives
$x_i(D)\ge x_i(D_*)-(z-d)$, hence in B
$T_i/m-x_i(D)\le(1-s)t-\ell+z-d=t-\ell-d$, giving row I.
Otherwise disjointness in A gives
$\overline{n_i(J)}+(1-Bz)\overline{Z_i}\le K-\overline c\le K(1-e_0z)$.
Multiply by $B/(1-Bz)\ge1/d$ since $z\ge d>.808$ and $Bz<1$.
This gives row D and covers $p=0$ for every cut using $J=\varnothing$.
At $\ell=0$ the same split gives $K_0/m\le Kt_A+tt_B\le.79$
for total efforts $t_A,t_B$. For A alone use $rK<.6$ by \eqref{eq:bounds-2}.

\Cref{alg:headless} checks actual flows. After failure
$KA\ge d(S-A)>.14$ since $S\ge.72306$, $A\le R$, $d>.808$,
and $1-Bz,1-h-u$ stay uniformly positive. Fix ordinary slack
$\sigma_0$ inside $1-.9999/\lambda$ and packet capacity within it
before taking $1-\lambda$ within the repair allowance, then exceptional
and price errors smaller still. For $k=0$ with linear $L$ use
the \hyperref[sub:one-head-registration]{registration step} without nominees.

\paragraph{Realization.}
Individually let $H',U',M'$ be remaining heads, unmatched and matched
owners after nominations, counting hard displacements until repair.
Then $|H'|=|U'|+|M'|$. Native head loads $a_h$ before erasures
are $\le1/\lambda$ up to errors by $D_i\ge L\ge|U'|$.
Give native menus weight $\lambda^2$ and matched owners weight
$\lambda c_h/\sum_{h'}c_{h'}$ per listed head, $c_h=(1-\lambda a_h)_+$.
The denominator is at least $|M'|+(1-\lambda)|U'|=\Omega(N)$.
Thus atoms are $O(1/N)$ and loads at most $\lambda^2a_h+\lambda c_h
=\lambda\max(1,\lambda a_h)$. Missing $\le\delta_H N$ heads per row
costs $\le\delta_H N$ total.

In the pool give each remaining candidate mass $K_0/M'+\omega$
uniform on the outward list for $H_i^+$ for small fixed $\omega>0$. Outside the prefix
$T_i/m\ge a_*>.847$. Thus $m\le N/a_*$ gives $K_0/M'<.953$
and head loads before surplus are at most $.79/.847+o(1)<.933$
including prefix cost $O(1/N)$. Route extra strong demands proportionally
on available incidences. Extra loads $O(\omega/\nu')$ fit.

Independently per free good assign nominee $l$ probability $x_{lg}$
after erasures. This activates individual holders independently
with probabilities at most $P_j$. Passive holders keep their helpers.
Active and pooled owners use conditional inexpensive menus or independent
strong draws from flow divided by positive demand, so reserved loads
dominate mode averages. Profiles and edge caps give competing incidences
$O(1/N)$ and distinct hard pairs $O(1/N^2)$ including heads.
Thus ticket weights and aggregate codegrees are $O(1/N)$, as are
mass loss per menu and mean loss per surviving ticket from hard
reservations. Soft entries vanish on ticket hard sets.

Ordinary menus avoid $C_0$. Elsewhere give hard and soft colors
mode-averaged loads plus $\sigma_0/4$ each, leaving fixed ratio slack.
Heads are hard except for a small pooled reserve. Fit reserves
within $\sigma_0/4$ by \cref{sub:one-head-reserve}, also on $C_0$
by the $.9999$ test. Use \eqref{eq:matching-7} on conditional menus
without inverse activation factors.

Apply \cref{lem:ticket-rounding} with protected sites, no preliminary
offers and thinning parameter $\vartheta<1-\lambda$ to one linear headed
class. Individually its mass is at least
$|H'|-[2(1-\lambda)+\delta_H]N-O(1)$. Keep these and rounding losses
within repair allowance. In the pool losses below $\omega M'/4$ leave
at least $K_0+\omega M'/2$ winners. Only nominees use $C_1$ after
the $d$ purchases, so $\E K\le d+K_0+O_k(1)$ per ideal run before
conditioning. Each nominee has a product sample of score variance
at most $\Delta$ by \cref{sub:completion-categorical}. Thus small
caps give joint success with arbitrarily high fixed probability by
Chebyshev and a union bound.

\subsection{Coupling payments for a growing shortage}\label{sub:one-head-coupling}

For growing $k=o(N)$ fix $0<\delta_p\ll\eta_p\ll\xi_c\ll\gamma<1/16$,
$\eta_p<\gamma/10$. Require $D_i\ge\nu'N$ and $E_i\le\delta_p\nu'N$
as in the \hyperref[sub:one-head-registration]{registration step}. At low expenditure instead
omit headed service and set $D_i=0,T_i=B_C\ge1$.

For $t_i=.96+\eta_p$ on $D_0$, $1+\eta_p$ otherwise, seek headed and
headless incidences $a_{ig},b_{ig}$ (hard and soft combined) satisfying
for $g\in E,h\in H$
\begin{equation}\label{eq:one-head-10}
 \frac{D_i a_{ig}}{t_i}+\frac{k b_{ig}}{1-\gamma}\le1,\qquad
 D_i a_{ih}\le1+\eta_p,\qquad
 k\sum_{g\in C}b_{ig}\le(1-\gamma)T_i .
\end{equation}
Normalize positive bounds to one with nonnegative prices $\bP(E)+\bQ(H)+u=1$.
At $T_i=0$ forbid headless use of $C$ and omit $u$ and its price term.
Minimize by \cref{lem:local-search} with \eqref{eq:prices-2} after
restrictions and the spreads of \cref{lem:ticket-rounding} at $m=N,k$
respectively. Allow $1+\delta_p$ times average cost and $O(\delta_p/m)$
rounding as in the proof of \cref{lem:local-search}.

At the true count price at least $(1-\delta_p)D_i$ free witnesses
(tail union $S_i$, empty at low expenditure) with tail prices
$\bP/t_i$ discounted by $t_i-\eta_p$. If at least half the affordable headed witnesses
are weak use the native test with $\gamma^N\le.9001$
(\cref{sub:one-head-flow}, \eqref{eq:bounds-2}). Otherwise $i\notin D_0$
by maximality, so mix heads and strong helpers independently in one price
bin. Including $D_i$ this costs at most
$\bQ(H)/(1+\eta_p)+(1-\eta_p/t_i)\bP(S_i)+O(\delta_p)$.

At $\bP+(u/T_i)\one_C$ the headless union costs at most
$\bP(V_i)+u\le1$ since $|V_i\cap C|\le T_i$. Mark large chain
increments even when free for
\eqref{eq:completion-7}. Deletion loses at most $.419$, so $.90$
of rounded cost buys mean $\min\{2(1-1/e)/3,3(1-.419)/4\}>.419$
or better before filtering up to tolerance by \cref{sub:one-head-flow}.
Use effort one if free. This adds at most
$.90(\bP(V_i)+u)/(1-\gamma)+O(\delta_p)$. Since $V_i\cap S_i=\varnothing$,
fixed slack remains below one. Multiplicative weights~\cite{ahk} of
width $O(N+k|E|)$ gives \eqref{eq:one-head-10}. Rejection based on failure of the coupled menu search requires
linear supply and failure at every admissible count.
This restriction does not apply to the necessary repair-list
tests in \cref{sub:one-head-reserve}.

\paragraph{Balancing replacements.}
At low expenditure use uniform weights $\bw$ on linearly many passers.
Otherwise fix passing menus. Fill $kb_{jg}/(1-\gamma)$ on $C$ to
total $T_j$ within unit caps. Route by $\bw_g$ and add one unit per
unmatched column. The resulting matrix $A$ has row sums $D_j$ and entries at most
one individually, $T_j/M'$ in the pool. Divide a stationary law of
the row-normalized matrix (by LP) by $D_i$ coordinatewise and
renormalize. Even at $L=0$,
$w_iD_i=\sum_jw_jA_{ji}\le1/(1-\gamma/8)$, with $w_iD_i=1$ on $D_0$.

Take $c=\eta_p$ with linear supply, any $0<c<\gamma/5$ otherwise.
Give $i$ headless mass $y_i=(1+c)kw_i=O(k/N)$ and headed mass
$\alpha_i=\rho_i w_iD_i$, $\rho_i=1-\gamma/2$ except
$\rho_i=1-2\xi_c$ on $D_0$. With linear supply $\sum_i\alpha_i\ge(1-\gamma/2)\nu'N$
and each replacement charge is at most $(1+c)(1-\gamma)w_iD_i\le\alpha_i\le1-2\xi_c$ by balance.
Averaging \eqref{eq:one-head-10} bounds head loads by
$(1+\eta_p)(1-2\xi_c)$ and exterior loads by
$\max_i\{(1+c)(1-\gamma),\rho_it_i\}\le1-D_{\rm res}$,
$D_{\rm res}=\gamma/9$.

Share owner vertices since $y_i+\alpha_i<1$ except with individual
replacements. There nominate independently at rates $y_i$, overriding
regardless of color. Fix loads before suppression. By independent uniforms
per site (\cref{sub:sampling-prices}) offer below $\alpha_i$, activate
below $\alpha_i+2\xi_c$ including $D_0$. Color held helpers soft below
soft load plus $\xi_c/2$, forcing activation by balance. Split remaining
slack between hard color and reserve.

Apply \cref{lem:ticket-rounding} without preliminary offers, fixing
insertion caps for \eqref{eq:preliminaries-1} before size guards. The nomination cutoff gives codegree
$O(1/k+1/N)$ and \eqref{eq:matching-5} costs $O(1/k)$ in mean.
With arbitrarily high fixed probability keep $k$ headless and at
least $(1-\lambda_B)\sum_i\alpha_i$ headed winners for $\lambda_B<c/2$,
absorbing thinning and $O(k)$ suppressions against linear headed mass.
By activation concentration this leaves $(2\xi_c+\lambda_B)N+o(N)$
or fewer individual repairs including hard displacements.

\paragraph{Cost on $C$.}
Only headless menus spend here. For $\overline T=\sum_iw_iT_i$,
\cref{prop:ticket-charges} bounds expected spending before conditioning
or trimming by $(1+o(1))(1+c)(1-\gamma)\overline T$ per ideal run.
Pooled linear supply gives $\overline T\ge\nu'N$ and at least
$(1-.6\gamma)\overline T$ headed winners.

The low-expenditure case also serves \cref{sub:two-stocks-anchors}.
For normalized monotone submodular scores in $[0,1]$ with target and
available singletons at most $.419$, $k>0$ disjoint units using at most
$B_C$ protected goods altogether certify passage under size guards.
Linearly many passers give $k$ payments with fixed color slack and failure
below $c/4$. For growing $k$, $\overline T=B_C$ gives expectation
at most $(1-2c)B_C$ with cutoffs independent of $B_C$.
For bounded $k$ witness unions certify $\bz_i(C)\le B_C$ in
\eqref{eq:one-head-3}. Use one cohort sharing insertion interval, rounded
heights and anchored efforts for target $.42$. These sum to at most
$-\log(.58)<.55$ before errors by \eqref{eq:one-head-5}. Keep the sum
below $.55$, bounding soft loads and expected soft expense divided
by $B_C$ since $x_{lg}\le t_lz_{ig}$. Coloring, erasure and allocation
by \cref{sub:one-head-flow} add $O_k(1)$ hard expense.

\subsection{Finishing with reserve packets}\label{sub:one-head-reserve}

\paragraph{Repair lists.}
Before nominations test individual backups on $E\setminus C_0$ at $t_F$.
With linear supply require buffered completion at every listed $h$ on
remaining rows. At least $\nu'N/2$ disjoint eligible free tails $G$ have
$f_i(G)\ge1-a_s$ on valid rows, giving
$f_i(h\cup G)\ge2-a_s-\beta_i-2\xi-2\delta_u>a_{\mathrm U}$
by \eqref{eq:scarcity-4}. Completion loses at most $2/(\nu't_F)$ by
\eqref{eq:scarcity-2}.

For individual low expenditure take $\Lambda-NL_0>3\eta_d N^2$, so fewer than
$(1-2\eta_d)N$ rows have $d_i>(1-\eta_d)N$. For other regular rows
use \eqref{eq:scarcity-5} with $P=C_0$, $V_i=\varnothing$, $E_i=eN$
before reservations. Let $X$ comprise eligible helpers in $C_0$ that are not strong. Since
$|X|\ge |C_0|-d_i-N/(Q\xi)$ by \eqref{eq:scarcity-2}, at least
$\eta_d N/8$ witnesses qualify. Removing $P$ loses at most
$M_i+2\xi+2\delta_u$, retaining $a_{\mathrm U}+2s_*$ or more,
$s_*=(2-3a_{\mathrm U})/4$ by \eqref{eq:one-head-1}. Thus for
$t_F\ge16/(\eta_d s_*)$ require $\lfloor\eta_d N/16\rfloor$ backups
at $a_{\mathrm U}+s_*$ by \eqref{eq:scarcity-2}.

\paragraph{Reserve.}
Take $0<4s<a_{\mathrm U}-a_0$ within list buffers. Allow $s$ each
for headless score loss, transfer and packet error. Use $t$ on the
final support for headless purchases and rich backups, the list rate
on $E$ or $F'$ for registrations or exceptional pairs, $t_F$ for repairs.
Reserve disjoint colors independently per site within slack at total
rate below $s/4$, preserving activations and bounded nominee loads
($\le.9999$ per protected site, $\le.55$ at low expenditure).
Also reserve pooled stock sites at small fixed rate, using
\eqref{eq:matching-7} on remaining colors including heads.
Give direct purchases and bounded hard pins virtual colors and discard
their $o(N)$ sites and labels. By independence all pooled exceptional lists
retain linearly many doubly reserved pairs with high probability. Choose greedily and return unused goods. Apply
\cref{lem:disjoint-packets} unconditionally per support by uniformity
in users and bases in \eqref{eq:matching-8}.

\paragraph{Balance.}
At low expenditure Markov gives $O(\nu N)$ expense jointly with
success. In the pool this permits $q_C+K$ greedy backups on unused
rich rows passing transfer. For pooled linear supply cap $K$ at $K_0+\omega M'/8$ for
bounded $k$, $(1-.8\gamma)\overline T$ for growing $k$. Each exceeds
$\E K$ and falls below headed counts by $\Omega(N)$, since $d=o(N)$
and $(1+\eta_p)(1-\gamma)\le1-.9\gamma$. Markov gives fixed positive
success. Make all other failures rarer in total. Keep $k$ headless
winners, update $K$ downwards and retain $q_C+K$ headed winners.
After $r=o(N)$ exceptional pairs, $N'=N-q-q_C-K-r$ agents remain with
$N'$ heads and $N'+q$ helpers. Discard $q$ helpers. Surplus or small
$\nu$ gives $N'=\Omega(N)$.

Individually assign registration and headless packets first.
At rate $\mu/2$ each they mark $\mathrm{Bin}(|C_0|,\mu)$ helpers,
at most $2\mu N$ with high probability. With linear supply repair
displaced passive owners too. Release ordinary assignments until at least
$2\delta_H N$ heads are free, adding at most that many repairs. Give
each repair a distinct packet at its final listed head.

At low expenditure restrict the matching to unpaid agents and unspent
helpers. At most $L_0+B_0$ remain uncovered,
$B_0=O(\nu N)+r+d+2\mu N$. Each uncovered high-degree agent has
more surviving neighbors than high-degree agents. Match her without
displacing another such agent. Give remaining uncovered agents
unregistered backups greedily with repair packets.

Exactly $q$ headless payments balance remaining agents and heads.
By the release rule or linear size with $o(N)$ omissions, each remaining
graph has minimum degree at least half a shore. Apply Hall.

Fix low-expenditure slack and capacity before fitting $\nu$, hence
pooled $t$ or individual $t_F$ first. For individual linear supply
fix large $t_F$ and capacity within $D_{\rm res}$ or the slack of
\cref{sub:one-head-flow} before fitting $2\delta_H$ and $2\xi_c+\lambda_B$.
Fit $2\mu N$ within unused repair and degree margins. Keep $r<.04N$
within registration capacity and witness-loss margins, also fitting
$L_0+B_0$ repairs and $r+L_0+B_0<\eta_d N/16$ for rematching.
Only then choose individual $t$ by \cref{lem:rates}. Linear capacity
suffices for $q=o(N)$.

\section{Two scarce goods per witness}\label{sec:two-heads}

\paragraph{From observed pairs to a common cut.}

In \paircase{} use Edmonds' algorithm~\cite{edmonds} to require
\begin{equation}\label{eq:two-heads-1}
 q=N-\lceil(\tau+150\alpha/\Delta)N\rceil-\lceil N/(Q\xi)\rceil-d_H=N-o(N)
\end{equation}
disjoint \emph{designated pairs} per regular row after $d_H$ head deletions.
Test \eqref{eq:prices-8}, raw endpoints at least $1-b_p$, raw pairs
above $t_g=.65$ by a fixed margin and $u_i^Q\ge1-\xi$ on pairs,
using \eqref{eq:sampling-1} with outward errors absorbed in $\xi$.
Indeed the private pairs in the proof of \eqref{eq:prices-7} lose
over $1-b_p$ per deletion, so exceed $2(1-b_p)>t_g$.
Their total completion deficit is at most $N/Q$ by \eqref{eq:scarcity-2}.

On designated endpoints $P_i$ let $K_i$ keep all edges reaching
$t_g$ under $u_i=u_i^Q$ whose mates also reach it together.
Every endpoint has a neighbor in every designated pair since each
two-by-two block admits a perfect matching by submodularity,
\begin{equation}\label{eq:scarcity-8}
 u_i(xz)+u_i(yz)\ge u_i(xy)+u_i(z)\ge 1-\xi+1-b_p>2t_g
 \quad(xy,zw\text{ designated}).
\end{equation}
Keep these graphs fixed. For missing $uv$ in row $i$, $u\in P_i$,
an \emph{absorber} is $xy\in K_j$ disjoint from $uv$ with
$ux\in K_i$, $vy\in K_j$. Pack absorbers greedily per other regular
row $j$, excluding all designated pairs met by each choice.
The edge $xy$ may itself be designated.

\begin{proposition}\label{prop:pair-graphs}
Along a subsequence under \eqref{eq:two-heads-1}, with $|H|=2N+o(N)$,
$o(N)$ exceptions and vanishing errors, demote $o(N)$ heads so each
remaining head is designated on all but $o(N)$ regular rows and
one alternative holds.
\begin{enumerate}[leftmargin=*,label=(\ref{prop:pair-graphs}\ablue{\alph*}),ref=\theproposition\alph*]
\item\label[proposition]{prop:pair-graphs-a}
Each such request on remaining heads packs at least $\alpha_gN^2$
absorbers summed over donors for fixed $\alpha_g>0$.
\item\label[proposition]{prop:pair-graphs-b}
Across a common cut with shores of size $N+o(N)$, all but $o(N)$
regular rows have $o(N)$ noncrossing designated pairs and miss
$o(N^2)$ crossing edges in $K_i$. Each head misses $o(N^2)$
incidences with these rows and opposite heads.
\end{enumerate}
\end{proposition}
\begin{proof}
For $\mu N=o(N)$ omissions per row demote heads missing on over
$\sqrt\mu N$ rows, at most $\sqrt\mu N$. Unless (a) holds along
a subsequence take $uv$ packing $o(N^2)$ and any $q$ neighbors $A$ of $u$ in $K_i$.
All but $o(N)$ donors $j$ designate $v$. For a typical such $j$,
discard the $o(N)$ designated pairs meeting the packing or $uv$.
Choose one neighbor of $v$ per surviving pair to form $T$.
No edge of $K_j$ joins surviving $A$ to $T$, by maximality.
In particular, each surviving member of $A$ belongs to $T$, since
otherwise its mate in $T$ would complete an absorber. Only $o(N)$
of $A$ fail to survive, so $|A\triangle T|=o(N)$. Almost every pair
crosses $A$, which spans $o(N^2)$ edges. Degree at least $q$ on $P_j$ gives the
row bound. Apply the same square-root cutoff to missing incidences
per head.
\end{proof}

\subsection{Paying for additional exchanges}\label{sub:two-heads-saving}

\begin{lemma}\label{lem:nonroot-saving}
Each of $Q$ disjoint unit witnesses has $j\le2$ roots in public
roles and nonroots in a prescribed domain. Any nonroot deletion
leaves value $\ge b+\xi_p$, $\xi_p>0$ fixed. At nonnegative prices
with mean costs $P_R,P_N$, \cref{lem:local-search} respects these
domains for fixed $\eta>0$, large $Q$. Late payments attain buffered
conditional mean $b$, \eqref{eq:two-stocks-6} and any small fixed
insertion cap at expected cost $\le(1+\eta)(P_R+P_N)$. Preliminary
payments pass buffered $b$ before conflicts with incidences $O(1/Q)$
at expected cost $\le(1+\eta)P_R+(1-\Delta_0)P_N$.
Preliminary rank, buffer and $\Delta_0>0$ depend only on score gaps.
\end{lemma}

\begin{proof}
Fix $b<u<b'<\min\{1-1/e,b+\xi_p\}$, $-\log(1-b')<t<p_0<1$.
Mark roots and chain increments exceeding the late cap or preliminarily
$\Delta<(1-p_0)(b'-u)^2$. In a profile \eqref{eq:prices-1} of
$Q'=\Omega(Q)$ witnesses let $A,C$ sum root and hard nonroot
ceilings, $B$ be the soft budget. By \cref{lem:categorical-greedy}
on \eqref{eq:completion-7} effort one late or $t$ preliminarily beats
$b'$ with slack. Fill roles and filter distinct tuples at mean $b'$
by \eqref{eq:prices-2}. Preliminary variance $\le\Delta$ gives
success probability $\ge p_0$ at $u$ per tuple.

Alternatively drop a hard nonroot of largest ceiling if present, saving
$\ge C/k$, $k=2+\lceil1/\Delta\rceil$. Pin the remaining hard core.
By \eqref{eq:pinned-ascent} on $\min\{b',f_i\}$ with fixed large soft
effort $V<Q'$, some iterate has mean deficit over genuine cores
$\le b'/(V+1)+\epsilon<(1-p_0)(b'-u)/4$ for small accuracy $\epsilon$.
Thus at least half succeed at $u$ with probability $\ge(1+p_0)/2$.
Try each iterate, solving for a law on profile cores of distinct goods
certified above $p_0$ by buffered estimates with incidences
$\le2/Q'$. Disjointness certifies this LP.

Condition on success at $u$ charging $\by/p_0$ (\cref{sec:sampling}).
The cheaper bound $A+C+\min\{tB/p_0,VB/p_0-C/k\}$ saves a fixed
fraction $d>0$ of $C+B$ by weighting the second term lightly.
With nonroot multiplier $\rho=1$ late or $1-d$ preliminarily, profiling gives
$A+\rho(C+B)\le(1+\eta')(P_R+\rho P_N)$.
Take $\Delta_0<d$, then $\eta'$ small.
\end{proof}

\paragraph{Pooling equal receipts.}
In \cref{sub:two-heads-shortage} and the case of three large counts in
\cref{sub:two-stocks-large}, pool raw and supplementary receipts by subtype.
Root deletions beating targets bounded away from zero by a fixed
factor $1+\zeta>1$ supply late supplements.
Use \eqref{eq:pinned-ascent} on unscaled gains with \eqref{eq:completion-7}
at integer effort $J>1/\zeta$, choosing any retained pin as in
\cref{sub:one-head-flow}. This gives late spread and buffer, charging
nonroots $J$ times and the pin once up to profile errors.

Fix $J,\Delta_0$, preliminary rank and buffer $a$ and late margin.
For small rational fourth power $\gamma$ put
$s=\gamma^{3/2}$, $c=s/32$, $\lambda=\gamma^{7/4}\ll c$.
Per witness fill preliminary density $\gamma$ with late tickets
to raw density $1+\gamma\Delta_0/4$ if rootless, $1-s$ otherwise.
With $j>0$ split $3s/j$ supplements equally among deletions.
Total density lies in $[1+2c,2]$. At precision $s^2$ root coefficients
are $\le1-s+3s/4+O(s^2)$ and $\gamma\Delta_0$ covers extra
raw mass and $O(sJ)$ on nonroots. Thus coefficients are $\le1-4c$
on combined site and stock prices, $\le3\gamma/2$ on additional
preliminary prices. For $R=o(N)$ disjoint witnesses per row,
multiplicative weights~\cite{ahk} of width $O(m(R+1))$ gives
site bounds $1-2c,2\gamma$ and stock bounds $(1-2c)V$ for
comparison expenses $V$, up to inverse-polynomial errors.

Average over $M'=\Omega(N)$ passing owners sharing active subtypes.
Phase density $\rho$ on personal count $Q_i$ gives mass $\rho Q_i/M'$,
hence owner load $O(R/M')$. By \cref{eq:two-stocks-6,eq:matching-7}
late codegrees are $O(1/M'+1/\min Q_i)$.

Apply \cref{lem:ticket-rounding} at tolerance and risk $\gamma^2$
with $e_0=3\gamma$ below one eighth of late margin.
Only roots are mandatory, so at subtype mean count $q$ expected
shortfall is $\le2\gamma^2 q+\gamma q e_0(2+1/a)$,
giving failure $O_a(\gamma^{1/4})$ per class by Markov at $\lambda q$.
Use \cref{prop:ticket-stocks} at scale $(V+1)+(L-1)$ charging
preliminary $\by/p_0$. Fix late cap before rank, then variance
cutoff, then $L,\min Q_i$ large and $R/N$ small.

With probability $\ge1/2$ including sampling we keep
$\lceil(1+c)q\rceil\le2q$ successes per active subtype at costs
$\le(1-c)V+\lambda L$. For mean receipts $\mathcal R$, expenses
$\mathcal E=V$, omissions $\le B\le cL/2$ and $\mathcal R+\mathcal E\ge L$,
realizations satisfy even without active subtypes
\begin{equation}\label{eq:receipt-margin}
 (\mathcal R'-\mathcal E')-(\mathcal R-\mathcal E)
 \ge c(\mathcal R+\mathcal E)-(1+c)B-\lambda L>0 .
\end{equation}

\subsection{Closing a single total shortage}\label{sub:two-heads-shortage}

In \cref{prop:pair-graphs-a} trim $H$ to size at most $2N$.
For regular buyers passing transfer, $S$ outside $H$ worth
$\ge\theta=.30$ admits linearly many heads reaching $b$ with slack.
Indeed $u_i^t(Sx)+u_i^t(Sy)\ge1-\xi-\sigma+\theta>2b$
by submodularity on designated pairs $xy$.

Match buyers greedily to such singletons until maximality or
$D=2N-|H|=o(N)$ matches. Exclude matched owners from purchases
and protect the matched goods $J$ like heads, putting $P=H\cup J$,
$U=M\setminus P$. If $d=D-|J|>0$, remaining buyers value
singletons of $U$ below $\theta$. In a valid partition take positive
terms until reaching $d$, counting $n_h$ witnesses with $h$ protected goods.
\begin{equation}\label{eq:two-heads-6}
 \sum_W(2-|W\cap P|)=d,\qquad d\le2n_0+n_1\le d+1 .
\end{equation}

For large $d$ require $h$ roots in $P$ and nonroots in $U$.
Nonroot deletion preserves $1-\theta>b+\xi_p$ for small $\xi_p$.
Root deletion preserves $1-a_s>\theta$ by cleanliness.
Raw payments earn $2-h$ credits, as do supplements for $h=1$
at $\theta$ with one head attached. Omit classes below $cd/4$
credits. Apply \eqref{eq:receipt-margin} with active counts $\ge cd/8$,
$R=d+1$, $L=d$, $\mathcal R\ge d$, $\mathcal E=0$, $B\le cd/2$.

For bounded $d>0$ use $n_h$ raw slots with $h$ protected goods.
Allow bounded slot count $l$ and protected counts per slot in the
\hyperref[sub:two-stocks-bounded]{bounded case} of \cref{sub:two-stocks-large}. Fix $a=(b+4w)/(1-w)<1-1/e$,
$w>0$. As in \cref{sub:one-head-flow} drop a band $(\Delta,b']$
of ordinary chain weight $\le w$ among more than $l/w$ disjoint
bands with $l^2\Delta/b'\le w$, $l\Delta/w^2\le1/16$.
Mark larger increments and protected goods hard. Disjoint tails
certify \cref{lem:heterogeneous-completion} at $a$ for
$\min\{1,f_{i,\Delta}/(1-w)\}$, yielding rates $q_j$ with
$1-\sum_jq_j\ge s_0>0$ even rounded up on a fine grid.

Enumerate bands, rates and disjoint hard sets $H_j$ with
$\le l/b'$ ordinary goods overall. Require estimates of
$\E f_{i,\Delta}(H_j,R_{q_j}(U))$ at least $b+7w/2$ to error $w/2$.
For common band, rates and counts, independent uniform coloring
by slot respects each list with constant probability even with
extra bounded hard slots. Thus bounded enumeration finds disjoint
sets for distinct owners. Excluding their $\le l^2/b'$ ordinary
hard goods, independently send each remaining good of $U$
to slot $j$ with probability $q_j$. Means $\ge b+2w$ and variances
$\le\Delta$ give all slots $b+w$ except with probability $\le1/16$.

Try all counts with size guards on positive fractions sharing bounded
data and active classes. Joint failure gives no rejection.
Keep only purchases through $d$ credits, returning all other goods.
Only kept uses of $J$ cancel matches. Greedily attach distinct
heads to supplements and surviving matches. With $y$ cancellations,
physical savings total at least $(d+y)+(|J|-y)=D$, leaving two heads
per unpaid agent. Apply \cref{sec:rainbow} with $J$ pinned and
scores above $a_0+5s$ as in \cref{sub:two-stocks-rejections}.

\section{Meeting two simultaneous shortages}\label{sec:two-stocks}\label{sub:two-stocks-anchors}

A common cut in \cref{sec:two-heads} and the second stock of helpers
in \cref{sec:one-head} lead to the same problem. Each shortage is
signed. To use a surplus on one side to cover a deficit on the
other, we must know how much we can transfer.

\begin{lemma}\label{lem:signed-balance}
Let $r_A,r_B$ be signed integer shortages and $X,Y$ the net integer
savings after compensating displaced owners. Suppose the attainable
savings after transfer are $(X+z,Y-z)$ for exactly the integers
$-H_-\le z\le H_+$, where $H_-,H_+$ are nonnegative integers
and each transfer is realizable in one direction. Both quotas can be met exactly when
\begin{equation}\label{eq:scarcity-7}
 X+Y\ge r_A+r_B,\qquad X+H_+\ge r_A,\qquad Y+H_-\ge r_B.
\end{equation}
\end{lemma}
\begin{proof}
The inequalities say \([-H_-,H_+]\) intersects \([r_A-X,Y-r_B]\) at an integer.
\end{proof}

\paragraph{Anchors and reservations.}
Use the common cut or \((H_A,H_B)=(H,C_1)\) after promotion.
Eligible buyers are regular rows passing transfer and crossing tests.
Exclude reservation owners, exceptional rows and rich rows after promotion.
Over each buyer's \(N-o(N)\) observed crossing pairs \(ac\) average uniformly
\(U_A(S)=\E u_-(a\cup S)\), \(U_B(S)=\E u_+(c\cup S)\),
freezing \eqref{eq:sampling-1}. Here \((u_-,u_+)=(u_i^Q,u_i^Q)\)
in \paircase{}, \((f_i,u'_i)\) after promotion.

Put \(s_T=U_T(\varnothing),\ d_T=b-s_T,\ g_T=U_T-s_T\),
\(m_0=1-b,\ J_0=2b-1\).
Bound excess over \(b_p\) in \eqref{eq:prices-8} or \(2Q'e_F\)
in \cref{sub:one-head-promotion}, including errors, by
\(0<\eta<(b-\max\{a_s,b_p\})/2\), giving \(d_T\ge\eta\).
Since \(u_+(ac)\ge1-o(1)\), \eqref{eq:scarcity-3} gives
\(U_A(S)+U_B(S)\ge u_-(S)+\E u_+(ac\cup S)\).
Thus for unit witnesses \(W\) and arbitrary \(S\),
\begin{equation}\label{eq:scarcity-9}
 g_T(W)=m_0+d_T,\qquad f_i(S)\le u_-(S)\le J_0+\sum_T(g_T(S)-d_T)+o(1).
\end{equation}

Trim each shore to at most \(N\). Start \(C_A=H_B,C_B=H_A\).
A \(T\)-strong site has measured \(U_T\ge b\). While
\(r_T=N-|C_T|>0\), greedily reserve such ordinary goods
(outside both stocks) in \(C_T\) for distinct eligible owners.
These \(o(N)\) goods form \(J_T\) for each side.
Stop if both quotas vanish.

A raw payment saves both heads. A type $T$ payment or reservation
is scored by $U_T$, needs one $H_T$ head and saves the opposite head. Spending in \(C_T\) costs one \(T\) credit.
With \(h_T(W)=|W\cap C_T|\), credits \(1-h_T\) sum to \(r_T\) over
a partition. An inclusion-minimal covering family \(\cW\) has no
mixed witness. All using at least two stock goods credit one side
\(T\) since opposite pairs contribute nonpositively. They number
at most \((r_T)_+\) by minimality. Bound smaller witnesses by
\(e_0=\ell_0+|H_0\triangle(C_A\cup C_B)|\), using the worst eligible
exception bound from the proof of \eqref{eq:prices-7} or \cref{sub:one-head-promotion}
(\(H_0=H\cup C_1\) after promotion). Since stock use is at most
\(2|\cW|-r_A-r_B\),
\begin{equation}\label{eq:two-stocks-2}
 \sum_{\cW}(1-h_T)\ge r_T,\qquad
 \max\bigl\{|\cW|,\sum_{\cW}(h_A+h_B)\bigr\}
 \le K_*:=\lceil1+5e_0+4\max_T|r_T|\rceil=o(N).
\end{equation}

For \(r_B=0<r_A\) up to symmetry continue \(B\) reservations
to maximality or \(L=\lceil C_*(K_*+1)\rceil\) more.
Below cap recompute \eqref{eq:two-stocks-2} with signed quotas.
At cap buy \(A\)-strong goods outside \(C_A\) on distinct unused
eligible rows until maximality or \(r_A\) purchases. After \(p\)
purchases at least \(k=r_A-p\) original witnesses in \(\cW\) avoid
them and \(C_A\), using at most \(D=K_*+L\) goods in \(C_B\).
For \(k>0\) require every remaining eligible row to pass
\cref{sub:one-head-coupling} outside \(C_A\) on unspent goods,
protecting \(C_B\) at budget \(D\). Under \(\min\{1,g_A/(m_0+d_A)\}\)
these witnesses score one and target and available singletons at most
\(d_A/(m_0+d_A)+o(1)\le J_0/b+o(1)<.419\) by \eqref{eq:scarcity-9}.
Take \(C_*\) last for \(.55D+O_k(1)\le(1-2c)D\) at bounded \(k\)
and \(L-p\ge(1-c)D\) since \(p\le K_*\). With linear passing supply,
Markov's inequality at \(L-p\) leaves success at least \(c/(1-c)-c/2>0\)
allowing \(c/4\) each for service and coupling (\cref{sec:sampling}).

\paragraph{Counting transfers.}
Otherwise ordinary goods are weak both ways for remaining buyers. For opposite stocks
\(P,O\), sign \(\sigma=+\) when \(O=A\), \(-\) otherwise, match
unused eligible owners to \(O\)-strong sites of \(C_P\) for transfers
toward \(O\). Build disjoint banks \(J_\sigma\) to maximality or
\(6(K_*+1)\) each. Exclude all held owners.

Orient \(W\in\cW\) to avoid \(C_O\). Write \(h=h_P(W)\), \(j\) for the number
of pivots leaving value below \(b+\xi_p\) on deletion,
\(0<\xi_p<2/3-b,\ 1-b-\xi_p>J_0\).
Then \(j\le2\) as in \cref{lem:pivots}. All pivots are protected since
ordinary singletons score at most \(J_0+o(1)\). A deletion is rich for \(T\)
if its gain reaches \((1+\zeta)d_T\), \(0<\zeta\),
\((1+2\zeta)J_0<m_0\). Deleting a \(T\)-weak site leaves gain
at least \(m_0-o(1)\). Every deletion leaves value
\(\ge1-a_s\ge m_0\), forcing richness somewhere by \eqref{eq:scarcity-9}.

Class Z has \(j=0\). With one pivot take E if deletion is \(O\)-rich,
otherwise F if \(h=1\). Thus F has an \(O\)-strong root with \(P\)-rich deletion.
Among the rest take N when some protected site is \(O\)-strong, setting
\(j=2\) for accounting. Otherwise D has two \(O\)-weak pivots.
Use \(O,P,O\) supplements in E,F,D respectively, retaining one pin in D.

Each witness receives \(2-j\) credits (both for Z, \(O\) for E,
\(P\) for F), pays \(h-j\) on \(P\), and transfers one toward
\(O\) in F, N and D, giving \((1,1-h)\) on \((O,P)\).
Enumerate counts and protected incidences up to \(K_*\) by class,
sign, root type and \(\min(h,3)\), checking \eqref{eq:two-stocks-2}
and common orientation for \(h\ge2\).

Sum receipts \(I_T\), expenses \(V_T\) and transfers
\(T_\sigma=F_\sigma+N_\sigma+D_\sigma\).
Maximality puts distinct F and N sites in the bank below cap, so
\(u_\sigma=|J_\sigma|-F_\sigma-N_\sigma\ge0\) (at cap \(u_\sigma>K_*\)).
Thus \(r_O\le I_O-V_O+T_\sigma-T_{-\sigma}
=|J_\sigma|+\mathcal R_O-\mathcal E_O\). Transfers cancel
in the sum. Count \(\cC_i=\mathcal R_i+\mathcal E_i\), \(i=0,A,B\), where
\begin{equation}\label{eq:two-stocks-3}
 (\mathcal R_0,\mathcal E_0)=(I_A+I_B,V_A+V_B),\qquad
 (\mathcal R_O,\mathcal E_O)=(I_O+D_\sigma,V_O+T_{-\sigma}+u_\sigma).
\end{equation}

Choose \(B_{l+1}>2B_l\) after each bounded level, with more gaps
than counters and subtype counts so some open gap is empty.
For large \(\cC_0\le\cC_A+\cC_B\) at most one side is bounded.
Average over a positive fraction sharing level, bounded data and large subtypes.

\subsection{Three large counts or a bounded total}\label{sub:two-stocks-large}

\paragraph{All three counts are large.}
Buy tickets by \cref{sub:two-heads-saving} for large subtypes except N.
In \cref{lem:nonroot-saving} take pivots as roots in \(C_P\),
\(O\)-strong for F. Require distinct hard goods and ordinary
nonroots, admitting \(C_P\) nonroots when declared.
Raw and supplementary payments repeat the receipts in
\eqref{eq:two-stocks-3}. Charge protected nonroots in \(V'_T\),
including D in advance. Count raw F roots in \(T'_\sigma\), all other
bank hits in \(u'_\sigma\). Each raw F supplies a transfer replacing
any bank pair it hits. With D offers and surviving pairs as optional
transfers, this gives \(X+Y=\mathcal R'_0-\mathcal E'_0\) and
\(X+H_+\ge |J_+|+\mathcal R'_A-\mathcal E'_A\), likewise for \(B\).

Fix charges by role before soft draws, erasing soft copies of hard
goods. For \(O\) count disjoint nonroots and reverse F roots in
\(C_O\) against \(V_O,T_{-\sigma}\). Bank hits in \(C_P\), including
D roots, fit \(u_\sigma\) by disjointness with F and N below cap
and the footprint bound at cap. Apply multiplicative weights~\cite{ahk}
and \eqref{eq:receipt-margin} with \(R=K_*\), \(V=\mathcal E_i\),
\(L=B_{l+1}>4m_*B_l/(c-\lambda)\) after rounding cutoffs.
The \(m_*\) subtypes omit at most \(2m_*B_l\le cL/2\) receipts
since N contributes none. Apply \cref{lem:signed-balance}, releasing
unused D offers. Before transfers twice the mean root count plus
protected nonroots costs at most
\(2(K_*-\mathcal E_0)+(1-c)\mathcal E_0+\lambda L\le3(K_*+1)\)
since \(L\le\cC_0\le3K_*\). Total agent and stock use is \(o(N)\).

\paragraph{A bounded total.}\label{sub:two-stocks-bounded}
Give each witness contributing to \(\cC_0\) a raw slot.
The \(l\le\cC_0\) slots use \(h_T\) goods per stock,
\(F=h_A+h_B\le3\cC_0\) since each uses at most two beyond expense.
The rest are N or D with \(h=j=2\) on one side \(P\) (either if none).
By \eqref{eq:two-stocks-2} they cover \(k=(r_O-l+h_O)_+\)
transfers with \(l-h_P-k\ge r_P\).

Use \cref{sub:two-heads-shortage} protecting both stocks,
\(b+4w<2(1-b-\xi_p)\). Fix both counts and bank hits per slot.
With \(z\) hits on \(J_\sigma\), require jointly
\(d=(k-|J_\sigma|+z)_+\) disjoint raw pairs worth at least \(b+w\)
(dyads) outside slots in \(C_P\setminus J_\sigma\) by Edmonds'
algorithm~\cite{edmonds}. At cap \(d=0\). Otherwise at most
\(|J_\sigma|-z\) remaining witnesses hit the bank, including every N.
Each other witness supplies a dyad by adding its pivot losses.

For \(d\ge d_{\min}\) take common \(\rho>0\) with
\(\widehat d_O+2\rho<m_0\). For \(R=R_p(U)\) on \(U=M\setminus(C_A\cup C_B)\)
at \(p=200/(\rho d)\) require estimated probability at most \(.03\)
of fewer than \(3d/2\) sites \(x\in C_P\setminus J_\sigma\) scoring
\(\widehat U_O(x\cup R)\ge b+\rho\), using fresh samples to error
\(.01\) (\cref{sec:sampling}). In genuine D witnesses \(xy\cup T\),
weakness of \(y\) gives \(\widehat g_O(x\cup T)\ge m_0\).
Each failing endpoint costs \(\widehat g_O(T\mid R)>\rho\).
Charging disjoint tails twice costs at most \(2/p\) in expectation
by \eqref{eq:scarcity-2}, giving probability at most \(.02\)
for \(d/2\) failures among \(2d\) endpoints.

Group and color as in \cref{sub:two-heads-shortage} fixing orientation,
rates, band and counts including hits. For \(d<d_{\min}\)
include dyads as hard slots. Otherwise \(d-F\) unused rows each
retain \(d-F\) dyads outside slots. Apply \cref{lem:raw-rainbow}
(Correia, Pokrovskiy, and Sudakov~\cite[Theorem~3.1]{cps}) at
\(0<\nu<\min\{1/12,\rho s_0/1600\}\), keeping \(d-a\) dyads,
\(a=F+\lfloor\nu(d-F)\rfloor\).
Take \(d_{\min}\) large per band for this, \(6a<d\),
\((4a+1)p\le s_0\) and \(pl^2/b'\le.01\) (\(s_0=b'=1\) if \(l=0\)).
Give \(4a\) fresh rows rate \(p\) each in the slots' categorical draw
since \(d=o(N)\). Excluding forced sites costs at most \(pl^2/b'\)
per row. With failure at most \(.05\) each, Markov gives \(2a\)
successes together with slots except with probability at most \(.1+1/16\).

For each missing transfer take two fresh successes, each retaining
at least \(3d/2-F-2a>d\) choices outside slots and previous repairs.
Pay one by her draw and a free site if possible. Otherwise both
lists lie on at most \(2d\) current dyad endpoints, so some dyad has
opposite endpoints on the two lists. Replace it by both typed transfers,
releasing its owner. Including \(k-d\) bank pairs pays \(l+k\)
agents with at most \(F+2k=o(N)\) protected goods.

\subsection{One bounded count and a large total}
\label{sub:two-stocks-asymmetric}

Suppose \(\cC_A\) is bounded and \(\cC_0\) large, up to symmetry.
Absorb losses on \(B\). By \eqref{eq:two-stocks-3} only E with one protected good in \(C_A\),
\(\mathrm F_+\) and \(\mathrm N_+\) can exceed the gap.
After the splits below write \(E,F,N_+\) for their large counts.
For the \(m\) remaining witnesses put \(L=V_B+2m\), covering
their \(C_B\) footprint since each uses at most two above expense.
As \(m,V_A=O(1)\), \(\cC_0=E+F+L+O(1)\) and \eqref{eq:two-stocks-2}
gives \(r_A\le F+N_++m\), \(r_B\le E-N_+-L+3m\).

\paragraph{Finite slots.}
Truncate \(J_+\) at \((r_A)_+\) to \(J^+\), keeping all held owners excluded.
At this cap take \(l=0\), otherwise one compulsory \(A\) slot per
remaining witness avoiding \(C_A\), \(l\) in total.
We need \(k=(r_A-l)_+\) forward pairs, automatic at cap.
Below cap \(k\le F+N_+\) by counting credits.
Maximality puts all remaining \(A\)-strong sites of \(C_B\) in \(J^+\),
including \(F+N_+\) outside these witnesses. Force bank hits hard
with fixed counts per slot, at most \(|J^+|-k\le l\) together.
This preserves \(k\) pairs after mixing.

Apply the bands and anchored efforts of \cref{sub:one-head-flow}
to \(g_A/(m_0+d_A)\) outside \(C_A\). At target \(d_A/(m_0+d_A)\)
total effort is at most \(\log(1+d_A/m_0)\) by \eqref{eq:one-head-5}.
This is at most \(\log(1+.060e)\) if \(d_A\le.060\) and
\(\log(e-1)+o(1)\) otherwise by \eqref{eq:scarcity-9}.
Buffer below \(1/2\) and round efforts \(t_j\) up within total
\(\tau=.1511,.542\) respectively (\cref{lem:rooted-margins}).
Group by regime, band, efforts and bounded counts. Allowing for
discarded mass and forced hits, require disjoint hard sets of size
\(\le D\) per slot, surplus \(s_f>0\) and insertion cap \(\Delta\)
with \(lD\Delta\ll s_f,\ l\Delta/s_f^2\ll1\).
Use \eqref{eq:one-head-3}'s probabilities with one direction
avoiding \(C_A,J^+\) and slot pins, zero without slots,
\begin{equation}\label{eq:two-stocks-5}
 \0\le\bz_i\le\one,\qquad \bz_i(C_B)\le L_i,\qquad
 0\le x_{ijg}\le t_j z_{ig}.
\end{equation}

\paragraph{Growing purchases.}
Use \cref{sub:two-heads-saving} on E and F with ordinary tails,
E roots in \(C_A\), \(A\)-strong F roots in \(C_B\).
Separate stages by subtype and phase, buying preliminary raw
density \(\gamma\), regular \(\rho=1-s-\gamma\) and \(B\) supplements
\(3s\) since both deletions are \(B\)-rich (\cref{sub:two-stocks-anchors}).
For late conditional mean \(G\) on tuple \(H\) test
\((1-d)G+d h_H\) with raw root height \(h_H\), zero for typed payments.
Use \(d=0\) for supplements and \(.0062,.105\) respectively for regular tickets.

Buy regular raw tickets by \cref{lem:rooted-ascent,lem:rooted-margins}
with categorical hard roles, binning heights within slack.
Use index three in the first regime (height \(h\ge.367\)
by pivotality for small \(\xi_p\)), two in the second for \(h\ge.52\).
Otherwise the tail \(S\) has \(g_A(S)+g_B(S)\ge d_A+d_B+1-h-J_0-o(1)\)
by subadditivity and \eqref{eq:scarcity-9}. As \(1-.52>1.8J_0\),
some gain beats \(1.8d_T\) with slack. Prefer \(B\), available for
F by poor \(A\) deletion and for any \(B\)-weak pivot since
\(m_0-1.8(J_0-.060)>.000244\). Only a subtype \(E'\) with
\(B\)-strong pivot buys an \(A\) tail. Effort one suffices by
\cref{lem:categorical-greedy} since \(1.8(1-1/e)(1-.105)>1\)
and \(d_T\ge\eta\).

By \cref{lem:local-search} with \eqref{eq:completion-7},
filter passing distinct tuples within slack at unchanged ceilings,
charging even erased soft copies. For each late variant of stage
\(t\) on source count \(Q_{it}\), hard law \(\nu\), role laws \(P_j\)
and soft charge \(\by\) satisfy for fixed constants
\begin{equation}\label{eq:two-stocks-6}
 \nu(H)\le C_0\prod_{j=1}^r P_j(H_j),\qquad
 P_j(g),y_g\le C_1/Q_{it},\qquad r\le r_0 .
\end{equation}
Require \(E'\le|J_-|\). After filtering append a mandatory
independent uniform role on the \(E'\) cheapest reverse sites to
regular \(E'\) tickets, preserving spread since \(Q_{it}\le E'\).
Its site alone represents the pair by matching and exclusions.
The \(A\) test ignores it. Giving it to its held owner converts
the credit to \(B\).

For density-weighted preliminary, regular and supplementary loads
\(\be,\bp,\bj\) require per row, with \(s_0=1-\tau\),
\begin{equation}\label{eq:two-stocks-7}
 e_g+p_g+j_g/s_0\le(1-2c)(1-z_g)+\delta,\qquad
 e_g\le3\gamma/2+\delta\le2\gamma,\qquad 0<\delta\le s^2 .
\end{equation}
Use the parameter order of \cref{sub:two-heads-saving}.
At normalized nonnegative prices $(\bw,\bv)$ minimize
$(\bw+\bv)\cdot\be+\bw\cdot(\bp+\bj/s_0)$ over certified
responses independently of $\bz$. An empty search fails only the
current guess. For the genuine guess the indicator $\bz^*$ of the
low-slot tail union satisfies \eqref{eq:two-stocks-5} and avoids
growing comparison occurrences. Against $\bz^*$ the response meets
the weighted bounds with error $\delta/4$.
Prepaying supplements still gives tail coefficient
\(1-s-\gamma\Delta_0+3Js/s_0+O(s^2)<1-2c\).
Transfers cost in expectation at most \(\rho\) times the price of
any \(E'\) reverse sites. Below cap compare with the \(E'\) pivots,
in the bank by maximality with only preliminary charges.
At cap compare outside all roots. Root coefficients thus stay
within \(1-s+O(s^2)\).

Run \cref{alg:categorical-greedy} on \(\bz\) in \eqref{eq:two-stocks-5}.
Use the reward of any failing slot as in \cref{sub:one-head-flow}.
Otherwise run multiplicative weights~\cite{ahk} on violations of
\eqref{eq:two-stocks-7} before tolerance, shifted up by one,
at fixed \(\bz\) with normalized prices and average regret \(\le\delta/4\).
Either the mixture passes or some weighted violation before
tolerance exceeds \(3\delta/4\). For its combined-load prices
\(\bw\), therefore, \(-(1-2c)\bw\cdot(\bz^*-\bz)>\delta/2\).
Use \(-(1-2c)\bw\) as reward. With accuracy below both gaps
some iterate passes all tests.

\paragraph{Controlling fluctuations.}
With fixed positive probability coloring as in \cref{sub:one-head-flow}
retains a fixed fraction with disjoint pins across slots.
Skip masking estimates without slots or late stages.
Let \(\pi\) sum a late variant's role laws and upper estimates
of expected soft chain weights above the empty base in fixed
order (\cref{sec:sampling}). These dominate weights above every
hard base. By \eqref{eq:two-stocks-6} mass is bounded by a
constant \(C_\pi\) and atoms by \(O(1/Q_{it})\).

For large integer \(S\), under uniform current rows and late
stages with original variant probabilities put
\(\psi_g(u)=\Pr[\pi(g)\ge u]\), \(b_g=\max\{u:\psi_g(u)\ge1/S\}\).
With bars denoting row means compute by sorting
\[
 \Phi=\sum_g\int_0^\infty
 \min\{\psi_g(u),(1-\sum_j\bar x_{jg}^2)/S\}\,du\in[0,C_\pi]
\]
since \(\sum_j\bar x_{jg}\le\tau\) and tails integrate to expected mass.
Scan observed coordinate thresholds repeatedly, keeping any child
of relative mass at least \(S^{-2}\) lowering \(\Phi\) by at least \(S^{-5}\).
At most \(C_\pi S^5\) steps retain a fixed fraction.

At termination every slot \(j\) has \(\Var V\le S^{-2}\)
for \(V=\sum_g v_g x_{ijg}\), \(\|\bv\|_1\le1,\ |v_g|\le b_g\).
Otherwise expanding gives absolute covariance above \(S^{-2}\)
with some coordinate, hence by integration with a threshold indicator.
This equals either child's mass times its absolute mean shift in \(V\).
Both masses exceed \(S^{-2}\) by unit range, and slot mean shifts
\(d_{jg}\) satisfy \(\sum_g b_g d_{jg}^2\ge(\sum_g v_gd_{jg})^2>S^{-4}\).
The integrand is concave in tails and means. Through the parent's
\(b_g\) its quadratic branch is active even at ties. Bounding children
by that branch gives average drop at least
\(\E_{\rm child}\sum_g b_gd_{jg}^2/S>S^{-5}\).

\paragraph{Masking.}
Average as in \cref{sub:two-heads-saving} over \(M_c=\Omega(N)\)
retained rows, assigning mass \(c_t Q_{it}/M_c\) at density \(c_t\).
Draw independent uniform slot nominees \(i_j\), removing them
at expected fractional cost \(\le l/M_c\) per stage.
Count repeats as failure without conditioning.
Independently per site award at most one slot, choosing \(j\)
with probability \(x_{i_j,j,g}\). Before erasures the no-award
indicator \(Z_g\) has conditional mean
\(\sigma_g=1-\sum_jx_{i_j,j,g}\ge s_0\),
with \(\bar\sigma_g=\E\sigma_g\ge1-\tau X\) for \(X=\bar z_g\).

Multiply hard occurrences and soft probabilities of late tickets
by \(T_g\) and \(m_g Z_g/\sigma_g\) respectively, where
\[
 (T_g,m_g)=
 \begin{cases}
 (Z_g/\sigma_g,1)&\pi(g)>b_g\text{ or supplements},\\
 (Z_g/\bar\sigma_g,1-(\tau+d-X)_+(1-\sigma_g)/\tau)&\text{otherwise}.
 \end{cases}
\]
Both factors lie in \([0,1/s_0]\) and equal one on protected
roles by exclusions. For regular tickets
\(\E(1-m_g)\le X(\tau+d-X)_+\le(\tau+d)^2/4<d\)
by \cref{lem:rooted-margins}. In the second case \((1-X)m_g\le\sigma_g\)
by affinity, clear at one and at \(s_0\) since the left side is
at most \(s_0-d+X(\tau+d-X)\le s_0\).

For either \(T_g\) or \(m_g\), linear tests with fixed
coefficients \(0\le u\le C'\pi\) have mean absolute deviation
\(O(\epsilon_*)\), \(\epsilon_*=1/S+1/\sqrt{\min Q_{it}}\).
Site coins contribute variance \(O(\sum_g u(g)^2)=O(1/Q_{it})\).
Averaging them leaves centered factors only in the second case,
bounded fixed multiples of \(\sigma_g-\bar\sigma_g\). There
\(u(g)\le C'b_g\) and \(\sum_g u(g)\le C'C_\pi\), so rescaling
the variance test gives \(O(l/S^2)\) by nominee independence.

Tilt \(\nu\) by \(\prod_j T_{H_j}\). Its mass differs from one
by \(O(\epsilon_*)\) in mean absolute value, each marginal from
\(T_g\nu_j(g)\) by \(O(\epsilon_*P_j(g))\). Telescope, fixing
\(H_j=g\) for the marginal. For difference \(k\) fix the other
indices. Dividing by \(\prod_{a\ne k}P_a(H_a)\) leaves a
deterministic test bounded by \(C_0P_k\), ignoring zeros.
Factor out the other bounded multipliers and sum back using \(\E T_g=1\).
Trim above unit mass and marginal ceilings \(T_g\nu_j(g)\)
successively. Only decreases occur, losing \(O(\epsilon_*)\)
in expectation.

For fixed \(H\), averaging site coins gives product probabilities
\(m_gy_g\). Thinning costs at most \(\sum_g u(g)(1-m_g)\)
with expected chain weights \(u\le\pi\) above \(H\). This bound has mean
\(\le d(G-h_H)\) and mean absolute deviation \(O(\epsilon_*)\).
The masked mean is submodular in surviving sites by coupling,
with insertions \(O(1/Q_{it})\), hence conditional variance
\(O(1/Q_{it})\) by \cref{sub:completion-categorical}~\cite[Chapter~3]{blm}.
Thus expected positive deficit below the test is \(O(\epsilon_*)\).
Discard tuples hitting slot pins and erase pinned soft coordinates
at cost \(O_l(1/Q_{it})\) by spread. Retesting with smaller buffer
loses expected fraction \(O(\epsilon_*)\) by Markov under \(\nu\),
hence under the trimmed law dominated by \(s_0^{-r}\nu\).

\paragraph{Clearing.}
Occurrences with \(\pi(g)>b_g\) cost \(O(1/S)\) per site since
their frequency per stage is \(O(1/S)\) and \(Q_{it}\) cancels
spread. Elsewhere both regular multipliers times \(1-X\) are at most
one. Thus \eqref{eq:two-stocks-7} and trimming bound loads by
\(1-2c+\delta/s_0+O(1/S)<1-c\) on every outcome.
Choose \(S\) large for slack and loss, then the gap endpoint
large for counts and \(N\) large for retained density.

Freeze finite draws and repeat the rounding of
\cref{sub:two-heads-saving} afresh with \eqref{eq:matching-7}.
Bounded corrections preserve spread. Reject preliminary pin hits,
blocking all requests even on failure. Pin hits add \(O_l(\gamma/\min Q_{it})\)
to the preliminary conflict bound \(O_a(\gamma^2)\) per source
witness. Markov bounds masking losses by $O(\lambda)\bar Q_t$ per stage.
Since $\lambda\ll s$, remaining masses still grow. Applying Markov to
the refined shortfall of \cref{lem:ticket-rounding} gives \((c_t-O(\lambda))\bar Q_t\)
or more tickets per stage with arbitrarily high fixed probability.

Erase preliminary requests from slot soft awards, keeping the mask.
Given finite draws this costs at most \(2\gamma\) in expectation
per slot by \cref{sub:completion-categorical}. Given nominees the initial
variance is at most \(\Delta\) and competing pins cost \(\le lD\Delta\).
Chebyshev and Markov bound failure by \(O(l\Delta/s_f^2+l\gamma/s_f)\).
By \eqref{eq:two-stocks-5} expected soft expense in \(C_B\) is
at most \(\tau\bar L\). Thus at \(v=(1+\tau)/2\) finite expense
\(h_*\le v\bar L+lD\) before attachment with probability
\(\ge1-\tau/v\). Keep other risks including repeats below half this.

Trim to \(\lceil c_t\bar Q_t\rceil\) per stage, keeping transfers
only with verified tickets. Of \(U\ge(1+2s-O(\lambda))(\bar E+\bar F)\)
tickets only F roots can use the \(k\) saved sites.
All \(R\le(1-s)\bar F+O(1)\) F roots, including preliminary ones,
earn one \(A\) credit each. All other tickets earn one \(B\) credit each. Now
add \((k-R)_+\) surviving forward transfers.
Then \(P=\max(R,k)\le\bar F+\bar N_++O(1)\).
Slots save only \(B\) heads, so \(X=l+P\ge r_A\) and
\[
 Y-r_B=U-P-h_*-r_B\ge s(\bar E+\bar F)+(1-v)\bar L-O(1)>0
\]
since \(\lambda\ll s\) and \(\cC_0\) is large, even without
growing tickets. This uses \(O(K_*+1)\) agents and stock.

\subsection{Attachment and individual rejections}\label{sub:two-stocks-rejections}
Before reservations take \(0<10s<\min\{a_{\mathrm P},\theta_R\}-a_0\)
(\cref{sub:matching-exceptional}), allowing \(s\) each for estimation
and transfer. Require raw scores and typed averages at least \(a_0+8s\)
including surviving reservations. Thus at least a fraction
\(2s/(1-a_0-6s)\) of each typed matching reaches \(a_0+6s\),
hence \(a_0+5s\) at the physical rate by \eqref{eq:scarcity-3}.
Attach greedily since only \(o(N)\) heads are used or lost.
For opposite \(T,U\), spending \(h_T,j_U\) goods of \(H_T,J_U\) before attachment
leaves \(x_0\) raw recipients, \(x_U\) type \(U\) buyers and
\(|J_U|-j_U\) surviving type \(U\) reservations saving a \(T\)-head
each. Thus the surplus over remaining pairs is exactly
\(x_0+x_U-h_T-j_U-r_U\ge0\). Apply \cref{sec:rainbow} for pairs,
exceptions and packets.

\paragraph{Rejections.}
On accurate histories (\cref{sub:algorithm-parameters}) validity of
\(i\) alone gives \(N\) unit witnesses partitioning \(M\), \(f_i(M)=1\)
for \(N>0\). Rejection requires covering every compatible private
count vector and failing all individual alternatives. Check eligibility,
exclusions and actual rates, relaxing outwards by \cref{sec:sampling}
and checking \eqref{eq:prices-2} after each restriction and grouping.

Witnesses certify the completion LP and menu width at each price
(\cref{alg:prices,sub:prices-prices}). Exhaust profiles and menus.
Cheap-set failure only bounds packing. Disjointness certifies the
guarded lists in \cref{sub:matching-exceptional} and the
\hyperref[sub:one-head-registration]{registration step} of \cref{sec:one-head}
before purchases even for exceptions.

Since \(p(F)\le p_i(F)\), failure of either public test in
\eqref{eq:prices-6} or \eqref{eq:prices-7} permits rejecting any
regular row. Require \eqref{eq:one-head-1} or \eqref{eq:two-heads-1}
with endpoint tests and demotion losses. After promotion repeat
the upper baseline test. Before transfer require admitted rows to
exhibit backups if rich and crossing matchings otherwise.

In \unitcase{} direct purchases leave at least \(k=N-|H|-d\) untouched headless
witnesses. Try all counts in \eqref{eq:one-head-3} or
\eqref{eq:one-head-10} allowing interval exceptions. Low expenditure
uses only headless constraints with \(\bz_i(C)\le B_C\) or \(T_i=B_C\)
respectively. At budget \(\nu N\) failure only bounds supply.
Require \(E_i\le(1-\lambda)(L+T_i)\) in \eqref{eq:scarcity-5}
for linear supply, excluding commitments and \(C_1\) after promotion
for \(H_i^+\). Use the repair lists of \cref{sub:one-head-reserve}, with
\cref{lem:helper-repair} at low expenditure.

For eligible buyers use \eqref{eq:two-heads-6} in
\cref{sub:two-heads-shortage} or \eqref{eq:two-stocks-2},
recomputed below the extra reservation cap and less purchase hits
at cap. Try both orientations and every separating level per vector.
Genuine counts certify large programs, slot and bank incidences with
dyads and applicable endpoint tests, or joint individual constraints
in \eqref{eq:two-stocks-7}.

Transfer failures retain registration or raw service. An uncovered case,
failed guess, graph alternative, covariance cell, joint choice or
random trial never suffices for rejection in \cref{prop:common-state}.

\section{Completing the allocation and proving Theorem~\ref*{thm:main}}\label{sec:algorithm}

We first finish the cases that require disjoint pairs. We then
handle a bounded number of unmatched agents by exchanging singletons.
Finally, we combine the two population ranges in a trial at given
targets and use these trials to prove \cref{thm:main}.

\subsection{A rainbow matching for the remaining agents}\label{sec:rainbow}\label{sub:rainbow-raw}\label{sub:rainbow-release}\label{sub:rainbow-exact}

\begin{lemma}\label{lem:raw-rainbow}
Given $q$ graphs (colors) with matchings of size $q$~\cite{edmonds},
we can deterministically find disjoint edges for at least $(1-\zeta)q$
colors in polynomial time for fixed $\zeta>0$ and large $q$.
\end{lemma}
\begin{proof}
Correia, Pokrovskiy, and Sudakov~\cite[Theorem~3.1]{cps} give
deficiency $20q^{7/8}$ or less. For bounded search suppose $b>\zeta q$
colors are missing. Symmetric difference with each missing matching
gives at least $b$ disjoint augmenting paths, half using at most
$k=\lceil2/\zeta\rceil$ matched edges since there are fewer than $q$.
Independent uniform vertex labels in $\{0,\ldots,2k+1\}$ thus retain
$\Omega_\zeta(q^2)$ paths in expectation with consecutive labels
from zero. Repeatedly delete paths through any matched edge used
by one to $k$ survivors, losing at most $kq$ paths. Follow a survivor,
switching after each matched edge to a fresh color through it.
Over $k$ colors occur there by disjointness and increasing labels
ensure simplicity. Thus enumeration of rainbow augmentations of
length at most $2k+1$ suffices from the empty matching.
\end{proof}

In \cref{prop:pair-graphs-a} fix rational $0<\eta\le\min(1,\alpha_g)$,
otherwise $\eta=1$. At the transfer step in the proof of
\cref{prop:price-completion}, take $t\le Q$
and allow $\delta N=\eta N/4096$ regular failures in \paircase{}.
Fix capacity $d=\lfloor\gamma N\rfloor$ by
\cref{lem:disjoint-packets} at $T=\max(t,T_R)$, loss $s$, mark
rate $s/4$ and failure bound $1/4$. Take $\gamma<\eta/1024$,
$r=\lfloor d/8\rfloor$, $\zeta<\eta\gamma/512$.

After attachments greedily pad exceptional cores to pairs
(\cref{sub:matching-exceptional}), crossing if required, including
rows outside the cut or rectangle. Each of $o(N)$ used heads spoils
at most one option per list. Trim to two heads per remaining color,
balanced across shores.

We match these colors deterministically in polynomial time under
\cref{prop:pair-graphs} or the promoted rectangle. Only $R\le4r$
colors passing transfer may need edges of $K_i$ in place of raw
pairs, and $R=0$ after promotion.

In \paircase{} retain $q=N-o(N)$ designated pairs per color,
crossing if required. Apply \cref{lem:raw-rainbow} to $q$ colors.
Freeze matched transfer failures. Give unmatched failures such
pairs avoiding frozen heads ($\le2\delta N$), freezing them and
displacing at most two passing colors each. Thus at most
$2\zeta q+o(N)<\eta r/16$ colors remain. Release unfrozen pairs to reach
$r$, then pair the free heads, crossing on two shores. On one stock
assign each color one designated endpoint first, possible greedily
since each misses $o(N)$ of $2r$. Repair each rejection in $K_i$
using at most three untouched passing colors holding designated pairs.

On two shores write the assignments $a_i b_i$. After promotion
start instead with arbitrary crossing pairs and test raw acceptance.
If $i$ rejects, give $i,j,k$ respectively $a_jb_k,a_kb_i,a_ib_j$.
Among $\Omega(N^2)$ distinct auxiliary choices (unrestricted after
promotion) each test excludes $o(N^2)$ at $i,b_i,a_i$ respectively
by \cref{prop:pair-graphs-b} or the rectangle's row and column
bounds. Repeat until all pass.

On one stock suppose $uv$ fails for $i$ with $u\in P_i$ and no
repair exists. Of $N-h$ available auxiliaries, $h\le\delta N+4r+o(N)$,
all but $o(N)$ designate $v$. Their pairs contain $N-2h-o(N)$
or more neighbors of $u$ in $K_i$ by degree. Each hit pair must
offer only the same endpoint to $u,v$ in their respective graphs,
else one exchange suffices. Thus at least $N-2h-o(N)$ pairs
$a_jb_j$ have $ua_j\in K_i$, $va_j\in K_j$, $ub_j\notin K_i$.

Fix such $j$. For any other such $k$, $b_jb_k\notin K_k$, else assign
$ua_k,va_j,b_jb_k$ to $i,j,k$. Hence whenever $k$ designates $b_j$,
$a_kb_j\in K_k$. In $K_j$ these $b_k$ form an independent set
avoiding neighbors of $v$. Indeed for $b_kb_l\in K_j$ assign
\begin{equation}\label{eq:rainbow-2}
 i,j,k,l\ \gets\ ua_j,\ b_kb_l,\ a_kb_j,\ va_l ,
\end{equation}
also allowing $b_l=v$ by omitting the last assignment.
This set contains at least $N-2h-o(N)$ designated endpoints of $j$
by \cref{prop:pair-graphs}. Each absorber here avoids it since
$u$ also misses it. The two mates are adjacent, so at least one
underlying designated pair misses the set. Charge that pair only once by disjointness.
Thus each such donor packs at most $2h+o(N)$ absorbers. Including
other donors gives at most $(4h+o(N))N<\eta N^2$, contradicting
\cref{prop:pair-graphs-a}.

Use fresh packet marks outside the pre-purchase physical stocks,
including demotions and both unchanged supports. Pin named exterior
goods and mandatory singletons in $X$. For $k$ sparse payments and
$e$ exceptional cores, $k,e,|X|=o(N)$ gives $k+e+R\le d$,
$|X|\le d/4$, $3k/s\le d/32$. The $R$ changed pairs reach $a_0+5s$
at $t$ by $t_g$ and \eqref{eq:scarcity-3}. Preserve one raw or
empirical rate-$t$ test per sparse payment with its actual head
from $a_0+5s$ to $a_0+4s$, giving true means at least $a_0+3s$.
Exceptional means reach $\theta_R>a_0+10s$. Thus \eqref{eq:matching-8}
completes even changed bases with conditional probability at least
$3/4$ in the accurate process. Verify values and disjointness.

\subsection{Trials and target descent}\label{sub:algorithm-parameters}\label{sub:algorithm-existence}\label{sub:algorithm-descent}

\begin{lemma}\label{lem:donors}
Fix rational $0<a<1-1/e$ and integer $d\ge0$. At $\bt>\0$ let a
maximum singleton matching at $a$ leave $d$ agents unmatched.
For large $n$ depending only on $a,d$, a trial assigns everyone
disjoint bundles at $a$ or rejects $i$ with $t_i>\mu_i$ with
probability at least $1-\eta$, $0<\eta<1$. It may abstain and
takes worst-case value-oracle time polynomial in $n,m,1+\log(1/\eta)$.
\end{lemma}
\begin{proof}
For $d>0$ seek $d$ donors willing to exchange their matched goods
for any of $d$ packets. Otherwise keep the matching.
Take rational $\zeta>0$ with $a+3\zeta<1-1/e$, $J=\lceil2d/\zeta\rceil$,
$\Delta=\zeta^2/(4d)$, $h=J^{-d-\lceil d/\Delta\rceil}/2$, $s=h/(4d)$.
For matched goods $H$ require $(1-a)|H|s\ge2J$, else abstain.

Draw a uniform positive composition $\bA$ of $J-d$ into $d$ parts.
Independently send each free good to packet $j$ with probability
$A_j/J$ or to each unmatched agent's prefix $P_i$ with probability $1/J$.
A valid matched agent retains $d$ disjoint free witnesses. Mark their
chain increments above $\Delta$ as hard, preserving units under
\eqref{eq:completion-7}~\cite{bach}. By \cref{lem:capped-function,lem:heterogeneous-completion}
the pooled tails give capped means $\ge a+\zeta$ at rates $q_j$
summing to at most $-\log(1-a-\zeta)\le1-\zeta$.
Thus $\sum_j(1+\lfloor Jq_j\rfloor)\le J-d$. Drawing dominating
rates and placing all $\le d/\Delta$ hard goods correctly has
probability at least $2h$ since there are at most $J^d$ compositions.
Given this composition and placement, tails remain independent across
goods. By \cref{sub:completion-categorical} and Chebyshev the chance
any packet fails is at most $d\Delta/\zeta^2=1/4$. Thus all pass
with probability at least $h$.

For unmatched $i$ let $I_i$ be the fraction of $H$ failing to
complete $P_i$ to $a$. Under validity singleton gains cover $n(1-f_i(P_i))$ by
disjoint witnesses. Subtracting the gains on $H$ gives
$(1-a)|H|\E I_i\le\E\sum_{g\notin H}f_i(g\mid P_i)\le J-1$
by \cref{sub:bases-uniform}, hence $\E I_i\le s/2$.

Estimate these frequencies to $s/2$ by Hoeffding with
$\lceil2s^{-2}\lceil\log_2(4n/\eta)\rceil\rceil$ fresh draws, allowing $\eta/2$ each for
estimation and simulation (\cref{sub:sampling-prices}).
Reject a matched agent accepting all packets with frequency below
$h/2$ or unmatched $i$ with average $I_i>s$. Otherwise on average
at least $|H|(h/2-ds)\ge d$ donors accept every packet and hold
goods completing every prefix. Give $d$ such donors distinct packets
in one draw and their goods to distinct prefixes.
\end{proof}

\begin{lemma}\label{lem:rates}
Along price states with $N_j\to\infty$, vanishing errors and boundedly
many supports, some subsequence admits integers $Q_j\to\infty$
with $Q_j/N_j\to0$ and errors still vanishing after multiplication by
finitely many prescribed powers of $Q_j$. For any $s,\gamma>0$ some fixed integer
$t$ eventually gives $\beta_i(Q_j)-\beta_i(t)\le s$ outside $\gamma N_j$
rows per support.
\end{lemma}
\begin{proof}
Sum $N_j^{-1}\sum_i\beta_i(q)$ over supports, using zero on unused rows.
By diagonal extraction these sums converge for each integer $q$
to a bounded nondecreasing $B(q)$. Choose $Q_j$ growing slowly enough
for the stated limits and error $o(1)$ from $B(Q_j)$. Take
$B(t)>\sup B-s\gamma/2$ and apply Markov to the nonnegative differences.
\end{proof}

By \eqref{eq:scarcity-3} one test covers all bases. Choose $\gamma$
before $t$, losing at most $\gamma/c$ at density $c$. Reapply after promotion.

For \cref{prop:price-completion} index the rational choices meeting the following guards. At each
level of \cref{sub:two-stocks-anchors} fix bounded data and margins
before bounding vanishing errors by $1/r$, including reciprocals
of growing counts, relative witness losses and $\xi+Q(\delta_*+1/N)$
at actual rates ($1/(Q\xi)\le\xi=1/\lfloor\sqrt Q\rfloor$,
$\delta_u/\xi\le\delta_*$). Failure for every $r$ would contradict eventual validity.
Cover all private count vectors in \cref{sub:two-stocks-rejections}, ensuring
sound rejection on accurate histories regardless of other targets.

The auxiliary process replaces inaccurate estimates including whole tables
and uses fresh conditional draws (\cref{lem:nonroot-saving,lem:ticket-rounding}).
Try all compatible integer rates through $N$, restoring the state after
failure. Fix each phase's precision independently of continuations,
giving it and each next rate $1/(N+1)$ of incoming risk. Fixed depth,
physical rates, arities and insertion tolerance (\cref{sub:one-head-flow})
give polynomial time per procedure.

\begin{lemma}\label{lem:trial}\label{prop:existence}
For fixed $\eps$, some finite catalogue, cutoffs $n_0,N_*$ and rational
$0<\pi\le1/4$ give the following for $n\ge n_0$. Valid targets admit
disjoint bundles at $a_0$. At every $\bt>\0$, $0<\zeta<1$, after any history,
\cref{alg:trial} makes correct progress with probability $\ge\pi$
and falsely rejects with probability $\le\zeta$ in worst-case time
polynomial in $n,m,1+\log(1/\zeta)$.
\end{lemma}

\begin{algorithm}[H]
\caption{Trial at submitted targets}\label{alg:trial}
\begin{algorithmic}[1]
\Require Capped oracles at $\bt>\0$, catalogue of \cref{lem:trial} including scores, risk $0<\zeta<1$.
\Ensure Verified disjoint allocation at $a_0$, rejection with risk $\zeta$, or abstention.
\State Set $\eta=\min\{\zeta,\pi/2\}$. Abstain on sampler exhaustion. Verify all allocations.
\State Find a maximum singleton matching at $a_s$. If $N<N_*$ remain, return
\cref{lem:donors} on the original market at $a_s,\eta$.
\State Set matched singletons aside and restore them in any returned allocation. Give pricing, the shared table and each of $J$ procedures risk $\eta/(J+2)$.
\State Run \cref{alg:prices} at $\alpha,\theta$ on the residual market. Unless it gives prices return its outcome.
\State From these prices and one shared table try each procedure afresh.
Return the first verified allocation or rejection, else abstain.
\end{algorithmic}
\end{algorithm}

\begin{proof}
Use \cref{prop:price-completion,prop:common-price} at $\theta=\delta_*$,
$\alpha=\delta_*^2/1000$ for small rational $\delta_*\le\delta_0$
below $1/12$. Take $N_*$ above all residual cutoffs including \cref{prop:spare-capacity} and $n_0$ covering
\cref{lem:donors} for all $N<N_*$.

Otherwise valid unmatched rows retain $N$ witnesses (\cref{sub:bases-loads}).
For existence use \cref{prop:spare-capacity} if $\rho_{b_p}\le1-\theta\alpha/4$,
else \cref{lem:dual-prices}. At arbitrary targets \cref{prop:common-price}
gives auxiliary progress or prices with probability $\ge p>0$.
Both price exits satisfy \eqref{eq:configuration-2} outside at most $\theta N$
exceptions and $f_i(M)=1$ throughout by validity or the initial test.
Keep all rows and one table \eqref{eq:sampling-1} meeting all $J$
inverse-polynomial tolerances and $\delta_u\le\delta_* /(N+1)$. Thus \cref{prop:price-completion}
gives conditional progress probability $\ge c>0$, serving everyone at valid targets.
Take $2\pi\le cp$. Coupling until first error, exhaustion or discrepancy
costs $\le\eta$ by \cref{sec:sampling}, leaving $2\pi-\eta\ge\pi$.
Enforce polynomial limits on all histories.
\end{proof}

\paragraph{Lowering the targets.}
Following Barman and Krishnamurthy~\cite{bk} we decrease
only rejected targets~\cite[Algorithm~4]{bk-full}.
Set $\rho=1-\ell$ with $\ell$ as defined before \eqref{eq:preliminaries-1}.
A decrease from $t_i>\mu_i$ leaves $t_i>\rho\mu_i$.
If $m<n$, all normalized shares vanish. Otherwise let $s_i$ be
agent $i$'s $n$th largest singleton value. Placing the top $n$ goods
in distinct parts gives $\mu_i\ge s_i$. Some part of any partition
avoids the top $n-1$, so subadditivity gives $\mu_i\le ms_i$.
Choose $R,K$ successively as the least nonnegative integers with
\begin{equation}\label{eq:algorithm-1}
 s_i\le\mu_i\le ms_i,\qquad m\rho^R\le1,\quad U=nR+1,\quad
 (1-\pi/2)^K\le\delta/2^{U+1}.
\end{equation}

\begin{algorithm}[!htb]
\caption{Coordinatewise target descent}\label{alg:target-descent}
\begin{algorithmic}[1]
\Require Normalized oracles $v_i$, $\rho,\delta\in(0,1)$ and \cref{alg:trial} with progress bound $\pi$.
\Ensure Disjoint bundles with $v_i(X_i)\ge a_0\rho\mu_i$ simultaneously with probability at least $1-\delta$.
\State If $m<n$ return empty bundles. Compute the $n$th largest singleton values $s_i$ and return
empty bundles if all vanish.
\State Copy a positive-scale row and its scale for each zero scale with distinct owners.
Set $t_i=ms_i$ and compute $U,K$ by \eqref{eq:algorithm-1}.
\For{at most $K$ fresh trials, stopping after $U$ rejections}
\State Run \cref{alg:trial} at $\bt$ with risk $\delta/(4K)$.
Return any allocation to original owners. On rejection of $i$ set $t_i\gets\rho t_i$.
\EndFor
\State Return empty bundles.
\end{algorithmic}
\end{algorithm}

\begin{proofof}{\cref{thm:main}}
In \cref{alg:target-descent} zero shares impose no constraint and copying preserves $n$.
Absent false rejection, each decrease starts above $\mu_i$, preserving
$t_i>\rho\mu_i$. After $R$ decreases $t_i\le s_i\le\mu_i$ rules out another.

Even on errors, the weight $2^{U-1-r}$ after $r<U$ rejections
(zero upon allocation or rejection $U$) never increases and at least
halves with conditional probability $\ge\pi$. Exhaustion leaves at
least one. Adding the union bound on false rejection to the final mean
gives risk at most
$\delta/4+2^{U-1}(1-\pi/2)^K\le\delta/2$.
Successive multiplication gives $U=O_\rho(n\log(m+2))$ and
$K=O_\pi(U+\log(1/\delta))$.

Decrease $\eps$ to a rational if needed. Subtract baselines and take
$\rho=1-\ell$, so $a_0\rho\ge1-1/e-21\ell>1-1/e-\eps$
by \eqref{eq:preliminaries-1} and the choice of $\ell$. Restoring baselines preserves
the guarantee. Even timeout preserves disjointness.
\end{proofof}

\Cref{prop:uniform} removes the catalogue input for rational $\eps$.

\section{A matching value-query lower bound}\label{sec:query-bound}

With identical valuations the max-min optimum equals the common MMS,
so an exact MMS allocation always exists. Ben Uziahu and Feige~\cite[Appendix~A]{buf}
and Boehmer~\cite[Corollary~2.1]{boehmer} use the welfare reduction of
Khot, Lipton, Markakis, and Mehta~\cite{klmm} to explain the computational
hardness of approximating the MMS value and the max-min optimum, respectively.

We adapt the welfare lower bound of Mirrokni, Schapira,
and Vondr\'ak~\cite[Theorem~2.1]{msv}. Each part of the hidden
partition has high value. In the symmetric instance, it suffices to
bound the value of a smallest bundle in any allocation.

\begin{proofof}{\cref{thm:query}}
Write $c_k=1-(1-1/k)^k$ and choose $0<\gamma<\eta/3$.
Since $c_k+\eta\le1$, we have $(c_k+\eta)(1-2\gamma)>c_k+\gamma$.
As in Vondr\'ak's symmetry gap construction~\cite{symgap}, consider
the monotone submodular function $f(A)=\one_{\{A\ne\varnothing\}}$
on $[k]$. It is invariant under all permutations. Write
\[
 F(\bx)=1-\prod_{j=1}^k(1-x_j),
 \qquad
 \overline{\bx}=\frac{1}{k}\biggl(\sum_{j=1}^k x_j\biggr)\one.
\]
Here $F$ is the multilinear extension and $\overline{\bx}$ is the
symmetrization of $\bx$. For each unit vector $\be_j$, $F(\be_j)=1$ while
$F(\overline{\be_j})=F(\one/k)=c_k$.

Index the $m=kt$ goods by $[t]\times[k]$ and choose independent uniform
permutations $\pi_r$ of $[k]$, one per row. For each set $S$, the
fraction of hidden column $j$ in $S$ and the symmetrized vector satisfy
\[
 x_j(S)=\frac{1}{t}\bigl|\{r\in[t]:(r,\pi_r(j))\in S\}\bigr|,
 \qquad
 \overline{\bx(S)}=\frac{|S|}{kt}\one.
\]
Apply Vondr\'ak's lemmas~\cite[Lemmas~3.1--3.3]{symgapfull} with
tolerance $\gamma$, the full permutation group, and the strongly
symmetric family $2^{[k]}$ of all subsets. They give a nonnegative
function $\widehat F$ with $|\widehat F-F|\le\gamma$ pointwise such
that both oracles
\[
 S\longmapsto\widehat F(\bx(S))
 \qquad\text{and}\qquad
 S\longmapsto\widehat F(\overline{\bx(S)})
\]
are monotone submodular. Smoothing makes their answers agree exactly whenever
$\bx(S)$ is sufficiently close to its symmetrization.
Distinguishing the two oracles with constant advantage requires
$\exp(\Omega_{k,\gamma}(t))$ value queries, even with unlimited
computation between queries.

Query the empty set once and subtract its common value
$\widehat F(\mathbf{0})\in[0,\gamma]$ from every answer.
Give all agents this same normalized valuation. In the first case,
the columns $C_j=\{(r,\pi_r(j)):r\in[t]\}$ partition the goods and
$\bx(C_j)=\be_j$. Each is worth at least $F(\be_j)-2\gamma=1-2\gamma$,
so the common MMS is at least $1-2\gamma$. In the second case, every
allocation contains a bundle $S$ with $|S|\le t$. Its value is at most
\[
 \widehat F(\overline{\bx(S)})\le F(\overline{\bx(S)})+\gamma
 \le F(\one/k)+\gamma=c_k+\gamma.
\]

Run the allocation algorithm. If it fails to return $k$ pairwise
disjoint subsets of the goods, declare the second case. Otherwise
query the normalized values of the $k$ bundles and declare the first
case exactly when their minimum exceeds $c_k+\gamma$. The test is
always correct in the second case. In the first case, with probability
at least $2/3$ the algorithm returns a disjoint allocation of minimum
value at least $(c_k+\eta)(1-2\gamma)>c_k+\gamma$.
The test uses at most $k+1$ additional queries. Since $k$ is fixed and
$m=kt$, the algorithm requires $\exp(\Omega_{k,\eta}(m))$ queries
in the worst case for infinitely many $m$.
\end{proofof}

Since $c_k\downarrow1-1/e$, for each fixed $\rho\in(1-1/e,1]$
and all sufficiently large fixed $k$, \cref{thm:query} applies with
$\eta=\rho-c_k$. It remains open whether \cref{thm:main} extends to every $n$
or even whether a $(1-1/e-\eps)$-MMS allocation always exists. Without
query restrictions, it is also open whether a $\rho$-MMS allocation exists
for some fixed $\rho>1-1/e$ and all sufficiently large populations.

\paragraph{Acknowledgment of AI assistance.}
We began studying maximin share allocations for submodular valuations
in August 2026. With the help of ChatGPT-5.6 and ChatGPT-6, we obtained
an approximation factor just below $\tfrac{2}{3}(1-1/e)$. For about
six weeks, we tried several ideas of our own, but none improved the
bound. After the release of ChatGPT-6.2, we readily obtained a
$(1/2-\eps)$-MMS guarantee for all sufficiently large $n$. Several
days passed without further improvement.

The algorithm achieving this bound builds on the forest rounding
technique of Chekuri, Kulkarni, Mehta and Vondr\'ak~\cite{ckmv}.
In studying the proof, we noticed parallels with our work on
unweighted Nash social welfare~\cite{forest}, both in the structure
of the algorithm and in the rounding argument. We gave ChatGPT-6.2
the full version of that paper and asked it to draw on the design
of the algorithm and the refinements of forest rounding in Section~7.
After several hours, ChatGPT-6.2 produced a proof of a $5/9$ approximation.
On December~1, 2026, after about 40 hours of work, ChatGPT-6.2 proved the
$(1-1/e-\eps)$-MMS guarantee.

That proof relied on many computer-assisted arguments. We then
spent about a month working through the entire proof and simplifying
it. The proof of the $(1-1/e-\eps)$-MMS guarantee presented here
is entirely analytic and requires no computer program.
% We also used the Gemini to asistant the writing.

\par
\phantomsection
\addcontentsline{toc}{section}{References}
\bibliographystyle{alpha}
\bibliography{main}

@article{bk,
  author = {Siddharth Barman and Sanath Kumar Krishnamurthy},
  title = {Approximation Algorithms for Maximin Fair Division},
  journal = {ACM Transactions on Economics and Computation},
  volume = {8}, number = {1}, pages = {5:1--5:28}, year = {2020},
  doi = {10.1145/3381525},
  note = {A preliminary version appeared in the Proceedings of the 18th ACM Conference on Economics and Computation ({EC} 2017), pages 647--664}
}

@misc{bk-full,
  author = {Siddharth Barman and Sanath Kumar Krishnamurthy},
  title = {Approximation Algorithms for Maximin Fair Division},
  year = {2020},
  howpublished = {Full version, arXiv:1703.01851v3},
  url = {https://arxiv.org/abs/1703.01851v3}
}

@article{calinescu,
  author = {Gruia C{\u{a}}linescu and Chandra Chekuri and Martin P{\'a}l and Jan Vondr{\'a}k},
  title = {Maximizing a Monotone Submodular Function Subject to a Matroid Constraint},
  journal = {SIAM Journal on Computing}, volume = {40}, number = {6},
  pages = {1740--1766}, year = {2011}, doi = {10.1137/080733991},
  note = {Combines extended abstracts in the 12th International Conference on Integer Programming and Combinatorial Optimization ({IPCO} 2007) and the 40th Annual ACM Symposium on Theory of Computing ({STOC} 2008)}
}

@misc{vondrak,
  author = {Jan Vondr{\'a}k}, title = {A Note on Concentration of Submodular Functions},
  year = {2010}, howpublished = {arXiv:1005.2791},
  url = {https://arxiv.org/abs/1005.2791}
}

@article{iff,
  author = {Satoru Iwata and Lisa Fleischer and Satoru Fujishige},
  title = {A Combinatorial Strongly Polynomial Algorithm for Minimizing Submodular Functions},
  journal = {Journal of the ACM}, volume = {48}, number = {4},
  pages = {761--777}, year = {2001}, doi = {10.1145/502090.502096},
  note = {A preliminary version appeared in the Proceedings of the 32nd Annual ACM Symposium on Theory of Computing ({STOC} 2000)}
}

@article{schrijver,
  author = {Alexander Schrijver},
  title = {A Combinatorial Algorithm Minimizing Submodular Functions in Strongly Polynomial Time},
  journal = {Journal of Combinatorial Theory, Series B},
  volume = {80}, number = {2}, pages = {346--355}, year = {2000},
  doi = {10.1006/jctb.2000.1989}
}

@article{ahk,
  author = {Sanjeev Arora and Elad Hazan and Satyen Kale},
  title = {The Multiplicative Weights Update Method: A Meta-Algorithm and Applications},
  journal = {Theory of Computing}, volume = {8}, number = {6},
  pages = {121--164}, year = {2012}, doi = {10.4086/toc.2012.v008a006},
  url = {https://theoryofcomputing.org/articles/v008a006/}
}

@article{dr,
  author = {Devdatt Dubhashi and Desh Ranjan},
  title = {Balls and Bins: A Study in Negative Dependence},
  journal = {Random Structures \& Algorithms}, volume = {13}, number = {2},
  pages = {99--124}, year = {1998},
  url = {https://www.brics.dk/RS/96/25/BRICS-RS-96-25.pdf},
  note = {Full proof in the authors' {BRICS} report {RS}-96-25}
}

@article{egj,
  author = {Stefan Ehard and Stefan Glock and Felix Joos},
  title = {Pseudorandom Hypergraph Matchings},
  journal = {Combinatorics, Probability and Computing}, volume = {29}, number = {6},
  pages = {868--885}, year = {2020}, doi = {10.1017/S0963548320000280}
}

@article{cps,
  author = {David Munh Correia and Alexey Pokrovskiy and Benny Sudakov},
  title = {Short Proofs of Rainbow Matchings Results},
  journal = {International Mathematics Research Notices}, volume = {2023}, year = {2023},
  number = {14}, pages = {12441--12476}, doi = {10.1093/imrn/rnac180},
  url = {https://people.math.ethz.ch/~sudakovb/rainbow-matchings-short-proofs.pdf}
}

@unpublished{forest,
  author = {Yuda Feng and Yang S. Hu and Shi Li and Ruilong Zhang},
  title = {Correlated Forest Rounding for Unweighted {Nash} Social Welfare},
  year = {2026},
  note = {Submission of STOC'27}
}

@article{budish,
  author = {Eric Budish},
  title = {The Combinatorial Assignment Problem: Approximate Competitive Equilibrium from Equal Incomes},
  journal = {Journal of Political Economy},
  volume = {119}, number = {6}, pages = {1061--1103}, year = {2011},
  doi = {10.1086/664613}
}

@article{ghs,
  author = {Mohammad Ghodsi and MohammadTaghi HajiAghayi and Masoud Seddighin and Saeed Seddighin and Hadi Yami},
  title = {Fair Allocation of Indivisible Goods: Beyond Additive Valuations},
  journal = {Artificial Intelligence}, volume = {303}, pages = {103633}, year = {2022},
  doi = {10.1016/j.artint.2021.103633},
  note = {A preliminary version appeared as \emph{Fair Allocation of Indivisible Goods: Improvements and Generalizations} in the Proceedings of the 19th ACM Conference on Economics and Computation ({EC} 2018), pages 539--556}
}

@misc{buf,
  author = {Ben Uziahu, Gilad and Feige, Uriel},
  title = {On Fair Allocation of Indivisible Goods to Submodular Agents},
  year = {2023}, howpublished = {arXiv:2303.12444v1},
  url = {https://arxiv.org/abs/2303.12444v1}
}

@inproceedings{ckmv,
  author = {Chandra Chekuri and Pooja Kulkarni and Ruta Mehta and Jan Vondr{\'a}k},
  title = {Cycle Cancellation for Submodular Fractional Allocations and Applications},
  booktitle = {Approximation, Randomization, and Combinatorial Optimization. Algorithms and Techniques ({APPROX/RANDOM} 2026)},
  series = {Leibniz International Proceedings in Informatics ({LIPIcs})},
  volume = {392}, pages = {21:1--21:20}, year = {2026},
  publisher = {Schloss Dagstuhl -- Leibniz-Zentrum f{\"u}r Informatik},
  doi = {10.4230/LIPIcs.APPROX/RANDOM.2026.21}
}

@article{bach,
  author = {Francis Bach},
  title = {Learning with Submodular Functions: A Convex Optimization Perspective},
  journal = {Foundations and Trends in Machine Learning},
  volume = {6}, number = {2--3}, pages = {145--373}, year = {2013},
  doi = {10.1561/2200000039}
}

@article{symgap,
  author = {Jan Vondr{\'a}k},
  title = {Symmetry and Approximability of Submodular Maximization Problems},
  journal = {SIAM Journal on Computing},
  volume = {42}, number = {1}, pages = {265--304}, year = {2013},
  doi = {10.1137/110832318},
  note = {An extended abstract appeared in the Proceedings of the 50th Annual IEEE Symposium on Foundations of Computer Science ({FOCS} 2009), pages 651--670}
}

@misc{symgapfull,
  author = {Jan Vondr{\'a}k},
  title = {Symmetry and Approximability of Submodular Maximization Problems},
  year = {2013}, howpublished = {Full version, arXiv:1110.4860v2},
  url = {https://arxiv.org/abs/1110.4860v2}
}

@article{klmm,
  author = {Subhash Khot and Richard J. Lipton and Evangelos Markakis and Aranyak Mehta},
  title = {Inapproximability Results for Combinatorial Auctions with Submodular Utility Functions},
  journal = {Algorithmica},
  volume = {52}, number = {1}, pages = {3--18}, year = {2008},
  doi = {10.1007/s00453-007-9105-7},
  note = {A preliminary version appeared in the Proceedings of the First International Workshop on Internet and Network Economics ({WINE} 2005), pages 92--101}
}

@inproceedings{msv,
  author = {Vahab Mirrokni and Michael Schapira and Jan Vondr{\'a}k},
  title = {Tight Information-Theoretic Lower Bounds for Welfare Maximization in Combinatorial Auctions},
  booktitle = {Proceedings of the 9th ACM Conference on Electronic Commerce ({EC} 2008)},
  pages = {70--77}, year = {2008}, doi = {10.1145/1386790.1386805},
  url = {https://theory.stanford.edu/~jvondrak/data/alloc-bounds.pdf}
}

@inproceedings{boehmer,
  author = {Kimon Boehmer},
  title = {Submodular Max-Min Allocation Under Identical Valuations},
  booktitle = {20th Scandinavian Symposium on Algorithm Theory ({SWAT} 2026)},
  series = {Leibniz International Proceedings in Informatics ({LIPIcs})},
  volume = {370}, pages = {8:1--8:17}, year = {2026},
  publisher = {Schloss Dagstuhl -- Leibniz-Zentrum f{\"u}r Informatik},
  doi = {10.4230/LIPIcs.SWAT.2026.8}
}

@inproceedings{bs,
  author = {Nikhil Bansal and Maxim Sviridenko},
  title = {The {Santa Claus} Problem},
  booktitle = {Proceedings of the 38th Annual ACM Symposium on Theory of Computing ({STOC} 2006)},
  pages = {31--40}, year = {2006}, doi = {10.1145/1132516.1132522}
}

@article{bef,
  author = {Moshe Babaioff and Tomer Ezra and Uriel Feige},
  title = {Fair-Share Allocations for Agents with Arbitrary Entitlements},
  journal = {Mathematics of Operations Research}, year = {2024},
  volume = {49}, number = {4}, pages = {2180--2211}, doi = {10.1287/moor.2021.0199},
  note = {A preliminary version appeared in the Proceedings of the 22nd ACM Conference on Economics and Computation ({EC} 2021)}
}

@misc{bef-full,
  author = {Moshe Babaioff and Tomer Ezra and Uriel Feige},
  title = {Fair-Share Allocations for Agents with Arbitrary Entitlements},
  year = {2021}, howpublished = {Full version, arXiv:2103.04304v4},
  url = {https://arxiv.org/abs/2103.04304v4}
}

@article{edmonds,
  author = {Jack Edmonds}, title = {Paths, Trees, and Flowers},
  journal = {Canadian Journal of Mathematics}, volume = {17}, pages = {449--467},
  year = {1965}, doi = {10.4153/CJM-1965-045-4}
}

@inproceedings{zinkevich,
  author={Martin Zinkevich},
  title={Online Convex Programming and Generalized Infinitesimal Gradient Ascent},
  booktitle={Proceedings of the 20th International Conference on Machine Learning ({ICML} 2003)},
  year={2003}, pages={928--935}, url={https://www.martin.zinkevich.org/publications/ICML03.pdf}
}

@book{blm,
  author={St\'ephane Boucheron and G\'abor Lugosi and Pascal Massart},
  title={Concentration Inequalities: A Nonasymptotic Theory of Independence},
  publisher={Oxford University Press}, year={2013}, doi={10.1093/acprof:oso/9780199535255.001.0001}
}

@article{frankwolfe,
  author={Marguerite Frank and Philip Wolfe},title={An Algorithm for Quadratic Programming},
  journal={Naval Research Logistics Quarterly},volume={3},number={1--2},pages={95--110},
  year={1956},doi={10.1002/nav.3800030109}
}

@inproceedings{von08,
  author={Jan Vondr{\'a}k},title={Optimal Approximation for the Submodular Welfare Problem in the Value Oracle Model},
  booktitle={Proceedings of the 40th Annual ACM Symposium on Theory of Computing ({STOC} 2008)},
  pages={67--74},year={2008},doi={10.1145/1374376.1374389}
}

@inproceedings{fns,
  author={Moran Feldman and Joseph Naor and Roy Schwartz},
  title={A Unified Continuous Greedy Algorithm for Submodular Maximization},
  booktitle={Proceedings of the 52nd Annual IEEE Symposium on Foundations of Computer Science ({FOCS} 2011)},
  pages={570--579},year={2011},doi={10.1109/FOCS.2011.46}
}

@misc{lin-mms,
  author = {Zehan Lin and Shengxin Liu and Biaoshuai Tao and Xiaowei Wu and Yuhao Zhang},
  title = {$(1-\varepsilon)$-{MMS} Allocations},
  howpublished = {arXiv:2611.33052v2}, year = {2026},
  url = {https://arxiv.org/abs/2611.33052v2}
}

@misc{fg-mms,
  author = {Uriel Feige and Vadim Grinberg},
  title = {Approximate {MMS} Allocations for Large Number of Agents},
  howpublished = {arXiv:2611.33051v1}, year = {2026},
  url = {https://arxiv.org/abs/2611.33051v1}
}

@article{kpw,
  author = {David Kurokawa and Ariel D. Procaccia and Junxing Wang},
  title = {Fair Enough: Guaranteeing Approximate Maximin Shares},
  journal = {Journal of the ACM},
  volume = {65}, number = {2}, pages = {8:1--8:27}, year = {2018},
  doi = {10.1145/3140756},
  note = {Preliminary versions appeared in the proceedings of {EC} 2014 and {AAAI} 2016}
}

@misc{hz-mms,
  author = {Xin Huang and Shengwei Zhou},
  title = {A Strongly Polynomial-Time {$7/9$}-Approximation Algorithm for Maximin Share Allocations},
  howpublished = {arXiv:2511.13056v3}, year = {2026},
  url = {https://arxiv.org/abs/2511.13056v3}
}

@inproceedings{bv-rank,
  author = {Siddharth Barman and Paritosh Verma},
  title = {Existence and Computation of Maximin Fair Allocations Under Matroid-Rank Valuations},
  booktitle = {Proceedings of the 20th International Conference on Autonomous Agents and Multiagent Systems ({AAMAS} 2021)},
  pages = {169--177}, publisher = {IFAAMAS}, year = {2021},
  url = {https://www.ifaamas.org/Proceedings/aamas2021/pdfs/p169.pdf}
}

@misc{ls-xos,
  author = {Bo Li and Ankang Sun},
  title = {Toward Constant-Factor Maximin Share Guarantees for Subadditive Valuations},
  howpublished = {arXiv:2611.05073v1}, year = {2026},
  url = {https://arxiv.org/abs/2611.05073v1}
}

@misc{ff-subadditive,
  author = {Uriel Feige and Assaf Fine},
  title = {Constant-{MMS} Allocations with Subadditive Valuations},
  howpublished = {arXiv:2612.31277v1}, year = {2026},
  url = {https://arxiv.org/abs/2612.31277v1}
}

@misc{nps-subadditive,
  author = {Rian Neogi and Kanstantsin Pashkovich and Chaitanya Swamy},
  title = {Constant-Factor Maximin Share Allocations over Subadditive Valuations},
  howpublished = {arXiv:2612.35816v2}, year = {2026},
  url = {https://arxiv.org/abs/2612.35816v2}
}

@inproceedings{ccms,
  author = {George Christodoulou and Vasilis Christoforidis and Symeon Mastrakoulis and Alkmini Sgouritsa},
  title = {Maximin Share Guarantees for Few Agents with Subadditive Valuations},
  booktitle = {Proceedings of the 34th International Joint Conference on Artificial Intelligence ({IJCAI} 2025)},
  pages = {3788--3795}, year = {2025},
  doi = {10.24963/ijcai.2025/421}
}

@misc{ccms-full,
  author = {George Christodoulou and Vasilis Christoforidis and Symeon Mastrakoulis and Alkmini Sgouritsa},
  title = {Maximin Share Guarantees for Few Agents with Subadditive Valuations},
  year = {2026}, howpublished = {Revised full version, arXiv:2502.05141v2},
  url = {https://arxiv.org/abs/2502.05141v2}
}

@article{cc-leveled,
  author = {George Christodoulou and Vasilis Christoforidis},
  title = {Fair and Truthful Allocations Under Leveled Valuations},
  journal = {Information Processing Letters}, volume = {190},
  pages = {106577}, year = {2025}, doi = {10.1016/j.ipl.2025.106577},
  note = {Full version available as arXiv:2407.05891v2}
}

@inproceedings{ckkm,
  author = {Chandra Chekuri and Pooja Kulkarni and Rucha Kulkarni and Ruta Mehta},
  title = {{$1/2$}-Approximate {MMS} Allocation for Separable Piecewise Linear Concave Valuations},
  booktitle = {Proceedings of the 38th {AAAI} Conference on Artificial Intelligence ({AAAI} 2024)},
  pages = {9590--9597}, year = {2024},
  doi = {10.1609/aaai.v38i9.28815}
}

@inproceedings{lz-bivalued,
  author = {Zehan Lin and Shengwei Zhou},
  title = {Fairness Guarantees for Bivalued Submodular Valuations: {Nash} Welfare and Maximin Shares},
  booktitle = {Proceedings of the 41st {AAAI} Conference on Artificial Intelligence ({AAAI} 2027)},
  year = {2027}, note = {To appear. Full version available as arXiv:2612.22455v1}
}

@misc{ff-efl,
  author = {Uriel Feige and Assaf Fine},
  title = {Simultaneous {EF1} and Approximate {MMS} Allocations for Submodular Valuations},
  howpublished = {arXiv:2606.06451v1}, year = {2026},
  url = {https://arxiv.org/abs/2606.06451v1}
}

\clearpage

\appendix
\crefalias{section}{appendix}
\crefalias{subsection}{appendix}
\section{Bounds for helper replacement and rooted scores}\label{sec:bounds}

We calibrate fees for \cref{sub:one-head-flow}, then use the first
failed cut to choose one integer split valid on all subsequent cuts.

\subsection{Fees and effort}\label{sub:bounds-fees}

Take $R=.5414$, $B=.885$, $\sigma=.955$, $\beta=.385$,
$a=a_*=(1-R)/R$, $c=c_*=1-\beta/R$,
$b(\ell)=.3845+(.16-\ell)_+/4$, $b_0=.4245$, $b_1=.3845$,
$p=.2173$ and $E=1.718282$.
For $w=M_i/(1-a_{\mathrm U})$ take the first applicable row
in each half independently. Their intervals intersect in a cell
$j$ with endpoints $w^-,w^+$. Put $r=r_j=\min(r_N,r_F)$.
\begin{equation}\label{eq:bounds-1}
\begin{array}{c|ccc|c|cc}
 \multicolumn{4}{c|}{\text{Native}}&\multicolumn{3}{c}{\text{Foreign}}\\
 w\le&r_N&\gamma=\gamma_j^N&U&w\le&r_F&q_F\\ \hline
 .120&.5414&1/4&-&.044&.5414&9\\
 .174&.4700&1/3&-&.050&.5161&8\\
 .316&.4346&1/2&-&.058&.5125&7\\
 .328&.3382&.642&-&.068&.5079&6\\
 .370&.3297&.658&-&.083&.5016&5\\
 .450&.2990&.687&-&.107&.4925&4\\
 .500&.2378&.703&-&.148&.4782&3\\
 .570&.1975&.800&4&.240&.4525&2\\
 .620&.1384&5/6&5&.632&.3922&1\\
 .718283&.0938&.9001&7&.718283&.0840&0
\end{array}
\end{equation}
Set $\gamma^F=1/q_F$ for $q_F>0$ and $2$ otherwise, and
$G=\max\{\gamma^F,[\sigma+(1-\sigma)/\gamma^F]^{-1}\}$.
For native rows four to ten set the singleton threshold
$P_{\rm pin}=1/2$ through width $.5$ and $U/(U+1)$ thereafter.

\begin{lemma}\label{lem:fee-bounds}
These fees suffice in \cref{sub:one-head-flow}, with
$s_i\le s_j=1-1/(E-w^-)<1-e^{-r}$ and
\begin{equation}\label{eq:bounds-2}
\begin{gathered}
 r\le R,\quad \gamma\le.9001,\quad r+\gamma<.998,\quad r\gamma\le p,
 \quad r\max\{a,G/B,\gamma/b_0\}<.6,\\
 \max(r,\beta)\max\{\gamma/b_1,G/B\}<1-r.
\end{gathered}
\end{equation}
\end{lemma}
\begin{proof}
By \eqref{eq:one-head-2},
$s_i=1-1/(1/(1-a_{\mathrm U})-1-w)$.
For each half-row with endpoints $l,u$ (start at zero), its effort $x$
satisfies $T_8(x)>E-l$ where $T_k(z)=\sum_{i=0}^k z^i/i!$.
At $u$, \eqref{eq:one-head-4} holds with $1-1/e$ reduced to $.63212$
for native group counts $4,3,2$ and all positive $q_F$.
In native rows four to nine $T_8(2\gamma-1-.0001)>1+u$,
and the last allows the $.90$ deletion fee. Wherever $U$ appears,
$U(1-u)>1.7191$ and $P_{\rm pin}\le\gamma$.
For \eqref{eq:bounds-2} use $Ra=1-R$ and $p/b_0<.6$.
In the native columns $r_N+\gamma\le.9975$, $r_N\gamma\le p$
and $\max(r_N,\beta)\gamma/(1-r_N)<.38434$.
In the foreign columns $r_FG/B<.5$ and
$\max(r_F,\beta)G/(1-r_F)<.869$.
\end{proof}

\subsection{One role and the first cut}\label{sub:bounds-low-role}

Put $D=a+c\ell$, $K=\max\{D,G/B,\gamma/b(\ell)\}-\ell$,
$\tau=.9999$, $s=\sigma\tau$, $d=sD$ and $S=\tau-b(\ell)\ell$.
Completing a square through $.16$ gives the common affine bound
$S\ge S_-:=.9995-.4045\ell$ for all $\ell\ge0$.

\begin{lemma}\label{lem:low-role}
The first bound holds for $\ell\ge0$ with $K\ge0$,
the second for $0\le\ell\le.72$.
\begin{align}
 F&:=1-e^{-r}+\min\{.90011,b(\ell)\ell\}
 +rK\max\{B,1/(\sigma D)\}<.996 ,\label{eq:bounds-3}\\
 J&:=r(1+K/d)/S<1.109 .\label{eq:election-J}
\end{align}
\end{lemma}
\begin{proof}
For each active entry $H=D,G/B,\gamma/b$ use $K=H-\ell$
and increase $r$ to $R,r_F,r_N$, respectively. On either side of
$.16$, $H-\ell$ and $(H-\ell)/D$ are convex since $-\ell/D$
is convex and $1/(bD)$ is log-convex.
Thus for $J$ compare the numerator to $1.109S_-$ at $0,.16,.72$.
For $F$ through $.16$, $1/(\sigma D)>B$. Majorize $b\ell$
by $b_0\ell$ for the first two entries and its tangent
$.0064+.3445\ell$ for the third. Above $.16$ use $b_1\ell$
and both multipliers until $H-\ell$ vanishes at
$L=a/(1-c),G/B,\gamma/b_1$ respectively.
Again only endpoints matter. Substituting \eqref{eq:bounds-1}
with $1-T_5(-r)$ for $1-e^{-r}$ gives strict upper bounds
$(.996,.995,.990)$ for $F$ at $0,.16,L$ and
$(1.109,1.087,1.019)$ for the ratio with $S_-$ at $0,.16,.72$.
For instance $F(.16)$ is bounded by the native row $(.4346,1/2)$,
giving $1-T_5(-.4346)+.16b_1+.4346(.5/b_1-.16)/(\sigma D)<.995$.
\end{proof}

\subsection{Two cohorts and the cut inequalities}\label{sub:bounds-cohorts}

Use \cref{sub:bounds-low-role} with $0\le\ell\le.72$, so
$K\ge D-\ell>0$, $r(1+K)\le1-\beta\ell$ by \eqref{eq:one-head-7}.
For $i=A,B$ let $(A,A_0),(B_1,B_0)$ be the anchored and bare bounds
of \eqref{eq:one-head-5} with $0\le h_i<u_i\le1-e^{-r_i}$,
$r_A=r,r_B=R$. For the failed cut take $d\le z\le1/e_0$,
$e_0=(S-A)/(KA)\ge.995$, so $t=z/s\ge D$ and
$v=(1-e_0z)/(1-Bz)\in[0,1]$. The intersecting and disjoint
charges in \cref{sub:one-head-flow} are
\begin{equation}\label{eq:bounds-4}
 \begin{array}{c|cc}
 j & C_j^A & C_j^B\\ \hline
 \mathrm I &1+K/d &(t-\ell)/d\\
 \mathrm D &1+KBv &1+(t-\ell)/d
 \end{array}
\end{equation}

\begin{proposition}
\label{prop:two-cohorts}
For $d_A\ge2,d_B\ge1$ low roles one of the following choices
satisfies $C_j^At_A+C_j^Bt_B\le S$ for both rows and
$mA_0/d_A\le S/C_{\mathrm I}^A$, where $t_A,t_B$ are total efforts.
Use $m=\lceil d_A/2\rceil$ roles from A with A's hard goods,
or $m=\min(d_B,\lfloor d_A/2\rfloor)$ with B's hard goods.
The latter works if $d_B\le\lfloor d_A/2\rfloor$.
At $\ell=0$ the choice also gives $Kt_A+tt_B\le.79$.
\end{proposition}

\begin{proof}
At $\ell=0$ the two rows imply the protected bound. Their
weighted average with weights $.95,.05$ dominates $(K,t)/.79$
coordinatewise since $d<.81$, $K<2.27$, $t<1.06$ give
$1+.95K/.81\ge K/.79$ and $t/.81+.05\ge t/.79$.

One tangent controls the cost of switching either cohort to bare
roles. Eliminating height in \eqref{eq:one-head-5}, the bare bound
$V(x,u)=\log[(1-ue^x)/(1-2u)]$ at anchored effort $x$ increases
in $u$ since $x\le R<\log2$. At $u=1-e^{-r_i}$ it is concave in
$x$, equals $r_i$ at $r_i$ and has slope $-u/(1-2u)>-2.56$
there since $u\le1-T_9(-R)<.418068$. Hence
\[
 A_0+2.56 A\le3.56r,\qquad
 y_0+2.56y\le3.56\quad (y_0=B_0/R,\ y=B_1/R).
\]

Put $p_j=AC_j^A/S$, $q_j=A_0C_j^A/S$, $w_j=RC_j^B/S$.
We claim $q_{\mathrm I}<1.389$ and for both rows
\begin{equation}\label{eq:bounds-5}
 \tfrac23p_j+.369w_j\le1,\qquad
 \tfrac13q_j+.640w_j\le1,\qquad
 \tfrac12q_j+.527w_j\le1.
\end{equation}
To see why this suffices, put $n=\lfloor d_A/2\rfloor$,
$h=n/d_A\in[1/3,1/2]$ and $\lambda=\min(1,n/d_B)$.
Either split satisfies retention since
$(m/d_A)q_{\mathrm I}\le(2/3)1.389<1$. Keeping all high and
the largest low heights from the cohort supplying hard goods,
\eqref{eq:one-head-5} bounds the two effort pairs by
$((1-h)A,\lambda B_0)$ when $n\le d_B$, and
$(hA_0,(1-\lambda)B_1)$, respectively. If $\lambda=1$
the second works since $q_j\le q_{\mathrm I}$ by $Bv<1/d$.

Otherwise interpolate $(L,M)$ from $(.369,.640)$ to $(.527,.527)$
linearly in $h$. By $p_j\le q_j$, \eqref{eq:bounds-5} yields
$(1-h)p_j+Lw_j\le1$ and $hq_j+Mw_j\le1$.
Thus $\lambda y_0\le L$ suffices for the first choice and
$(1-\lambda)y\le M$ for the second. One holds since
$L/y_0+M/y$ is affine in $h$ and at both endpoints
\[
 L/y_0+M/y\ge\frac{(\sqrt L+1.6\sqrt M)^2}{y_0+2.56y}
 \ge\frac{\min\{(.607+1.28)^2,2.6^2(.527)\}}{3.56}>1 .
\]

\paragraph{Intersecting row.}
Here $p_{\mathrm I}\le J<1.109$. Using $A\ge Sz/(K+z)$
from $e_0z\le1$ in the tangent gives
$q_{\mathrm I}\le3.56J-2.56(1+K/d)z/(K+z)$,
convex in $z$ while $w_{\mathrm I}$ is affine.
The factor after $2.56$ equals one at $d$ and at $z_*=1/.995$
is at least $(1+K/d)/(1+K)\ge J/1.025$ since
$r(1+K)\le1-\beta\ell\le1.025S_-$.
At both endpoints $(z/s-\ell)/d$ is convex in $\ell$, so
comparison with $S_-$ takes only $0,.72$. Substitution gives
$(q_{\mathrm I},w_{\mathrm I})<(1.389,.568)$ and
$(1.18,.705)$ respectively, enough for \eqref{eq:bounds-5}.

\paragraph{Disjoint row.}
Set $H=R+B(1-R-\beta\ell)\ge r(1+BK)$ and $X=1-Bz>0$.
Then
\begin{equation}\label{eq:election-Denv}
 p_{\mathrm D}\le q_{\mathrm D}
 =\frac{A_0(1+BK-BzS/A)}{SX}\le\frac{H-BzS}{SX}.
\end{equation}
Indeed $1+BK-BzS/A=X(1+KBv)>0$. Using the tangent leaves
the numerator below $r(1+BK)-BzS$ by
$(r-A)[3.56BzS/A-2.56(1+BK)]\ge0$ since
$BzS\ge BdS_->.72H$. The last difference is concave in $\ell$
and exceeds $.033$ at $0,.72$.

For each pair $(\alpha,\nu)$ in \eqref{eq:bounds-5} it thus suffices that
\[
 (1-\alpha)S_-+\alpha(S_--H)/X\ge\nu R(1+(z/s-\ell)/d).
\]
At fixed $z>0$ the right side is convex in $\ell$, so check
$0,.72$ for every $X>0$. Substituting $z=(1-X)/B$ gives
$\alpha(S_--H)/X+CX\ge Y$ with $C=\nu R/(sBd)$,
$Y=\nu R(1-\ell/d)+C-(1-\alpha)S_-$.
This follows by AM--GM since $4\alpha(S_--H)C-Y^2$ exceeds
$(.015,.00031,.0024)$ at $0$ and $(.00086,.0022,.00034)$
at $.72$, respectively, by rational substitution.
\end{proof}

\subsection{Rooted scores after masking}\label{sub:bounds-rooted}

\begin{lemma}\label{lem:rooted-margins}
For $(r,h_0,d_0)=(3,.367,.0062)$ or $(2,.52,.105)$,
$h\ge h_0$, $0\le d\le d_0$ and $G\ge A_r(h)-\eta$ as in
\eqref{eq:prices-3}, we have $(1-d)G+dh>1-1/e+1/20000-\eta$.
\end{lemma}
\begin{proof}
Use $2.7182818<T_{17}(1)<e<T_{17}(1)+19/(18\cdot18!)<2.7182819$.
Indeed $(1-d)A_r(h)+dh$ increases with $h$, and at the minimum
$h$ the loss is largest at $d_0$. Its two minima are $72699753/115000000$
and $11069/17500$. For \cref{sub:two-stocks-asymmetric} we also have
$T_7(.1511)>1+.060e$, $T_7(.542)>e-1$ and
$(t+d_0)^2<4d_0$ for the respective caps $t=.1511,.542$.
The same bounds give $1/e-1.8(1-2/e-.060)>.000244$ and
$1.8(1-1/e)(1-.105)>1$.
\end{proof}

\section{Value queries, sampling, and numerical accuracy}\label{sec:sampling}

We first fix any objects on which later choices depend, such as a
table of completion values or the survival estimates for a matching.
We then couple the physical allocation to the ideal draws until the
first numerical error.

\subsection{Shared samples and capped values}\label{sub:sampling-estimates}\label{sub:sampling-scores}

For $D$ means in $[0,1]$, use at least
$\log(2D/\eta)/(2\xi^2)$ independent trials per mean.
Hoeffding's inequality gives simultaneous error $\xi$ except with
probability $\eta$. At adaptive calls use fresh samples given the
past and sum the conditional risks. To distinguish means below $u$
from those at least $u+s$, take $\xi=s/4$ and test at $u+s/2$.
Fix a specified hard tuple directly, however rare, to estimate the
mean over its remaining choices. For \cref{alg:categorical-greedy}
sample insertion gains $f(g\mid S)$, zero when $g\in S$.

For each target vector and residual size $N\ge1$ draw independent
uniform marks $J_{rg}\in[N]$ for $L$ trials and $g\in M$. Use
\begin{equation}\label{eq:sampling-1}
 \widehat u_i^{F,Q}(S)
 =L^{-1}\sum_{r=1}^L f_i(S\cup\{g\in F:J_{rg}\le Q\}),
 \qquad D=n(N+1)4^m .
\end{equation}
Taking $L$ as above covers every $i$, integer $0\le Q\le N$ and
$F,S\subseteq M$, even a support chosen from these marks after
promotion. Store only the marks. Each summand is monotone submodular
in $S$. The nested samples give \eqref{eq:scarcity-3} exactly by
diminishing returns. Apply \eqref{eq:scarcity-2} to true means,
allowing for the uniform error. Allocate with fresh randomness.
For $\pi$ in \cref{sub:two-stocks-asymmetric}, estimate fixed-order
chain weights on sampled soft sets, zero on absent goods. Add their
error bound $1/[(m+1)(n+1)]$ to each estimate. This dominates the
means, adding at most $2/(n+1)$ mass and keeping atoms $O(1/Q_{it})$.

For \eqref{eq:completion-7} minimize $f(H\cup D)-\Delta|D|$ over
$D\subseteq S$ and add $\Delta|S|$. This is strongly polynomial
by Iwata, Fleischer and Fujishige~\cite[Theorem~4.3]{iff} or
Schrijver~\cite[Section~4]{schrijver}. Evaluate the empirical
function itself in $L$ queries to preserve submodularity.
A uniform perturbation $\xi$ changes the minimum by at most $\xi$
by testing both minimizers. Minimize separately for each sampled
soft set before averaging.

\subsection{Prices and finite sampling}\label{sub:sampling-prices}

For nonnegative fees with additive allowance $\tau$ and comparison
multiplicity at most $C(n+1)m$ including tariffs, add
$h=\tau/[16C(n+1)(m+1)]$ per permitted occurrence. The comparison
cost rises by at most $\tau/16$ and the original output costs no
more than its modified price. Among at most $n$ witnesses a used
role now has unscaled mean at least $h/n$. Geometric guesses of
ratio $1+\lambda$ up to the polynomial upper bound therefore suffice,
accounting separately for tariffs, unused roles, prohibitions and
signed rewards. For purely relative prices in \cref{lem:nonroot-saving}
use the maximum $p_*$ of \cref{lem:local-search}, discarding dearer
occurrences. Scaling by a mean at least $p_*/Q$ bounds costs by $Q$,
and $p_*=0$ needs only free choices. With feasible $\ell_1$ bound $D$,
rounding LP costs within $\xi/(1+D)$ and relaxing by $\xi$ keeps the
comparison and loses at most $2\xi$. Keep incidence, ownership,
zero-use and integer tests exact.

\paragraph{Conditional requests and survival.}
Fix the mode, program, tuple and test for a preliminary request.
With success probability at least $p_0>0$ on accurate histories,
use the first passing independent soft sample. For at most $A$
calls including simulations cap attempts at the least positive $H$
with $(1-p_0)^H\le\eta/A$. Exhaustion causes abstention.
This couples to exact conditional sampling except with risk $\eta$
and costs $O_{p_0}(1+\log(A/\eta))$ attempts even on errors.
Before simulating survival, estimate conditional stock counts in
$[0,m]$ within $L/(4J)$, discarding above $3L/(4J)$. Retained means
are at most $L/J$ and discarded ones exceed $L/(2J)$, at most
doubling the cutoff loss in \cref{lem:ticket-rounding}.

Simulate the complete preliminary process before making the actual
requests. For all $D$ sets $A$ of size at most $r+1$ at fixed rank
$r$, estimate $s(A)$ by avoidance frequencies in the same trials.
Clipping from below at a common positive rational below the proved
floor preserves accuracy and monotonicity. Thus
$\widetilde s(H_e)/\widetilde s(H_e\cup\{g\})\ge1$.
Condition on these estimates before choosing colors and rescaling.
The two expectations following \eqref{eq:matching-7} acquire factors
$s(A)/\widetilde s(A)=1+O(\xi)$ for $A=H_e,H_e\cup\{g\}$
respectively. At the chosen colors each nonnegative load term and
each pair product changes by this relative order, also with focal
colors and survivals fixed. Thus bounded normalized first and second
moments change by $O(\xi)$. Choose inverse-polynomial $\xi$ within
the slack and color floors. For a late mean test estimate to $s/16$
and require a margin $9s/16$, certifying $s/2$ and retaining $5s/8$.
The deletion estimate uses $e_0<s/8$.

\paragraph{Finite draws.}
Bound elementary draws by $B$ and outcomes per draw by $R$,
including all capped attempts. Use $k=\lceil\log_2(BR/\eta)\rceil+1$
fair bits per draw. Approximate cumulative probabilities within $2^{-k}$,
clip to $[0,1]$, take prefix maxima and round down to the dyadic grid
of mesh $2^{-k}$, ending at one. Prefix maxima preserve the error
before rounding. Under common uniforms the first disagreement thus
costs at most $R2^{1-k}$ conditionally per draw, hence $\eta$ overall.
Divide the risk in \cref{lem:trial} among estimation, exhaustion
and disagreement. Apply relative ticket bounds to the ideal process
first. The coupling transfers its progress and rejection probabilities
without requiring relative accuracy for rare events.

\section{Eliminating the supplied parameter catalogue}\label{sec:uniformity}

\begin{proposition}\label{prop:uniform}
One value-oracle algorithm takes rational $0<\eps<1-1/e$ and integer
$b\ge1$. For fixed $\eps$ it always returns disjoint bundles in
worst-case time polynomial in $n,m,b$. For all sufficiently large
original $n$, independently of $m,b$ and valuation magnitudes, it gives
everyone $(1-1/e-\eps)$-MMS with probability at least $1-2^{-b}$.
\end{proposition}

We implement \cref{alg:target-descent} on a rational grid. There we can detect a
wrong implementation by exhaustive simulation on finite inputs.
We spend only $n$ steps per search, eventually ruling out every
candidate preceding the first correct one.

\subsection{Rational surrogates and polynomial clocks}\label{sub:uniformity-surrogates}

Subtract baselines. Set $\eps_0=\min\{\eps,1/4\}$,
$D=\lceil16m^2/\eps_0\rceil$, $G=D(m+1)$. Choose rational
$a\in[1-1/e-17\eps_0/32,1-1/e-\eps_0/2]$ by the alternating series
for $e^{-1}$. If $m<n$ all normalized shares vanish. For $m\ge n$
use the scales of \eqref{eq:algorithm-1}, setting $u_i=0$ for
$s_i=0$ and otherwise
\begin{equation}\label{eq:uniformity-1}
 Q_i(S)=\min\{m,v_i(S)/s_i\},\qquad
 u_i(S)=\bigl(\lfloor DQ_i(S)\rfloor+|S|(2m-|S|)\bigr)/G .
\end{equation}

\begin{lemma}\label{lem:surrogate}
The $u_i$ are normalized monotone submodular with values in $[0,1]$
on the grid $1/G$. Every $a$-MMS allocation for them gives
$(1-1/e-\eps)$-MMS for the original instance.
\end{lemma}
\begin{proof}
Take $s_i>0$. Truncation preserves monotone submodularity. In each elementary
two-good submodular inequality flooring loses less than two
numerator units and the cardinality term adds exactly two.
Both terms are nondecreasing from zero. On nonempty sets the
cardinality term lies in $[1,m^2]$, so
$Q_i\le(m+1)u_i\le Q_i+\eta$ with $\eta=m^2/D\le\eps_0/16$.
Thus $u_i\le1$ and $\MMS_n(Q_i)=\mu_i/s_i\in[1,m]$ by
\eqref{eq:algorithm-1}. By monotonicity of MMS, $Q_i(X_i)\ge a\mu_i/s_i-\eta
\ge(a-\eta)\mu_i/s_i$ and $a-\eta>1-1/e-\eps$.
Zero scales impose no constraint. Restore baselines.
\end{proof}

After finding $s_i$, one query and binary search on $[0,Dm]$
comparing $Dv_i(S)$ to integer multiples of $s_i$ suffice even for real
values, using $O_\eps(\log(m+2))$ arithmetic comparisons.
Only synthetic tests need complete tables.

\paragraph{Clock for \cref{alg:target-descent}.}
On any grid instance with $\delta=2^{-b}$ and rational $\rho=u/v$,
a row of singleton scale $p/G>0$ caps $q/G$ after $r\le U$
decreases at $\min\{1,qv^r/(mpu^r)\}$. Thus even on errors the
row has one denominator of polynomial bit length. For empirical
and matching averages, positive row normalizations and modular costs,
multiply by the averaging sizes, divisors' numerators and cost
denominators. Exact minimization in \cref{sub:sampling-scores}
therefore has polynomial bit complexity by Iwata, Fleischer and
Fujishige~\cite[Theorem~4.3]{iff}.

Round adaptive costs and payoffs as in \cref{sec:sampling}, including
each estimated gradient coefficient as a whole. Thus new
constraints have polynomial bit length independent of accumulated
denominators. Choose optimal vertices of bounded rational LPs by
successively optimizing coordinates on the optimal face. The
determinant bound depends only on constraints. Multiplicative
updates add polynomially many bits per step to unnormalized
weights. Use vertices or averages of polynomially many vertices as
directions. The stationary law of \cref{sub:one-head-coupling} also uses an LP.

For projections in \cref{alg:categorical-greedy}, apply the method of Frank
and Wolfe~\cite{frankwolfe} to half the squared distance.
Restart at a vertex and move fraction $2/(r+2)$ toward a vertex
minimizing the linearization at step $r\ge0$. For diameter $D'$,
convexity and the quadratic remainder give objective gap
$e_{r+1}\le r e_r/(r+2)+2(D')^2/(r+2)^2$.
Thus $e_r\le2(D')^2/(r+2)$ for $r\ge1$ by induction.
The projection inequality gives distance error $\le\sqrt{2e_r}$,
so polynomial diameter and inverse-polynomial tolerance suffice.
The target enters only the objective and denominator lengths add.

Fixed arity gives polynomial lists of hard tuples and soft coordinates.
Products, sums and normalization by positive totals cost polynomial
bit length even for rare events. Round stored soft rates
$1-e^{-y_g}$ down within $\xi/d$ on $d$ labels. Coupling loses at most
$\xi$ within the score margin and cost cannot increase.
Taylor bounds give polynomially many bits in polynomial time on fixed
intervals, including all quadrature weights. For $0\le x\le n$ raise
$e^{-x/n}$ to power $n$ with at most $n$-fold absolute error.
Use integer upper bounds on base-two logs for sample sizes.
Bound all conditional calls including simulations before fixing attempt
and bit limits by \cref{sub:sampling-prices}. At fixed nesting depth,
inverse-polynomial tolerances and logarithmic confidence costs give
polynomial clocks in $n,m,b$. Enforce these also
on errors. Skip inadmissible profiles and abstain on undefined laws
or overflow, retaining exact counts, ownership and allocation checks.

\subsection{Bounded searches for violations}\label{sub:uniformity-selector}

Index binary strings in length-lexicographic order. Decode triples
of a fair-bit oracle Turing machine and positive integers $K_j,d_j$
in polynomial time, skipping malformed strings. Give program $P_j$
$(n+m+b+1)^{d_j}$ bit steps, one per random bit, with oracle replies
encoded by grid numerators. Count illegal operations, timeout and
invalid or overlapping outputs as failures. Call $j$ adequate if on
every normalized monotone submodular grid instance in $[0,1]$ with
$n\ge K_j$, $m,b\ge1$, failure to give $a$-MMS has probability
at most $2^{-b}$. Such an index exists by \cref{thm:main} at
$\eps_0/4$ and the preceding bit bounds.

\begin{lemma}\label{lem:refutations}
Inadequacy of a candidate is detectable by a search halting exactly
on violations.
\end{lemma}
\begin{proof}
Enumerate $n,m,b$ by increasing sum and all qualifying grid tables
at each triple. Compute shares by enumerating partitions. Simulate
all bit strings of length equal to the clock, ignoring unused bits.
Halt if the exact fraction of failures exceeds $2^{-b}$.
\end{proof}

\begin{algorithm}[H]
\caption{Selecting an effective implementation}\label{alg:selector}
\begin{algorithmic}[1]
\Require Oracles $v_i$, rational $0<\eps<1-1/e$, integer $b\ge1$.
\Ensure Disjoint allocation with the guarantee of \cref{prop:uniform}.
\State Normalize. If $m<n$ return empty bundles. Implement \eqref{eq:uniformity-1} on demand.
\State For each candidate $j\le n$ with $K_j\le n$ run the search of
\cref{lem:refutations} for $n$ bit steps.
\State Take the least such $j$ whose search has not halted. If none exists return empty bundles.
\State Run $P_j$ on the surrogates at $b$. Return its output if timely, well formed and disjoint, else empty bundles.
\end{algorithmic}
\end{algorithm}

\begin{proofof}{\cref{prop:uniform}}
Syntax and cutoff tests on $O(\log(n+1))$ bits and bounded searches
cost polynomial time. For fixed $\eps$ all searches preceding the
least adequate index eventually halt. Once $n$ exceeds their running
times, that index and its cutoff, the selector chooses that index
independently of $m,b$ and the oracles whenever $m\ge n$. Apply \cref{lem:surrogate}. Below this threshold only
finitely many indices can run, so one polynomial covers every clock
and its simulation overhead.
Neither the degree nor the threshold is quantitative. For the confidence
in \cref{thm:main} halve from one until $2^{-b}\le\delta$.
\end{proofof}

\end{document}